\documentclass[11pt,a4paper]{article}

\usepackage[margin=1in]{geometry}
\usepackage{amsmath,amssymb,amsthm,mathtools}
\usepackage{booktabs}
\usepackage{graphicx}
\usepackage{enumitem}
\usepackage[dvipsnames]{xcolor}
\usepackage[colorlinks=true,linkcolor=NavyBlue,citecolor=ForestGreen,urlcolor=RoyalBlue,psdextra]{hyperref}

\newtheorem{theorem}{Theorem}[section]
\newtheorem{lemma}[theorem]{Lemma}
\newtheorem{proposition}[theorem]{Proposition}
\newtheorem{corollary}[theorem]{Corollary}
\theoremstyle{definition}
\newtheorem{definition}[theorem]{Definition}
\theoremstyle{remark}
\newtheorem{remark}[theorem]{Remark}

\numberwithin{equation}{section}

\title{\textbf{ShenBao: Dynamic Discrete Lower Envelopes\\under Structured Function Updates}}

\author{
  \texttt{Shen Xin}\\
  \small \texttt{Shandong University, Jinan, Shandong, China}\\
  \small \href{mailto:2390299835@qq.com}{\texttt{2390299835@qq.com}}
}

\date{December 2026}
\hypersetup{pdftitle={ShenBao: Dynamic Discrete Lower Envelopes under Structured Function Updates},pdfauthor={Shen Xin}}

\begin{document}

\maketitle

\begin{abstract}
We study the dynamic maintenance of discrete lower envelopes over a fixed, strictly increasing integer grid $X = (x_0 < x_1 < \dots < x_{n-1}) \in \mathbb{Z}^n$ with arbitrary (not necessarily convex) integer ordinates $Y \in \mathbb{Z}^n$. Given an integer query slope $s \in \mathbb{Z}$, a full query returns the largest index $i^*$ minimizing $Y_i - s x_i$, its true ordinate $Y_{i^*}$, the minimum value $M_Y(s)$, and the maximal half-open integer slope interval $[\ell, u)$ on which $i^*$ remains the rightmost winner. Updates add structured piecewise integer-affine functions---possibly discontinuous across breakpoints and equipped with independent point overrides---simultaneously modifying up to $\Theta(n)$ ordinates.

Under the exact constant-word RAM premise (assuming grid/stream indices and scalar numerical operands occupy $O(1)$ machine words with unit-cost exact integer operations), we present \textsc{ShenBao} (\texttt{C4.0}), a deterministic $O(n)$-word reversible scalar bridge tree supporting initialization, full ordinate materialization, and in-place rebuild in worst-case $O(n)$ time, global affine additions in $O(1)$ time, and full integer-slope queries in worst-case $O(\log(2n))$ time. For a general update with $k$ sorted breakpoints inducing $r$ distinct internal structural cuts on $X$ and sampled secant amplitude $\delta$, a single update runs in deterministic worst-case time $O(k + \log(2n))$ when $r = 0$, and
\[
  O\!\left(k + \log(2n) + \min\bigl\{n,\ r H \bigl[1 + \min(\delta, H)\bigr]\bigr\}\right), \qquad H = \log_2(2n/r),
\]
when $r \ge 1$. In particular, single-breakpoint updates take worst-case $O(\log(2n))$ time for bounded secant amplitude $\delta = O(1)$ via projected-boundary radius tables and unit suffix decomposition, and worst-case $O(\log^2(2n))$ time for arbitrary amplitude via an $O(1 + h_L + h_R)$ synchronized dual-tree separator search adapting classical coupled tangent search to discrete integer winner cells.

We encode word-scale residues by pairs of unit-slope hinges or signed demand kernels. Applying the dynamic partial-sums bounds of P\v{a}tra\c{s}cu and Demaine gives cell-probe trade-offs for deterministic and zero-error Las Vegas online structures with $w=\Theta(\log n)$-bit cells, including amortized costs. Even when every intermediate state remains strictly convex, maintaining $t_q = O(\log n)$ for full numerical slope queries requires $t_u = \Omega(\log n)$ for both unit-slope hinges and signed demand kernels from a machine-survival problem, while $t_u = O(1)$ forces $t_q = n^{\Omega(1)}$. By contrast, we prove that restricting queries on convex arrays to return only the minimizer index (\texttt{ArgminSlope}) or restricting updates on non-convex arrays to bounded range jumps with parameterless global minimum queries (\texttt{QueryMinValue} in $O(1)$ time) admits deterministic worst-case $O\bigl(1 + \frac{\log n}{\log\log \max(4, n)}\bigr)$ updates on a Word-RAM, establishing an exact complexity separation between numerical evaluation and tangent-index location. Finally, under the exact constant-word RAM premise, we apply \textsc{ShenBao}'s single-spine bounded-amplitude kernel primitive to solve an offline chain machine-survival problem in deterministic worst-case $O\bigl((n+q)\log^2(2n)\bigr)$ time and $O(n+q)$ peak live space, as well as an online dynamic fixed-universe survival problem in worst-case $O(\log(2D))$ update and $O(\log^2(2D))$ query time.
\end{abstract}

\tableofcontents
\bigskip

\section{Introduction}\label{sec:intro}

Maintaining the lower envelope of linear functions---or, by projective duality, the lower convex hull of a planar point set---is a foundational problem in computational geometry and algorithmic optimization~\cite{overmars1981maintenance,chan2001dynamic,brodal2002dynamic,agarwal2019union}. In dynamic programming optimization, scheduling with Hall-type surplus constraints, and parametric flow or prefix-extremum maintenance, the underlying primal abscissae often form a \emph{fixed, pre-sorted integer grid}
\[
  X = (x_0 < x_1 < \dots < x_{n-1}) \in \mathbb{Z}^n,
\]
while updates do not insert or delete isolated points, but rather add \emph{structured piecewise-affine functions} $f : \mathbb{Z} \to \mathbb{Z}$ across prefixes, suffixes, or sub-intervals of $X$:
\[
  Y_i \;\leftarrow\; Y_i + f(x_i) \qquad (0 \le i < n).
\]
At any point in the update history, the ordinate array $Y = (Y_0, \dots, Y_{n-1}) \in \mathbb{Z}^n$ may be completely non-convex, and updates may alternate positively and negatively in both slope and intercept. Given an integer query slope $s \in \mathbb{Z}$, one seeks the minimum Legendre--Fenchel-type objective
\[
  M_Y(s) := \min_{0 \le i < n} (Y_i - s x_i), \qquad W_Y(s) := \max \arg\min_{0 \le i < n} (Y_i - s x_i),
\]
under a canonical rightmost tie-breaking rule, together with $Y_{W_Y(s)}$ and the maximal half-open integer slope interval $[\ell, u)$ over which $W_Y(s)$ remains optimal.

\subsection{Limitations of Existing Paradigms}

Classical dynamic convex-hull and lower-envelope structures are designed around \emph{membership updates} (inserting or deleting one point or one pseudo-line at a time):
\begin{itemize}[leftmargin=1.8em]
  \item \emph{Bridge trees and pseudo-line envelopes.} Overmars and van Leeuwen~\cite{overmars1981maintenance} maintain a balanced tree storing one bridge tangent per internal node, achieving worst-case $O(\log^2 n)$ single-point updates and $O(\log n)$ tangent queries in $O(n)$ space. Agarwal, Cohen, Halperin, and Mulzer~\cite{agarwal2019union} achieve the same worst-case $O(\log^2 n)$ update and $O(\log n)$ vertical ray-shooting bounds for $x$-monotone pseudo-lines via tentative binary search. Augmented with lazy affine tags along a shared Steiner subtree of $r$ breakpoint root-to-leaf paths (see Proposition~\ref{prop:steiner-baseline}), re-evaluating each affected bridge in $O(\log |I_v|)$ time establishes a baseline upper bound of $O\bigl(k + \log(2n) + \min\{n,\ r \log^2(2n/r)\}\bigr)$---whose tree-update upper bound remains $\Theta(\log^2 n)$ even for a single unit-slope hinge or bounded-amplitude demand kernel.
  \item \emph{Amortized layered hulls and endpoint deques.} The $O(\log n \log\log n)$ and $O(\log n)$ amortized dynamic convex-hull structures of Brodal and Jacob~\cite{brodal2000optimal,brodal2002dynamic} (see also Chan~\cite{chan2001dynamic}) partition points by insertion epochs into cross-domain convex layers; a single suffix step jump $Y_i \leftarrow Y_i + \Delta \cdot \mathbf{1}[i \ge p]$ cuts across $\Theta(m)$ layers simultaneously and destroys their internal relative convexity. Conversely, the worst-case $O(1)$ dynamic hull of Brewer, Brodal, and Wang~\cite{brewer2024simplepaths} applies to endpoint insertions and deletions along a simple path rather than interior ordinate perturbations.
  \item \emph{Kinetic tournaments, Li Chao trees, and slope trick.} Kinetic tournament trees~\cite{basch1999mobile} amortize certificate failures under a \emph{monotone} time/slope sweep, whereas a standard kinetic tournament over $n$ dual lines can suffer $\Omega(n)$ certificate invalidations per update when alternating positive and negative suffix affine updates repeatedly reverse relative slopes. Folklore Li Chao segment trees do not support arbitrary lazy tilt cancellations with full winning-interval recovery, while slope-trick heaps require global convexity of $Y$ throughout execution.
\end{itemize}

A natural question is therefore how the worst-case complexity of structured piecewise-affine updates over a fixed integer grid depends on (i) the number of input breakpoints $k$ and induced internal structural cuts $r$, (ii) the \emph{sampled secant amplitude} $\delta$ of the update on $X$, and (iii) whether sub-logarithmic updates are information-theoretically possible when $\delta = O(1)$.

\subsection{Summary of Results and Contributions}

We investigate these questions systematically across both upper and lower bounds. Following strict attribution discipline (Section~\ref{sec:related}) and explicit three-model separation between exact integer geometry, abstract constant-word RAM complexity, and finite-width C++17 execution (Section~\ref{subsec:arith-model}), we distinguish adaptations of classical bridge-tree ingredients from new parameterized algorithms and cell-probe reductions.

\paragraph{1. Reversible Discrete Bridge Trees and Full Integer Winner Cells (Section~\ref{sec:base}).}
On an integer slope domain $s \in \mathbb{Z}$, real convex-hull vertices whose optimal slope interval contains no integer never win a discrete query; moreover, unlike real hulls, the visible integer winner set $C_{\mathbb{Z}}(X, Y)$ is not invariant under vertical scaling $Y \mapsto M Y$ (Proposition~\ref{prop:scale-noninvariance}). We formalize a reversible scalar bridge tree over $X$ in which visible winners form a doubly-linked chain storing integer cell widths and non-positive edge residuals $\mathrm{resid} \in (-(x_r - x_l), 0]$ that are invariant under node-wide affine transformations $Y_i \leftarrow Y_i + a x_i + d$. Combining classical monotone-chain permanent-elimination telescoping~\cite{andrew1979another} with LIFO splice-undo records yields deterministic worst-case $O(n)$ initialization, full ordinate materialization, and in-place rebuild, $O(1)$ global affine updates, $O(\log(2n))$ full-cell queries, and $O(n)$ words of space (Theorem~\ref{thm:reversible-build}).

\paragraph{2. Bounded-Amplitude Structured Updates in $O(\log n)$ Worst-Case Time (Section~\ref{sec:bounded}).}
For a single-breakpoint update $f$ adding affine pieces on $x < p$ and $x > p$ with an optional override at $x = p$, let $D = \delta_X(f) := \lceil \max_{i<j} s_{ij}(f) \rceil - \lfloor \min_{i<j} s_{ij}(f) \rfloor$ be its sampled secant amplitude for $n\ge 2$. Set $D=0$ for $n=1$. Changing a piece between samples leaves $D$ unchanged whenever all sampled values stay fixed. In a continuous spline, changing a slope inside a grid gap can also change later samples. By tracking two projected group boundaries $p = \min(P, C)$ and $u = \max(U, C)$ bottom-up, caching radius-$4/8$ cursor tables around old and new boundaries, and decomposing any normalized suffix update into $M \le D$ unit-secant rounds, we achieve deterministic single-call worst-case update time $O\bigl(\log(2n) + \min\{D \log(2n), n\}\bigr)$ (Theorem~\ref{thm:c2-single-pivot})---giving $O(\log(2n))$ whenever $D = O(1)$.

\paragraph{3. Magnitude-Independent Synchronized Bridge Reconstruction (Section~\ref{sec:bridge}).}
When secant jumps are unbounded, unit decomposition is infeasible and slope-value binary search would depend on coordinate bit-length. Whereas Overmars and van Leeuwen~\cite{overmars1981maintenance} resolve straight-line common tangents without backtracking by comparing line slopes (and Agarwal et al.~\cite{agarwal2019union} use tentative rollbacks for slope-free pseudo-lines), our discrete analogue (\texttt{joinExact}) evaluates both child envelopes on the common separator vertical $x_{\mathrm{sep}} = \max_{i \in L} x_i$ under the integer $b-1 / b$ tie-breaking offset while keeping each child's path-reachability interval uncontaminated. This reconstructs the exact integer bridge and both \emph{unclipped} child winner cells under lazy affine tags in deterministic worst-case $O(1 + h_L + h_R)$ time and $O(1)$ auxiliary words, independent of coordinate or jump magnitudes (Theorem~\ref{thm:join-exact}), giving worst-case $O(\log^2(2n))$ for arbitrary-amplitude single-breakpoint updates.

\paragraph{4. Multi-Breakpoint Discontinuous Updates and Local Slab Budgeting (Section~\ref{sec:multi}).}
In our consolidated general structure \textsc{ShenBao} (\texttt{C4.0}), an arbitrary $k$-breakpoint discontinuous piecewise-affine update with $r$ distinct internal structural cuts on $X$ runs in deterministic single-call worst-case time $O(k + \log(2n))$ when $r = 0$, and
\[
  O\!\left(k + \log(2n) + \min\bigl\{n,\ r H \bigl[1 + \min(\delta, H)\bigr]\bigr\}\right), \qquad H = \log_2(2n/r),
\]
when $r \ge 1$ (Theorem~\ref{thm:c4-main}, under the exact constant-word RAM premise of Section~\ref{subsec:arith-model}, item~\ref{item:model-ii}), using $O(1 + r) \subseteq O(n)$ streaming compilation space and per-slab local amplitude budgeting $E_v = \sum_j h_v(1 + \min(h_v, M_j))$ against $m_v$-sized slab rebuilds. Proposition~\ref{prop:steiner-baseline} compares the shared-Steiner and C4 bounds and characterizes when C4 is faster by a factor $\Theta(H)$ on nonzero bounded-amplitude families with $H\to\infty$.

\paragraph{5. Matching Cell-Probe Lower Bounds and Complexity Separations (Section~\ref{sec:lowerbounds}).}
Can unit-slope hinges or signed demand kernels achieve $t_u=o(\log n)$ with $t_q=O(\log n)$? In the cell-probe model with $w=\Theta(\log n)$ and polynomial addressable memory, we encode residues from $\mathbb Z_{2^\delta}$ using two breakpoints over $Y_i^{(0)}=8i^2$. Here $n=\Theta(m^2)$ and $\delta=\lfloor\log_2m\rfloor=\Theta(w)$ measures source update information. Applying the SUM bounds of P\v{a}tra\c{s}cu and Demaine~\cite[Theorem~2.1 and Sections~5.2--5.5]{patrascu2006logarithmic} to these constant-overhead reductions gives, for deterministic or zero-error Las Vegas online structures with full numerical \texttt{QuerySlope} and possibly amortized costs,
\[
  t_q = O(\log n) \implies t_u = \Omega(\log n), \qquad t_u = O(1) \implies t_q = n^{\Omega(1)},
\]
even under the promise that every quiescent and single-step intermediate state remains strictly convex (Theorems~\ref{thm:lb-hinge} and~\ref{thm:lb-candy}). Within the online model requiring $O(\log n)$-time full numerical slope queries (even under a global convexity promise), this lower bound matches the $O(\log n)$ worst-case update bounds achieved by \textsc{ShenBao} (\texttt{C4.0}) on unit hinges and signed machine-survival kernels (without implying optimality for general non-convex multi-breakpoint updates or restricted boolean survival queries).

In the hinge reduction of Theorem~\ref{thm:lb-hinge}, every query $s_k=16i_k$ has the known winner $i_k$. Its ordinate alone determines $M_Y(s_k)=Y_{i_k}-s_k i_k$, so the same lower bound holds for queries returning only the winning ordinate. For convex arrays under bounded hinges, returning only the minimizer index (\texttt{ArgminSlope}) can be supported in deterministic worst-case $t_u = O\bigl(1 + \frac{\log n}{\log\log \max(4, n)}\bigr)$ and $t_q = O(\log(2n))$ time via a loop-free two-buffer SWAR $B$-ary second-difference prefix tree. On arbitrary non-convex arrays under polylogarithmic-amplitude range jumps, parameterless global minimum queries run in $t_q = O(1)$ (\texttt{QueryMinValue}) and $O\bigl(1 + \frac{\log n}{\log\log \max(4, n)}\bigr)$ (\texttt{QueryMinWithArgmin}) with deterministic worst-case $t_u = O\bigl(1 + \frac{\log n}{\log\log \max(4, n)}\bigr)$ updates via a de-amortized packed-excess $B$-ary tree (Theorem~\ref{thm:separations}).

\paragraph{6. Applications and Experimental Verification (Sections~\ref{sec:apps}--\ref{sec:experiments}).}
Motivated by a machine-survival scheduling problem whose physical resource rules reduce via cumulative Hall matching to demand kernels $h_a(t)$, we use \textsc{ShenBao}'s single-spine bounded-amplitude kernel primitive (\texttt{ShenBaoC4::active}, $\delta_X(\pm h_a) \le 2$) under the exact constant-word RAM premise to solve $q$ offline chain range survival queries on $n$ machines in deterministic worst-case $O\bigl((n+q)\log^2(2n)\bigr)$ time and $O(n+q)$ peak live space, and to support online fixed-universe lifetime/subset updates in $O(\log(2D))$ worst-case time with $O(\log^2(2D))$ survival queries (Theorem~\ref{thm:candy-apps}). Section~\ref{sec:experiments} reports structural counters, workload-specific oracle checks and a separate day-by-day replay of offline survival queries.

\subsection{Organization}
Section~\ref{sec:related} reviews prior work. Section~\ref{sec:model} defines the problem, update parameters, and arithmetic models. Section~\ref{sec:base} develops discrete winner cells and the reversible $O(n)$-build bridge tree. Section~\ref{sec:bounded} proves the bounded-amplitude $O(\log n)$ update mechanism. Section~\ref{sec:bridge} presents magnitude-independent dual-tree bridge reconstruction. Section~\ref{sec:multi} establishes the multi-breakpoint \texttt{C4.0} theorem and its comparison with the shared-Steiner baseline. Section~\ref{sec:lowerbounds} proves our cell-probe lower bounds and Word-RAM separations. Section~\ref{sec:apps} presents applications, Section~\ref{sec:experiments} reports experimental results, and Sections~\ref{sec:limitations}--\ref{sec:conclusion} discuss limitations and open problems. Deferred proofs and research disclosures appear in Appendices~\ref{app:proofs}--\ref{app:disclosure}.
\section{Related Work}\label{sec:related}

We situate our model and techniques relative to four lines of research, explicitly distinguishing published theorems under point/line membership updates from our fixed-grid structured function-update setting.

\paragraph{Dynamic Planar Convex Hulls and Bridge Trees.}
Overmars and van Leeuwen~\cite{overmars1981maintenance} introduced balanced bridge trees storing one upper/lower common tangent per internal node and splitting/rejoining sub-hulls along a root-to-leaf path in $O(\log n)$ time per level, giving worst-case $O(\log^2 n)$ single-point insertion/deletion and $O(\log n)$ extreme-point queries in $O(n)$ space. Subsequent breakthroughs reduced the \emph{amortized} point-update bound to $O(\log^{1+\varepsilon} n)$ (Chan~\cite{chan2001dynamic}), $O(\log n \log\log n)$ (Brodal and Jacob~\cite{brodal2000optimal}), and $O(\log n)$ (Brodal and Jacob~\cite{brodal2002dynamic}); note that both Brodal--Jacob bounds are amortized rather than worst-case. In the cell-probe model under polylogarithmic-time arbitrary point insertions and deletions, Demaine and P\v{a}tra\c{s}cu~\cite{demaine2007tight} established a tight query complexity of $\Theta(\log n / \log\log n)$ (while $\Omega(\log n)$ holds in bounded-degree pointer models). Because their model permits arbitrary coordinate insertions rather than structured ordinate additions on a fixed grid, sub-logarithmic query transferability to our full-operation model remains open, and we make no claim that $O(\log n)$ query time is unconditionally cell-probe optimal when $t_u = \mathrm{polylog}(n)$.

Recently, Brewer, Brodal, and Wang~\cite{brewer2024simplepaths} studied dynamic convex hulls of simple and $x$-monotone paths under \emph{deque} insertions and deletions at path endpoints, achieving worst-case $O(1)$ updates and $O(\log n)$ queries, while van der Hoog, Reinst\"adtler, and Rotenberg~\cite{vanderhoog2026engineering} conducted an experimental study of dynamic convex-hull structures under point updates. Like~\cite{overmars1981maintenance} and classical monotone-chain merging~\cite{andrew1979another}, our reversible bridge tree splices child winner chains with LIFO undo records and enjoys $O(n)$ bottom-up construction; our structural contribution there lies specifically in combining exact half-open \emph{integer} winner cells under rightmost tie-breaking with affine-invariant edge widths and bounded residuals supporting $O(1)$ lazy subtree affine updates and batch local reconstructions.

\paragraph{Dynamic Lower Envelopes of Pseudo-Lines and the Bridge-Disambiguation Lineage.}
Under point--line duality $\ell_i(s) = Y_i - s x_i$, evaluating $M_Y(s)$ corresponds to vertical ray shooting at integer abscissa $s$, and finding the bridge $b_v$ between disjoint index halves $L$ and $R$ corresponds to locating the unique intersection between two separated lower envelopes. To situate our exact bridge join (\texttt{joinExact}, Theorem~\ref{thm:join-exact}) accurately within the literature, one must distinguish three settings:
\begin{enumerate}[leftmargin=1.8em]
  \item \emph{Straight-line duals / primal convex hulls (Overmars and van Leeuwen~\cite{overmars1981maintenance}):} When primitives are straight lines (equivalently, separated planar point sets), comparing line slopes at the current candidate chords already resolves ambiguous configurations \emph{without backtracking or rollback} in $O(\log n)$ time (as explicitly reviewed in~\cite[Section~2.3]{agarwal2019union}).
  \item \emph{Discrete integer winner cells with lazy affine tags (this paper):} Evaluating support heights on the primal separator vertical $x_{\mathrm{sep}} = \max_{i \in L} x_i$ is the discrete integer analogue of straight-line slope disambiguation. Our specific algorithmic contribution in Theorem~\ref{thm:join-exact} is not rollback elimination itself, but handling the asymmetric integer $b - 1 / b$ tie-breaking offset between $W_L(T)$ and $W_R(T + 1)$, keeping each child's routing-interval intersections uncontaminated so that both \emph{unclipped} integer winner cells are recovered in one $O(1 + h_L + h_R)$ pass, and maintaining lazy subtree affine tags in a reversible bridge tree.
  \item \emph{General $x$-monotone pseudo-lines (Agarwal, Cohen, Halperin, and Mulzer~\cite{agarwal2019union,agarwal2019envelope}):} Because curved pseudo-lines lack global slopes, Agarwal et al.\ introduced a \emph{tentative binary search} with rollback stacks to maintain pseudo-line lower envelopes in $O(n)$ space with worst-case $O(\log^2 n)$ single-curve insertion/deletion and $O(\log n)$ ray shooting.
\end{enumerate}
Accordingly, our primary novel contributions lie not in logarithmic single-bridge search, but in the fixed-grid structured-update operation model, sampled secant-amplitude parameterization $\delta_X(f)$, the multi-breakpoint $O(k + \log(2n) + \min\{n, r H [1 + \min(\delta, H)]\})$ bound via projected-boundary radius tables and local slab budgeting, and our full-word ramp cell-probe reductions and Word-RAM separations.

\paragraph{Kinetic Structures, Folklore Segment Trees, and Time-Windowed Geometry.}
In the kinetic data structures (KDS) framework of Basch, Guibas, and Hershberger~\cite{basch1999mobile}, a kinetic tournament tree maintains $\min_i (Y_i - s(t) x_i)$ as $s(t)$ varies continuously and monotonically by scheduling certificate failures in a priority queue. However, arbitrary-order updates $Y_i \leftarrow Y_i \pm h_a(x_i)$ correspond to non-monotone flight-plan changes that can trigger $\Omega(n)$ certificate updates unless re-engineered as a static-topology lazy bridge tree, and KDS does not directly answer arbitrary-slope queries with full winning cells in worst-case $O(\log n)$ time; we therefore keep comparisons with kinetic structures qualitative. Competitive-programming folklore structures---specifically Li Chao segment trees, kinetic segment trees, and priority-queue \emph{slope trick}---each address restricted subcases (line insertions without lazy tilt cancellation, amortized monotone slope sweeps, or globally convex DP arrays), whereas our structure operates deterministically in the worst case on arbitrary non-convex integer arrays. For our offline chain survival application (Section~\ref{sec:apps}), our active-segment divide-and-conquer is broadly related in spirit to time-windowed geometric reductions of Chan and Pratt~\cite{chan2016timewindowed}, though specialized to Hall-surplus piecewise-affine envelopes rather than range-windowed membership queries.

\paragraph{Dynamic Prefix Sums, Cell-Probe Lower Bounds, and Word-RAM Packing.}
Fredman and Saks~\cite{fredman1989cell} introduced the chronogram method proving $\Omega(\log n / \log\log n)$ cell-probe bounds for partial sums, matched in the worst case for polylogarithmic increments by Dietz's word-packed $B$-ary trees~\cite{dietz1989optimal}. Husfeldt, Rauhe, and Skyum~\cite{husfeldt1996lower} proved $\Omega(\log n / \log\log n)$ cell-probe lower bounds for \emph{indexed} signed prefix sums (\texttt{SignedPrefixSum}$(i)$, taking an explicit index argument $i$) with bounded partial sums and dynamic planar point location, as well as $\Omega(\sqrt{\log n / \log\log n})$ for multi-type parentheses matching ($D_k$, $k \ge 2$); notably, indexed prefix-sum queries must be distinguished from parameterless global minimum queries (\texttt{QueryMinValue}$()$). P\v{a}tra\c{s}cu and Demaine~\cite[Theorem~2.1 and Sections~5.2--5.5]{patrascu2006logarithmic} prove two cell-probe trade-offs for dynamic partial sums with word-scale updates. Their proof for SUM explicitly treats arithmetic modulo $2^\delta$. Both directions use the same information-transfer lemma. Theorems~\ref{thm:lb-hinge} and~\ref{thm:lb-candy} encode these residues by horizontal breakpoint spacings with $\delta=\Theta(w)$ and $\delta\le w$. The resulting lower bounds cover deterministic and zero-error Las Vegas structures. Our upper bounds in Section~\ref{sec:lowerbounds} build on Dietz-style packing~\cite{dietz1989optimal}.
\section{Problem Definition and Computational Model}\label{sec:model}

\subsection{Discrete Lower Envelopes and Full-Cell Query Semantics}

Let $n \ge 1$ be an integer, and let
\[
  X = (x_0 < x_1 < \dots < x_{n-1}) \in \mathbb{Z}^n
\]
be a fixed, strictly increasing sequence of integer abscissae. The dynamic state is an arbitrary integer ordinate vector $Y = (Y_0, Y_1, \dots, Y_{n-1}) \in \mathbb{Z}^n$; no convexity assumption is imposed on $Y$ at initialization or after any update.

\begin{definition}[Objective, Rightmost Winner, and Full Integer Cell]\label{def:query-semantics}
For any integer slope $s \in \mathbb{Z}$ and index $i \in \{0, \dots, n-1\}$, define the affine evaluation $\phi_i(s; Y) := Y_i - s x_i$. The \emph{envelope value} and \emph{canonical rightmost winner} at $s$ are
\[
  M_Y(s) := \min_{0 \le i < n} (Y_i - s x_i), \qquad
  W_Y(s) := \max\bigl\{\, i \in \{0, \dots, n-1\} : Y_i - s x_i = M_Y(s) \,\bigr\}.
\]
The \emph{visible integer winner set} is $C_{\mathbb{Z}}(X, Y) := \{W_Y(s) : s \in \mathbb{Z}\}$. For each $i \in \{0, \dots, n-1\}$, its \emph{integer winning cell} is $I_Y(i) := \{s \in \mathbb{Z} : W_Y(s) = i\}$. As shown in Lemma~\ref{lem:discrete-cells}, whenever $i \in C_{\mathbb{Z}}(X, Y)$, $I_Y(i)$ is a non-empty contiguous integer interval $[\ell_i, u_i) \cap \mathbb{Z}$ with $\ell_i \in \mathbb{Z} \cup \{-\infty\}$ and $u_i \in \mathbb{Z} \cup \{+\infty\}$ (represented with dedicated symbolic finite/infinite endpoint tags so that no finite integer ever collides with $\pm\infty$). A \emph{full slope query} \texttt{Query}$(s)$ returns the quadruple $\bigl(i^*, Y_{i^*}, M_Y(s), [\ell_{i^*}, u_{i^*})\bigr)$ where $i^* = W_Y(s)$.
\end{definition}

\subsection{Structured Piecewise-Affine Update Family and Parameters}

We support modifying $Y$ in place by adding structured integer-valued functions $f : \mathbb{Z} \to \mathbb{Z}$, updating $Y_i \leftarrow Y_i + f(x_i)$ for all $0 \le i < n$:

\begin{enumerate}[leftmargin=2.0em]
  \item \textbf{Global Affine Update (\texttt{Affine}$(a, d)$):} Given $a, d \in \mathbb{Z}$, sets $f(x) = a x + d$ for all $x \in \mathbb{Z}$.
  \item \textbf{General Discontinuous Multi-Breakpoint Update (\texttt{AddPiecewise}):} Given an initial integer affine line $L_0(x) = a_0 x + d_0$ and $k \ge 0$ strictly increasing breakpoints $\xi_1 < \xi_2 < \dots < \xi_k$ ($\xi_m \in \mathbb{Z}$), where each breakpoint $m \in \{1, \dots, k\}$ specifies a right-hand integer affine line $L_m(x) = a_m x + d_m$ and an optional independent point value $z_m \in \mathbb{Z} \cup \{\bot\}$, the function $f$ evaluates at any $x \in \mathbb{Z}$ as $f(x) = L_0(x)$ for all $x \in \mathbb{Z}$ when $k = 0$, and when $k \ge 1$ as:
  \begin{itemize}
    \item $L_0(x)$ if $x < \xi_1$;
    \item $z_m$ if $x = \xi_m$ and $z_m \neq \bot$, or $L_m(\xi_m)$ if $x = \xi_m$ and $z_m = \bot$;
    \item $L_m(x)$ if $\xi_m < x < \xi_{m+1}$ (with $\xi_{k+1} := +\infty$).
  \end{itemize}
  Breakpoints need not belong to the grid $X$, and consecutive lines $L_{m-1}, L_m$ need not agree at $\xi_m$. Special cases implemented directly on top of \texttt{AddPiecewise} (or its streaming template \texttt{run}) include single-pivot updates (\texttt{addPivot}, $k = 1$), continuous piecewise-linear splines (\texttt{addSpline}, specified online by target slopes $a_m$ at knots $\xi_m$ without pre-materializing intercepts), suffix step jumps $a \cdot \mathbf{1}[x \ge \xi]$ (\texttt{step}), isolated point impulses $a \cdot \mathbf{1}[x = \xi]$ (\texttt{pulse}), half-open interval affine additions on $[\ell, r)$ (\texttt{intervalAffine}), and the machine-survival demand kernel $\pm h_a(x)$ (\texttt{active}) where $h_a(x) := \mathbf{1}[x = a] + (x + 2 - a)\mathbf{1}[x > a]$.
\end{enumerate}

\begin{definition}[Structural Cuts $r$, Effective Transitions $r_{\mathrm{eff}}$, Localization Jumps $g$, and Sampled Secant Amplitude $\delta$]\label{def:update-params}
Consider compiling a $k$-breakpoint update $f$ onto the grid $X = (x_0, \dots, x_{n-1})$:
\begin{enumerate}[leftmargin=1.8em]
  \item \textbf{Structural Cut Count $r$, Effective Transitions $r_{\mathrm{eff}}$, and Cursor Jumps $g$:} Projecting the $k$ breakpoint declarations onto $X$ partitions $\{0, \dots, n-1\}$ into contiguous index runs: when $k = 0$, the single run starts at $0$ with line $L_0$; when $k \ge 1$, starting from initial run $(0, L_0)$, each declaration $\xi_m$ starts a new run at $j_m := \min\{\, j \in \{0, \dots, n\} : j = n \text{ or } x_j \ge \xi_m \,\}$ (if $j_m < n$), and if $j_m < n$ with $x_{j_m} = \xi_m$ and an explicit override $z_m \neq \bot$, a singleton run is started at $j_m$ and the right line $L_m$ starts another run at $j_m + 1$ (if $j_m + 1 < n$); multiple declarations landing on the same start index overwrite earlier ones at that index. Let $r \in [0, \min(2k, n-1)]$ be the number of \emph{distinct nonzero run start indices} in $R_{\mathrm{cut}} \subseteq \{1, \dots, n-1\}$ (index $0$ is never counted). Crucially, $r$ is a \emph{structural} parameter: even if adjacent runs happen to evaluate to identical affine values on $X$ (e.g., off-grid cancelling pulses), their distinct run starts are counted in $r$. For comparison when analyzing cancelling updates, let $r_{\mathrm{eff}} \in [0, r]$ denote the number of \emph{effective} non-affine transitions remaining on $X$ if algebraically identical adjacent grid runs were merged after single-sample-point slope normalization. Finally, when scanning $\xi_1 < \dots < \xi_k$ left-to-right from $j_0 := 0$ via lower-bound search on $X$, let $g := \bigl|\{1 \le m \le k : j_m > j_{m-1}\}\bigr| = \bigl|\{j_1, \dots, j_k\} \cap \{1, \dots, n\}\bigr| \in [0, \min(k, n)]$ be the number of \emph{strictly positive cursor advances}. Writing $J_{\mathrm{int}} := \{j_1, \dots, j_k\} \cap \{1, \dots, n-1\}$ gives $|J_{\mathrm{int}}| \in \{g - 1, g\}$ (or $0$ if $g = 0$). Because the last breakpoint landing at any $j \in J_{\mathrm{int}}$ starts a run at $j$ while all subsequent breakpoints satisfy $\xi_m > x_j$ and land at $\ge j + 1$, we have $J_{\mathrm{int}} \subseteq R_{\mathrm{cut}}$; conversely, every cut in $R_{\mathrm{cut}}$ belongs to $J_{\mathrm{int}}$, to $\{j + 1 : j \in J_{\mathrm{int}}\} \cap \{1, \dots, n-1\}$ (from interior point overrides), or to $\{1\}$ when an explicit override hits $x_0$ ($j_m = 0, z_m \neq \bot, n \ge 2$). This proves the exact universal bounds
  \[
    0 \le r_{\mathrm{eff}} \le r \le \min(2k, n - 1), \qquad
    0 \le g \le \min(k, n), \qquad
    g \le r + 1, \qquad
    r \le 2g + 1
  \]
  (with $r = 0$ when $k = 0$, and $r \le 2g$ whenever no breakpoint overrides $x_0$). Note that $r_{\mathrm{eff}}$ and $g$ are incomparable in general: off-grid cancelling pulses give $r_{\mathrm{eff}} = 0 < g = r$; on $X = (0, 1, 2, 3, 4)$, a single override $\xi_1 = 2, z_1 = 1$ with zero lines yields sampled values $(0, 0, 1, 0, 0)$ with $k = g = 1 < 2 = r = r_{\mathrm{eff}}$; and on $X = (0, 1, 2)$, a single override $\xi_1 = 0 = x_0, z_1 = 1$ with zero lines yields $(1, 0, 0)$ with $g = 0 < 1 = r = r_{\mathrm{eff}} = 2g + 1$.
  \item \textbf{Sampled Secant Amplitude $\delta$:} If $n = 1$, define $\delta(f) := 0$. If $n \ge 2$, let $s_{ij}(f) := \frac{f(x_j) - f(x_i)}{x_j - x_i}$ for $0 \le i < j < n$, and define the exact integer sampled secant amplitude
  \[
    \delta(f) = \delta_X(f) := \left\lceil \max_{0 \le i < j < n} s_{ij}(f) \right\rceil - \left\lfloor \min_{0 \le i < j < n} s_{ij}(f) \right\rfloor \;\in\; \mathbb{Z}_{\ge 0}.
  \]
\end{enumerate}
\end{definition}

\begin{lemma}[Adjacent-Grid Characterization of $\delta_X(f)$]\label{lem:adj-secant}
For any $n \ge 2$ and any $f : X \to \mathbb{Z}$, $\max_{i < j} s_{ij}(f) = \max_{0 \le p < n-1} s_{p, p+1}(f)$ and $\min_{i < j} s_{ij}(f) = \min_{0 \le p < n-1} s_{p, p+1}(f)$. Consequently, updates with identical samples on $X$ have the same $\delta_X$, independently of the pre-existing ordinates $Y$.
\end{lemma}
\begin{proof}
For any $0 \le i < j < n$, telescoping $f(x_j) - f(x_i) = \sum_{p=i}^{j-1} (x_{p+1} - x_p) s_{p, p+1}(f)$ expresses $s_{ij}(f)$ as a convex combination of $\{s_{p, p+1}(f)\}_{p=i}^{j-1}$ with positive weights $(x_{p+1} - x_p)/(x_j - x_i)$ summing to $1$. Thus every long secant lies between the minimum and maximum adjacent secants, and monotonicity of $\lceil \cdot \rceil$ and $\lfloor \cdot \rfloor$ preserves equality.
\end{proof}

\subsection{Computational, Arithmetic, and Space Models}\label{subsec:arith-model}

To prevent conflating exact-integer geometric invariants with conditional constant-word RAM operation counts or finite-width C++17 machine arithmetic, we separate three distinct models and never invoke a theorem in one model as an automatic proof in another:

\begin{enumerate}[leftmargin=1.8em]
  \item\label{item:model-i} \textbf{Model~I --- Exact-Integer Mathematical Model:} All geometric definitions, discrete winner cells, bridge rounding formulas ($\lfloor p/q \rfloor, \lceil p/q \rceil$ for $p \in \mathbb{Z}, q \in \mathbb{Z}_{>0}$), reversible link invariants, and stage-vector bounds are formulated over exact mathematical integers $\mathbb{Z}$ and exact rational secants $\mathbb{Q}$, with symbolic endpoints $\{-\infty, +\infty\}$ ordered outside $\mathbb{Z}$. As proved in Appendix~\ref{app:arith} (Theorem~\ref{thm:a2-join-ready}, Proposition~\ref{prop:a2-tightness-7}, and Corollary~\ref{cor:a2-tags-storage}), pointwise ordinate bounds hold on the decoded trace of Section~\ref{subsubsec:a2-physical}, including public construction commits, and same-stage secant bounds apply on common complete stages. Under \textbf{Model~A} ($B_{\mathrm{state}} \in \mathbb{Z}_{\ge 0}$, $H = 2^{B_{\mathrm{state}}}$, $|x_i| < H$, quiescent $|Y_i| < H^2$ and $|s_p(Y)| < H$), every complete stage vector and Join-Ready subtree merge satisfies $|s_{ij}| < 3 H$ and $|y_i| < 7 H^2$ with sharp scale-independent constant~$7$ (while open unjoined cross-seam secants satisfy $< 14 H^2 / (x_{i+1} - x_i)$); under \textbf{Model~B} (\textup{(C1)--(C4)} at $H_* = 2^{56}$), complete-stage and Join-Ready states satisfy $|s_{ij}| \le 3 H_*$ and $|y_i| \le 10 H_*^2$.
  \item\label{item:model-ii} \textbf{Model~II --- Abstract Constant-Word RAM and Bit-Complexity Model:} The core algorithmic time and space upper bounds in Sections~\ref{sec:base}--\ref{sec:multi} and~\ref{sec:apps} are \emph{conditional on the exact constant-word RAM premise}: they count exact operations on a RAM of word width $w$ assuming that (i)~grid, tree, and stream counters/indices ($O(\log(2n) + \log(k + 2))$ bits) and all represented scalar numerical operands and arithmetic intermediates ($B_{\mathrm{int}}$ bits) occupy $O(1)$ machine words, and (ii)~exact $+, -, \times, <$, signed floored/ceiled integer division with positive denominators, and word indexing execute in $O(1)$ worst-case time. (Section~\ref{sec:lowerbounds} states its own specialized sub-model premises separately: the online $w$-bit cell-probe model for Theorems~\ref{thm:lb-hinge}--\ref{thm:lb-candy}, Word-RAM SWAR operations for both parts of Theorem~\ref{thm:separations}, with a sublinear lookup table only for part~(1).) Specifically, under Model~A's quiescent endpoint invariant across all input interfaces---
  \begin{enumerate}[label=(\alph*), ref=\alph*, leftmargin=1.8em]
    \item\label{item:model-ii-piecewise} explicit piecewise-affine declarations (\texttt{add\-Piece\-wise}) with $|\xi_m| < H$, $|a_m| < H$, $|d_m| < H^2$, and $|z_m| < H^2$,
    \item\label{item:model-ii-spline} slope-target continuous spline streams (\texttt{add\-Spline}) with $|\xi_m|, |a_m| < H$ and $|d_0| < H^2$ (whose online recurrence $d_r = d_{r-1} + (a_{r-1} - a_r)\xi_r$ telescopes via summation by parts to $|d_r| < |d_0| + 4 H^2$ independently of $k$),
    \item\label{item:model-ii-active} kernel anchor $|a| < H$ (\texttt{active}), and
    \item\label{item:model-ii-affine} direct global affine declarations (\texttt{affine}$(t, b)$) with $|t| < 2 H$ and $|b| < 10 H^2$---
  \end{enumerate}
  maintaining canonicalized scalar leaf base ordinates ($\mathrm{tilt}_{\mathrm{leaf}} = \mathrm{shift}_{\mathrm{leaf}} = 0$, preserving the decoded value in Model~I and avoiding worst-case $\Theta(\log_2(U+1))$ bit growth from single-point cancellation) ensures along the logical schedule that all joined-node lazy tags, local cursor frames, differential-link steps, collection stack accumulators, Join-Ready bridges, normalized differences, separator heights, and stored base ordinates fit in $B_{\mathrm{int}} = 2 B_{\mathrm{state}} + O(1)$ bits independently of $n, k$, and $U$ (Corollary~\ref{cor:a2-tags-storage}(1); note that this relies explicitly on the quiescent return-state hypothesis, which per-call input guards alone do not guarantee). Thus a conservative word width $w \ge \max\{2 B_{\mathrm{state}},\ \lceil \log_2(2n) \rceil,\ \lceil \log_2(k + 2) \rceil\} + O(1)$ suffices for $O(1)$-word operand representation. Conversely, a constant-word operation bound does not by itself bound elapsed bit-level runtime under unbounded arbitrary-precision coefficients: when maximum operand bit-length $B_{\mathrm{int}}$ exceeds $w$, bit complexity multiplies by the chosen representation's addition, multiplication, division, and memory/indexing cost $O\bigl(B_{\mathrm{int}} + M(B_{\mathrm{int}}) + D(B_{\mathrm{int}})\bigr)$.
  \item\label{item:model-iii} \textbf{Model~III --- Concrete C++17 Fixed-Width Implementation Model:} Our C++17 reference implementation \texttt{ShenBaoC4} uses 32-bit \texttt{int} grid indices, 64-bit \texttt{std::size\_t} segment-tree and breakpoint-stream indices, dedicated non-numeric ternary endpoint tags (\texttt{Bound::tag} $\in \{-1, 0, +1\}$), leaf-folded \texttt{initial}$[\ell]$, and signed 128-bit scalar fields (\texttt{\_\_int128}). Mathematical Model~B (\textup{(C1)--(C4)} in Appendix~\ref{app:arith}) specifies a closed exact-integer domain; concrete fixed-width C++17 execution constitutes a distinct contract requiring representable indices (e.g., $1 \le n \le 2^{31} - 2$ in our checked header so $n + 1$ fits in signed 32-bit \texttt{int}), explicit per-entry parameter guards (such as half-open breakpoint bounds $\le 2 H_*$ and shift guards $\le 12 P_*$), and evaluation-order non-overflow or checked arithmetic across every C++ subexpression. Exact-arithmetic correctness in Model~I never automatically proves unchecked fixed-width C++17 safety.
  \item\label{item:model-space} \textbf{Space and Input-Sorting Conventions:} The data structure and all internal scratch buffers (including the $O(1 + r) \subseteq O(n)$ compiled run table and the $O(\log(2n))$ recursion stack) use $O(n)$ machine words; the caller's read-only $k$-element breakpoint slice is streamed via an index callback and never copied into an $\Omega(k)$-word internal array when $k \gg n$. Both $X$ and per-call breakpoints are assumed strictly increasing; unsorted inputs incur standard $O(n \log n)$ or $O(k \log k)$ sorting overhead separately. On general non-uniform sorted grids, coordinate breakpoints are localized via exponential-galloping + binary search (\texttt{ShenBaoC4::locate}; off-grid comparison witnesses in Appendix~\ref{app:witnesses} certify tightness of this concrete galloping routine rather than general decision-tree lower bounds), whereas pre-indexed grid inputs or uniform arithmetic grids allow $O(1)$ index computation per breakpoint.
\end{enumerate}
\section{Discrete Lower Envelopes and Reversible Bridge Trees}\label{sec:base}

\subsection{Integer Winner Cells and Non-Invariance under Ordinate Scaling}

Unlike continuous planar lower envelopes over $s \in \mathbb{R}$, integer-slope queries $s \in \mathbb{Z}$ induce discrete rounding thresholds and can suppress strict vertices of the real lower convex hull $V_{\mathbb{R}}(X, Y)$.

\begin{lemma}[Discrete Monotonicity and Non-Empty Half-Open Cells]\label{lem:discrete-cells}
For any $0 \le i < j < n$, define the integer overtake threshold
\[
  \sigma(i, j) := \left\lceil \frac{Y_j - Y_i}{x_j - x_i} \right\rceil \;\in\; \mathbb{Z}.
\]
\begin{enumerate}[leftmargin=1.8em]
  \item For every $s \in \mathbb{Z}$, $\phi_j(s; Y) \le \phi_i(s; Y)$ holds if and only if $s \ge \sigma(i, j)$; equivalently, $i$ strictly beats $j$ iff $s \le \sigma(i, j) - 1$.
  \item The rightmost winner map $s \mapsto W_Y(s)$ is non-decreasing on $\mathbb{Z}$, with $W_Y(s) = 0$ for all sufficiently negative $s \in \mathbb{Z}$ and $W_Y(s) = n - 1$ for all sufficiently large $s \in \mathbb{Z}$.
  \item List the visible indices in increasing order as $i_0,\ldots,i_{m-1}$, where $i_0=0$ and $i_{m-1}=n-1$. Each $I_Y(i_r)=[\ell_{i_r},u_{i_r})\cap\mathbb Z$ is nonempty. The outer endpoints are $\ell_{i_0}=-\infty$ and $u_{i_{m-1}}=+\infty$. The internal thresholds
  $u_{i_r}=\ell_{i_{r+1}}=\sigma(i_r,i_{r+1})$ for $0\le r<m-1$ are strictly increasing with $r$, so each interior cell has width at least one. For $m=1$ there is no internal threshold.
\end{enumerate}
\end{lemma}
\begin{proof}
Since $x_j - x_i \ge 1$, $Y_j - s x_j \le Y_i - s x_i \iff s(x_j - x_i) \ge Y_j - Y_i$. Because $s \in \mathbb{Z}$, this is equivalent to $s \ge \lceil (Y_j - Y_i)/(x_j - x_i) \rceil = \sigma(i, j)$, proving~(1). For $n=1$ the sole index wins on all of $\mathbb Z$, proving~(2) and~(3). For $n\ge 2$, suppose $s_1 < s_2$ and let $i = W_Y(s_1), j = W_Y(s_2)$. If $j < i$, optimality of $i$ at $s_1$ (with rightmost tie-breaking) gives $Y_i - s_1 x_i \le Y_j - s_1 x_j$, so $(s_2 - s_1)(x_i - x_j) > 0$ implies $Y_i - s_2 x_i < Y_j - s_2 x_j$, contradicting optimality of $j$ at $s_2$; moreover, $0$ strictly beats every $j > 0$ for $s \le \min_{j>0}(\sigma(0, j) - 1)$ and $n - 1$ beats or ties every $i < n - 1$ for $s \ge \max_{i < n-1}\sigma(i, n - 1)$. For~(3), monotonicity partitions $\mathbb Z$ into the nonempty cells of the visible indices, in their listed order. At an internal boundary $b=u_{i_r}=\ell_{i_{r+1}}$, index $i_r$ wins at $b-1$ and $i_{r+1}$ wins at $b$. Part~(1) gives $b-1<\sigma(i_r,i_{r+1})\le b$, so this integer threshold equals $b$.
\end{proof}

\begin{proposition}[Real Hull Inclusion and Ordinate-Scaling Non-Invariance]\label{prop:scale-noninvariance}
Let $V_{\mathbb{R}}(X, Y)$ be the set of indices of points that uniquely minimize $Y_i - \alpha x_i$ for some real $\alpha \in \mathbb{R}$, or are the rightmost minimizer along a collinear lower-hull facet of integer slope. Then $C_{\mathbb{Z}}(X, Y) \subseteq V_{\mathbb{R}}(X, Y)$ and $C_{\mathbb{Z}}(M X, M Y) = C_{\mathbb{Z}}(X, Y)$ for every integer $M \ge 1$. However, scaling ordinates alone ($Y \mapsto M Y$ with $X$ fixed) does \emph{not} preserve $C_{\mathbb{Z}}$:
\begin{itemize}[leftmargin=1.8em]
  \item On $X = (0, 2, 4)$ and $Y = (0, 1, 3)$, index $1$ is a strict vertex of $V_{\mathbb{R}}(X, Y)$ (optimal on $\alpha \in (1/2, 1)$), yet $\sigma(0, 1) = \lceil 1/2 \rceil = 1 = \lceil 2/2 \rceil = \sigma(1, 2)$, so $I_Y(1) = [1, 1) \cap \mathbb{Z} = \emptyset$ and $C_{\mathbb{Z}}(X, Y) = \{0, 2\}$. Doubling ordinates to $2Y = (0, 2, 6)$ yields $\sigma(0, 1) = 1 < 2 = \sigma(1, 2)$, making index $1$ win at $s = 1$ ($C_{\mathbb{Z}}(X, 2Y) = \{0, 1, 2\}$).
  \item More generally, for $n \ge 3$ on $X = (0, 2n, 4n, \dots, 2n(n-1))$ and $Y_i = i(i-1)$, $|C_{\mathbb{Z}}(X, Y)| = 3$ whereas $|C_{\mathbb{Z}}(X, 2n Y)| = n = |V_{\mathbb{R}}(X, Y)|$.
\end{itemize}
\end{proposition}
\begin{proof}
Any point strictly above the real lower hull is strictly dominated by a convex combination of two hull vertices at every $s \in \mathbb{Z}$, and any non-rightmost interior point of a collinear real facet loses at the facet slope by rightmost tie-breaking and strictly loses elsewhere; thus $C_{\mathbb{Z}}(X, Y) \subseteq V_{\mathbb{R}}(X, Y)$. Simultaneous scaling $(M X, M Y)$ leaves $(M Y_j - M Y_i)/(M x_j - M x_i)$ unchanged. On $X = (0, 2n, \dots, 2n(n-1))$ with $Y_i = i(i-1)$, every consecutive pair $(i-1, i)$ ($1 \le i \le n-1$) has real secant $(Y_i - Y_{i-1})/(2n) = (i-1)/n$ and integer overtake threshold $\sigma(i-1, i) = \lceil (i-1)/n \rceil$. Thus each interior point $1 \le i \le n-2$ has candidate integer interval $[\sigma(i-1, i), \sigma(i, i+1)) \cap \mathbb{Z} = \bigl[\lceil (i-1)/n \rceil,\ \lceil i/n \rceil\bigr) \cap \mathbb{Z}$, which equals $[0, 1) \cap \mathbb{Z} = \{0\}$ when $i = 1$ (where $i = 1$ ties $i = 0$ and wins by rightmost tie-breaking) and $[1, 1) \cap \mathbb{Z} = \emptyset$ for all $2 \le i \le n-2$, leaving $C_{\mathbb{Z}}(X, Y) = \{0, 1, n-1\}$. Multiplying $Y$ by $2n$ shifts consecutive secants to $2(i-1) \in \mathbb{Z}$, giving every index $0 \le i < n$ a non-empty integer cell.
\end{proof}

\subsection{Bridges, Affine-Covariant Residual Links, and Reversible Splicing}

Partition a contiguous index range $[lo, hi]$ ($lo < hi$) at $mid = \lfloor (lo + hi)/2 \rfloor$ into left child $A = [lo, mid]$ and right child $B = [mid+1, hi]$.

\begin{lemma}[Exact Integer Bridge Formula]\label{lem:bridge-formula}
There exists a unique integer $b_v \in \mathbb{Z}$---called the \emph{bridge} of $(A, B)$---such that $W_{A \cup B}(s) \in A$ for all $s < b_v$ and $W_{A \cup B}(s) \in B$ for all $s \ge b_v$. Explicitly,
\[
  b_v \;=\; \left\lceil \min_{j \in B} \max_{i \in A} \frac{Y_j - Y_i}{x_j - x_i} \right\rceil \;=\; \sigma\bigl(W_A(b_v - 1),\ W_B(b_v)\bigr).
\]
\end{lemma}
\begin{proof}
For every $i \in A$ and $j \in B$, $x_j - x_i \ge 1$, so $\min_{j \in B}(Y_j - s x_j) - \min_{i \in A}(Y_i - s x_i)$ is strictly decreasing in $s$ and tends to $\mp\infty$ as $s \to \pm\infty$. Under rightmost tie-breaking, $B$ wins at integer $s$ iff $\exists j \in B,\ \forall i \in A,\ s \ge \sigma(i, j)$, i.e., $s \ge \min_{j \in B} \max_{i \in A} \sigma(i, j) = \lceil \min_{j \in B} \max_{i \in A} (Y_j - Y_i)/(x_j - x_i) \rceil$. At $s = b_v - 1$, $l^* := W_A(b_v - 1)$ strictly beats every $j \in B$ (including $r^* := W_B(b_v)$), so $b_v - 1 < \sigma(l^*, r^*)$; at $s = b_v$, $r^*$ beats or ties every $i \in A$ (including $l^*$), so $b_v \ge \sigma(l^*, r^*)$. Hence $b_v = \sigma(l^*, r^*)$.
\end{proof}

\paragraph{Node and Link Representation.}
We build a static balanced binary segment tree $\mathcal{T}$ over $[0, n-1]$. A \emph{cursor} $c = (\mathrm{id}, \mathrm{low}, \mathrm{high}, y)$ represents a visible vertex $\mathrm{id} \in [0, n-1]$ together with its current ordinate $y$ and winning interval $[\mathrm{low}, \mathrm{high})$. Globally, an array \texttt{links}$[0 \dots n-1]$ stores doubly-linked list fields $(\mathrm{prev}, \mathrm{next}, \mathrm{width}, \mathrm{resid})$: if vertex $j$ immediately follows $i$ along a chain splitting at integer slope $b = \sigma(i, j)$, then $\mathrm{links}[i].\mathrm{next} = j$, $\mathrm{links}[j].\mathrm{prev} = i$, $\mathrm{links}[i].\mathrm{width} = b - \mathrm{low}(i)$ (when $\mathrm{prev}(i) \neq -1$), and
\[
  \mathrm{links}[i].\mathrm{resid} := y_j - y_i - b (x_j - x_i) \;\in\; \bigl(-(x_j - x_i),\ 0\bigr].
\]
Notice two crucial arithmetic and geometric properties of $\mathrm{width}$ and $\mathrm{resid}$:
\begin{enumerate}[leftmargin=1.8em]
  \item \textbf{Strict Affine Invariance:} Adding $a x + d$ uniformly to every point in a subtree shifts every finite cell threshold and bridge by $+a$ ($b' = b + a$) and shifts $y_k' = y_k + a x_k + d$. Both $\mathrm{width}' = (b + a) - (\mathrm{low}(i) + a) = \mathrm{width}$ and $\mathrm{resid}' = (y_j - y_i + a(x_j - x_i)) - (b + a)(x_j - x_i) = \mathrm{resid}$ remain \emph{identically unchanged}. Thus a subtree-wide affine update (\texttt{apply}$(v, a, d)$) touches only $O(1)$ fields at the subtree root $v$ (\texttt{tilt}, \texttt{shift}, and, if $v$ is internal, \texttt{bridge} and its two junction cursors; at a leaf, it updates the single base ordinate).
  \item \textbf{Non-Drifting Boundedness and $O(1)$ Stepping:} Because $b = \lceil (y_j - y_i)/(x_j - x_i) \rceil$, $\mathrm{resid}$ never drifts with cumulative updates and always lies in $(-(x_j - x_i), 0]$. Given a valid cursor $c$ at $i$ with upper endpoint $b = \mathrm{high}(i)$, advancing one step right to $j = \mathrm{next}(i)$ recovers $y_j = y_i + b(x_j - x_i) + \mathrm{links}[i].\mathrm{resid}$, $\mathrm{low}(j) = b$, and $\mathrm{high}(j) = b + \mathrm{links}[j].\mathrm{width}$ (or $+\infty$ if $\mathrm{next}(j) = -1$) in $O(1)$ exact additions and one multiplication; stepping left to $\mathrm{prev}(i)$ is symmetric.
\end{enumerate}

In \texttt{ShenBaoC4} (inheriting \texttt{ShenBaoC}), each tree node $v$ stores $(\mathrm{bridge}_v, \mathrm{tilt}_v, \mathrm{shift}_v)$ (where $\mathrm{bridge}_v$ is expressed in $v$'s post-tag frame, inclusive of $\mathrm{tilt}_v$), the \emph{unclipped} child junction cursors $\mathrm{leftEnd}_v$ (for $l^* = W_{2v}(b_v - 1)$ in $2v$) and $\mathrm{rightStart}_v$ (for $r^* = W_{2v+1}(b_v)$ in $2v+1$, clipping $\mathrm{high}(l^*)$ or $\mathrm{low}(r^*)$ against $b_v$ on the fly whenever traversing $v$'s spliced chain), and backup copies $(\mathrm{undoLeft}_v, \mathrm{undoRight}_v)$ of $\mathrm{links}[l^*]$ and $\mathrm{links}[r^*]$ prior to splicing. Calling \texttt{join}$(v, b_v, l, r)$ saves those two link records and splices $l \leftrightarrow r$ in $O(1)$ time; calling \texttt{split}$(v)$ restores $\mathrm{links}[l.\mathrm{id}] = \mathrm{undoLeft}_v$ and $\mathrm{links}[r.\mathrm{id}] = \mathrm{undoRight}_v$ (leaving $\mathrm{leftEnd}_v$ and $\mathrm{rightStart}_v$ holding the unclipped child cursors) and pushes $(\mathrm{tilt}_v, \mathrm{shift}_v)$ to $2v$ and $2v+1$ in $O(1)$ time. As long as ancestors are split top-down before descendants and rejoined bottom-up in reverse LIFO order, child chains are restored identically.

\subsection{Linear-Time Initialization, Materialization, Rebuild, and \texorpdfstring{$O(\log n)$}{O(log n)} Query}

\begin{theorem}[Reversible Base Operations]\label{thm:reversible-build}
Given a pre-sorted grid $X \in \mathbb{Z}^n$ ($n \ge 1$) and arbitrary initial ordinates $Y \in \mathbb{Z}^n$ under the exact constant-word RAM premise (Section~\ref{subsec:arith-model}, item~\ref{item:model-ii}):
\begin{enumerate}[leftmargin=1.8em]
  \item \texttt{Init}$(X, Y)$, full ordinate extraction \texttt{Materialize}$()$, and full in-place \texttt{Rebuild}$(Y^{\mathrm{new}})$ each run in \textbf{deterministic worst-case $O(n)$ time};
  \item \texttt{Affine}$(a, d)$ runs in \textbf{deterministic worst-case $O(1)$ time};
  \item Full-cell \texttt{Query}$(s)$ runs in \textbf{deterministic worst-case $O(\log(2n))$ time};
  \item Total storage and internal workspace is \textbf{$O(n)$ words}.
\end{enumerate}
\end{theorem}
\begin{proof}
\emph{Query and Global Affine:} \texttt{Affine}$(a, d)$ applies \texttt{apply} at the root in $O(1)$ time. For \texttt{Query}$(s)$ (\texttt{supportCursor} at $v = 1$), we descend from the root with accumulated ancestor tags $(t, b) \leftarrow (0, 0)$ and global cell $[\ell, u) \leftarrow (-\infty, +\infty)$. At each internal node $v$, its true global bridge is $B = t + \mathrm{bridge}_v$; we accumulate $t \leftarrow t + \mathrm{tilt}_v, b \leftarrow b + \mathrm{shift}_v$, and if $s < B$ we intersect $u \leftarrow \min(u, B)$ and go left to $2v$, else we intersect $\ell \leftarrow \max(\ell, B)$ and go right to $2v+1$. Reaching leaf $i^*$ in $\le \lceil \log_2 n \rceil$ steps yields $i^* = W_Y(s)$ by Lemma~\ref{lem:bridge-formula}, true ordinate $Y_{i^*} = \mathrm{initial}[i^*] + (t + \mathrm{tilt}_{\mathrm{leaf}}) x_{i^*} + b + \mathrm{shift}_{\mathrm{leaf}}$, minimum value $Y_{i^*} - s x_{i^*}$, and exact cell $[\ell, u)$ because $I_Y(i^*)$ is precisely the intersection of the discrete bridge half-spaces where $i^*$ beats each sibling subtree along its root-to-leaf path.

\emph{Linear Bottom-Up Build, Stopping Certificate, Materialization, and Rebuild:} At a leaf $lo = hi$, \texttt{build} returns the single cursor $(lo, -\infty, +\infty, Y_{lo})$ in $O(1)$ time. Now consider an internal node $v$ partitioning $I_v = [lo, hi]$ ($lo < hi$) into $A = [lo, mid]$ ($2v$) and $B = [mid+1, hi]$ ($2v+1$), where recursive calls on $2v$ and $2v+1$ have returned valid chains over $C_{\mathbb{Z}}(A) = (i_0 < \dots < i_{p-1})$ ($p \ge 1$, child cells $[\mathrm{low}_A(i_\alpha), \mathrm{high}_A(i_\alpha))$) and $C_{\mathbb{Z}}(B) = (j_0 < \dots < j_{q-1})$ ($q \ge 1$, child cells $[\mathrm{low}_B(j_\beta), \mathrm{high}_B(j_\beta))$), together with their extreme cursors $(\mathrm{first}_L, \mathrm{last}_L)$ and $(\mathrm{first}_R, \mathrm{last}_R)$. Initialize $\alpha \leftarrow p - 1$ ($l = i_{p-1} = \mathrm{last}_L$) and $\beta \leftarrow 0$ ($r = j_0 = \mathrm{first}_R$), and repeat with $b := \sigma(l, r) \in \mathbb{Z}$:
\begin{itemize}[leftmargin=1.8em]
  \item \emph{Left discard:} If $\mathrm{low}_A(l) \neq -\infty$ and $b \le \mathrm{low}_A(l)$, step $l \leftarrow \mathrm{walk}(l, \mathrm{low}_A(l) - 1)$ ($\alpha \leftarrow \alpha - 1$);
  \item \emph{Right discard:} Else if $\mathrm{high}_B(r) \neq +\infty$ and $b \ge \mathrm{high}_B(r)$, step $r \leftarrow \mathrm{walk}(r, \mathrm{high}_B(r))$ ($\beta \leftarrow \beta + 1$);
  \item \emph{Terminate:} Otherwise stop and invoke \texttt{join}$(v, b, l, r)$.
\end{itemize}
Notice that Lemma~\ref{lem:bridge-formula} alone cannot certify the stopping rule via its converse: on $X = (0, 1, 2), Y = (0, 0, 1)$ with $A = \{0\}, B = \{1, 2\}$, candidate $b = 1$ satisfies $l = W_A(0) = 0$, $r = W_B(1) = 2$, and $\sigma(0, 2) = \lceil 1/2 \rceil = 1 = b$, whereas the true bridge is $b_v = 0$ (where \texttt{build} actually stops without advancing $r$ past~$1$). Instead, we establish three loop invariants prior to each iteration:
\begin{enumerate}[label=\textbf{(B\arabic*)}, leftmargin=2.4em]
  \item \emph{Endpoint bracket:} $b \le \mathrm{high}_A(l)$ and $b \ge \mathrm{low}_B(r)$;
  \item \emph{Eliminated $A$-suffix:} Every $i_{\alpha'}$ with $\alpha' > \alpha$ satisfies $i_{\alpha'} \notin C_{\mathbb{Z}}(A \cup B)$;
  \item \emph{Eliminated $B$-prefix:} Every $j_{\beta'}$ with $\beta' < \beta$ satisfies $j_{\beta'} \notin C_{\mathbb{Z}}(A \cup B)$.
\end{enumerate}
At initialization ($\alpha = p - 1, \beta = 0$), $\mathrm{high}_A(i_{p-1}) = +\infty$ and $\mathrm{low}_B(j_0) = -\infty$ give \textbf{(B1)}, while \textbf{(B2)}--\textbf{(B3)} are vacuous. We verify preservation across both discard branches:
\begin{itemize}[leftmargin=1.8em]
  \item \emph{Preservation under a left step ($\mathrm{low}_A(l) \in \mathbb{Z}$ and $b \le c_L := \mathrm{low}_A(l)$):} Since $\mathrm{low}_A(l) > -\infty$, $\alpha \ge 1$ and $l' := i_{\alpha-1}$ exists with $\mathrm{high}_A(l') = c_L = \sigma(l', l)$. For every integer $s < c_L = \sigma(l', l)$, Lemma~\ref{lem:discrete-cells}(1) gives $\phi_{l'}(s) < \phi_l(s)$ ($l'$ strictly beats $l$); for every integer $s \ge c_L$, we have $s \ge c_L \ge b = \sigma(l, r)$ with $l < r$, so Lemma~\ref{lem:discrete-cells}(1) gives $\phi_r(s) \le \phi_l(s)$ ($r \in B$ beats or rightmost-ties $l$). Hence $l$ wins at no integer slope in $A \cup B$, proving \textbf{(B2)} for $\alpha - 1$. Moreover, writing $x_r - x_{l'} = (x_l - x_{l'}) + (x_r - x_l)$ with positive weights $\lambda := (x_l - x_{l'})/(x_r - x_{l'}) \in (0, 1)$ and $1 - \lambda \in (0, 1)$, we have $(Y_l - Y_{l'})/(x_l - x_{l'}) \in (c_L - 1, c_L] \subseteq (b - 1, c_L]$ and $(Y_r - Y_l)/(x_r - x_l) \in (b - 1, b] \subseteq (b - 1, c_L]$; hence their convex combination $(Y_r - Y_{l'})/(x_r - x_{l'})$ lies strictly in $(b - 1, c_L]$. Because $b - 1$ and $c_L$ are integers, its ceiling $b' = \sigma(l', r)$ satisfies $b \le b' \le c_L = \mathrm{high}_A(l')$ and $b' \ge b \ge \mathrm{low}_B(r)$, preserving \textbf{(B1)}.
  \item \emph{Preservation under a right step ($\mathrm{high}_B(r) \in \mathbb{Z}$ and $b \ge c_R := \mathrm{high}_B(r)$):} Since $\mathrm{high}_B(r) < +\infty$, $\beta \le q - 2$ and $r' := j_{\beta+1}$ exists with $\mathrm{low}_B(r') = c_R = \sigma(r, r')$. For every integer $s < c_R$, $s \le c_R - 1 \le b - 1 = \sigma(l, r) - 1$, so Lemma~\ref{lem:discrete-cells}(1) gives $\phi_l(s) < \phi_r(s)$ ($l \in A$ strictly beats $r$); for every integer $s \ge c_R = \sigma(r, r')$ with $r < r'$, Lemma~\ref{lem:discrete-cells}(1) gives $\phi_{r'}(s) \le \phi_r(s)$ ($r' \in B$ beats or rightmost-ties $r$). Hence $r \notin C_{\mathbb{Z}}(A \cup B)$, proving \textbf{(B3)} for $\beta + 1$. Furthermore, $(Y_{r'} - Y_l)/(x_{r'} - x_l)$ is a positive-weight convex combination of $(Y_r - Y_l)/(x_r - x_l) \in (b - 1, b] \subseteq (c_R - 1, b]$ and $(Y_{r'} - Y_r)/(x_{r'} - x_r) \in (c_R - 1, c_R] \subseteq (c_R - 1, b]$, so it lies strictly in $(c_R - 1, b]$; taking $\lceil \cdot \rceil$ yields $\mathrm{low}_B(r') = c_R \le b' = \sigma(l, r') \le b \le \mathrm{high}_A(l)$, preserving \textbf{(B1)}.
\end{itemize}

The left test uses the lower endpoint of the current left cell because the walk moves to its predecessor. The right test uses the upper endpoint of the current right cell because the walk moves to its successor. Both tests include equality. A singleton child has the entire integer line as its cell and can never be moved. The argument only uses the strict separation of the child abscissae and permits unequal child sizes.

\emph{Termination and Bridge Certificate via Retained Prefix/Suffix Monotonicity:} Each step decrements $\alpha$ or increments $\beta$, terminating in at most $(p - 1) + (q - 1)$ steps with \textbf{(B1)}--\textbf{(B3)} and neither discard condition active: $\mathrm{low}_A(l) < b \le \mathrm{high}_A(l)$ (so $b - 1 \in I_A(l)$, i.e., $l = W_A(b - 1)$) and $\mathrm{low}_B(r) \le b < \mathrm{high}_B(r)$ (so $b \in I_B(r)$, i.e., $r = W_B(b)$).
\begin{itemize}[leftmargin=1.8em]
  \item \emph{At slope $b - 1$:} Suppose for contradiction that $W_{A \cup B}(b - 1) \in B$. Then $w := W_{A \cup B}(b - 1) = W_B(b - 1) \in C_{\mathbb{Z}}(A \cup B) \cap C_{\mathbb{Z}}(B)$. Monotonicity of $W_B$ (Lemma~\ref{lem:discrete-cells}(2)) gives $w = W_B(b - 1) \le W_B(b) = j_\beta = r$, while \textbf{(B3)} excludes every $j_{\beta'}$ with $\beta' < \beta$ from $C_{\mathbb{Z}}(A \cup B)$, forcing $w = r$ and hence $\phi_r(b - 1) \le \phi_l(b - 1)$---contradicting $b - 1 \le \sigma(l, r) - 1 \iff \phi_l(b - 1) < \phi_r(b - 1)$. Thus $W_{A \cup B}(b - 1) \in A$ (and equals $W_A(b - 1) = l$).
  \item \emph{At slope $b$:} Suppose for contradiction that $W_{A \cup B}(b) \in A$. Then $w' := W_{A \cup B}(b) = W_A(b) \in C_{\mathbb{Z}}(A \cup B) \cap C_{\mathbb{Z}}(A)$. Monotonicity of $W_A$ gives $w' = W_A(b) \ge W_A(b - 1) = i_\alpha = l$, while \textbf{(B2)} excludes every $i_{\alpha'}$ with $\alpha' > \alpha$ from $C_{\mathbb{Z}}(A \cup B)$, forcing $w' = l$ and hence $\phi_l(b) < \phi_r(b)$ (strict, since $l < r$ under rightmost tie-breaking)---contradicting $b = \sigma(l, r) \implies \phi_r(b) \le \phi_l(b)$. Thus $W_{A \cup B}(b) \in B$ (and equals $W_B(b) = r$).
\end{itemize}
The retained-chain argument is essential. For example, with $X=(0,1,2)$, $Y=(0,0,1)$ and children $\{0\},\{1,2\}$, the candidate $b=1$ satisfies $b=\sigma(W_A(b-1),W_B(b))$, but the true bridge is $0$ since index $1$ wins the tie at $0$. The merge itself starts at $(l,r)=(0,1)$ and stops at $0$. By uniqueness of the bridge threshold in Lemma~\ref{lem:bridge-formula}, $W_{A \cup B}(b - 1) \in A$ and $W_{A \cup B}(b) \in B$ uniquely certify $b = b_v$, with junction winners $l = W_A(b_v - 1)$ and $r = W_B(b_v)$. Furthermore, every retained $i_{\alpha'}$ ($\alpha' < \alpha$) keeps its non-empty cell $I_A(i_{\alpha'}) \subseteq (-\infty, \mathrm{low}_A(l)) \subseteq (-\infty, b_v)$, $l$ has non-empty cell $[\mathrm{low}_A(l), b_v) \cap \mathbb{Z} \ni b_v - 1$, $r$ has non-empty cell $[b_v, \mathrm{high}_B(r)) \cap \mathbb{Z} \ni b_v$, and every retained $j_{\beta'}$ ($\beta' > \beta$) keeps $I_B(j_{\beta'}) \subseteq [\mathrm{high}_B(r), +\infty) \subseteq [b_v, +\infty)$. Thus $C_{\mathbb{Z}}(I_v) = \{i_0, \dots, i_\alpha, j_\beta, \dots, j_{q-1}\}$ holds with equality, and the exact number of walk steps at $v$ is $|C_{\mathbb{Z}}(2v)| + |C_{\mathbb{Z}}(2v+1)| - |C_{\mathbb{Z}}(I_v)|$. Summing over all internal nodes of $\mathcal{T}$ telescopes across the $n$ singleton leaves ($|C_{\mathbb{Z}}(\{i\})| = 1$) to exact total walk count $n - |C_{\mathbb{Z}}(X, Y)| \le n - 1$, plus $O(1)$ per-node overhead across $O(n)$ nodes, proving deterministic worst-case $O(n)$ \texttt{build} time. \texttt{Materialize} performs one top-down DFS accumulating $(\mathrm{tilt}, \mathrm{shift})$ without splitting links in $O(n)$ time, and \texttt{Rebuild} overwrites \texttt{initial}, clears nodes/links in $O(n)$ time, and runs \texttt{build}.
\end{proof}
\section{Bounded-Amplitude Structured Updates}\label{sec:bounded}

We now show why a single-breakpoint structured update whose sampled secant amplitude $D = \delta_X(f)$ is bounded does \emph{not} require $O(\log n)$ bridge search per tree level, achieving deterministic worst-case $O(\log(2n))$ time under the exact constant-word RAM premise when $D = O(1)$.

\subsection{Projected Group Boundaries and Radius-Cached Cursor Recovery}

Consider a subtree $I_v = [lo, hi]$ and an anchor index $e \in [lo, hi]$ partitioning $I_v$ into three contiguous index groups: left group $L = [lo, e-1]$, singleton anchor $E = \{e\}$, and right group $R = [e+1, hi]$. Suppose an \emph{elementary unit suffix update} $w$ adds $0$ on $L$, an integer $\beta$ at $e$, and an affine function $\alpha x + \tau$---equivalently $\alpha(x - x_e) + \gamma$, where the tail offset $\gamma := \tau + \alpha x_e \in \mathbb{Z}$ need not equal the anchor shift $\beta$---on $R$, such that $\alpha \in \{-1, 0, +1\}$ and every sampled secant of $w$ on $I_v$ lies in $[-\eta, +\eta]$ with $\eta \in \{1, 2\}$ (specifically $\gamma = \beta$ with $\eta = 1$ in the unit suffix rounds of Lemma~\ref{lem:unit-decomp}, and $\beta = \pm 1, \gamma = \pm 2$ with $\eta = 2$ when $x_e = a$, or $\beta = \gamma = \pm(x_e + 2 - a)$ across the off-grid gap $x_{e-1} < a < x_e$ with $\eta \le 2$, for $\pm h_a$).

\begin{lemma}[Projected Group Boundaries and Bounded Bridge Drift]\label{lem:proj-boundaries}
Define $p_v \in \mathbb{Z} \cup \{-\infty, +\infty\}$ as the first integer slope $s$ at which $W_{I_v}(s) \ge e$, and $u_v \in \mathbb{Z} \cup \{-\infty, +\infty\}$ as the first integer slope $s$ at which $W_{I_v}(s) > e$ (at the anchor leaf $lo = hi = e$, $L = R = \emptyset$ gives $p_v = -\infty$ and $u_v = +\infty$).
\begin{enumerate}[leftmargin=1.8em]
  \item $p_v \le u_v$, and the global winners in $I_v$ belong to $L$ on $(-\infty, p_v)$, to $E$ on $[p_v, u_v)$, and to $R$ on $[u_v, +\infty)$. When $L$ and $R$ are both non-empty, let $P, U, C$ be the pairwise bridges of $(L, E)$, $(E, R)$, and $(L, R)$, respectively; then
  \[
    p_v = \min(P, C), \qquad u_v = \max(U, C),
  \]
  so even when $E$ is hidden ($P > U \implies p_v = u_v = C$), both projected boundaries coincide with the true switch $C$ between $L$ and $R$. Moreover, if $e$ lies in $2v$ (resp.\ $2v+1$) and $b_v$ is $v$'s bridge, then $p_v = \min(p_{2v}, b_v), u_v = \min(u_{2v}, b_v)$ (resp.\ $\max(p_{2v+1}, b_v), \max(u_{2v+1}, b_v)$).
  \item Under any update $w$ whose sampled secants on $I_v$ all lie in $[-\eta, +\eta]$ with $\eta \in \{1, 2\}$, every cut bridge---including $b_v$ and finite endpoints of $p_v, u_v$---shifts by at most $\eta$ integers ($|b_v^{\mathrm{new}} - b_v^{\mathrm{old}}| \le \eta$).
  \item \textbf{(Far-Field Cursor Certificate and Radius-$4/8$ Recovery):} Suppose $\eta \le 2$ and each group $G \in \{L, E, R\}$ undergoes an internal affine slope shift $t_G \in \{-1, 0, +1\}$. If the active child returns its new projected boundaries $(p', u')$ together with full new cursors at every integer slope within distance $4$ of each finite boundary in $\{p', u'\}$ (an empty table at the anchor leaf where $p' = -\infty, u' = +\infty$), and if parent $v$ first executes \texttt{split}$(v)$ and caches old child cursors post-split, pre-round on $[B_0 - 8, B_0 + 8]$ around $B_0 = b_v^{\mathrm{old}}$ before mutating the active child, then $v$ can compute $b_v^{\mathrm{new}}$, splice $2v$ and $2v+1$, and populate $v$'s own boundary cursor table in \textbf{worst-case $O(1)$ word operations}.
\end{enumerate}
\end{lemma}
\begin{proof}
(1) Winner $W_{I_v}(s) \ge e$ holds iff either $E$ beats/ties $L$ ($s \ge P$) or $R$ beats/ties $L$ ($s \ge C$), giving $p_v = \min(P, C)$; $W_{I_v}(s) > e$ holds iff $R$ beats/ties both $E$ ($s \ge U$) and $L$ ($s \ge C$), giving $u_v = \max(U, C)$. At parent $v$, slopes $s < b_v$ draw winners from $2v$ and slopes $s \ge b_v$ from $2v+1$, yielding the $\min/\max$ projection rules directly.

(2) In Lemma~\ref{lem:bridge-formula}, adding $w$ perturbs every pairwise secant $(Y_j - Y_i)/(x_j - x_i)$ by $s_{ij}(w) \in [-\eta, +\eta]$; since $\eta \in \mathbb{Z}$, $\min\max$ and $\lceil \cdot \rceil$ change by at most $\eta$.

(3) Take any query slope $s$ at distance $> 4$ from both finite values in $\{p', u'\}$, and let $G \in \{L, E, R\}$ be the group containing $s$ in the new partition $(-\infty, p'), [p', u'), [u', +\infty)$. Because each finite group boundary moved by at most $\eta \le 2$ and $|t_G| \le 1$, the pre-update slope $s - t_G$ lies strictly inside $G$'s old global interval. Within $G$, the perturbation is purely affine of slope $t_G$, so relative order is invariant and the winning vertex identity at $s$ equals the old winner identity at $s - t_G$. Its new full cell is $J \cap B_G$, whereas translating its old full cursor gives $J \cap A_G$, where $J$ is its translated intra-group cell and $A_G, B_G$ are the translated-old and new global group intervals. Corresponding finite endpoints of $A_G$ and $B_G$ differ by at most $\eta + |t_G| \le 3$; hence $J \cap B_G \neq J \cap A_G$ only if $J \cap B_G$ reaches within $3$ (left end) or $4$ (right end) integers of a finite endpoint of $B_G$, in which case that vertex identity already appears with its exact full cell in the radius-$4$ boundary table. At parent $v$, testing $s \in [B_0 - 2, B_0 + 1]$ locates $b_v^{\mathrm{new}} \in [B_0 - 2, B_0 + 2]$, and every old child query needed within distance $4$ of $b_v^{\mathrm{new}}$ (including the left splice probe at $b_v^{\mathrm{new}} - 1$) maps to an old slope within $4 + \eta + 1 \le 7 \le 8$ of $B_0$, covered by the post-split, pre-round $[B_0 - 8, B_0 + 8]$ window. The $17$ entries count sampled slopes. Count one movement each time a cursor traverses a predecessor or successor link, including repeated traversals. After the split the left and right cursors start at winners for $B_0-1$ and $B_0$, respectively. The snapshot first walks to $B_0-8$, then sweeps to $B_0+8$. Between consecutive integer slopes a walk crosses at most one link, since every intermediate visible cell contains an integer. The initial walks cost at most $7$ and $8$ movements, and each sweep costs at most $16$. Thus the two tables require at most $23$ and $24$ movements, respectively, or $47$ in total, in $O(1)$ time.

These counts are attained for this scan. Take $x_i=i$ for $0\le i<34$ and $Y_i=j(j+1)/2-8j$ with $j=i\bmod17$. The right block is a translate of the left by $17$, so their objective minima differ by $-17s$ and $B_0=0$. In each block the successive differences are $j-8$ for $1\le j\le16$. At slopes $-8,\ldots,8$ the rightmost winners have local indices $0,\ldots,16$. The two walks therefore start at local indices $7$ and $8$, reach $0$, and end at $16$. This shows sharpness for the stated scan order. Complete endpoint and center-routing verification is given in Appendix~\ref{app:radius-detail}.
\end{proof}

\subsection{Single-Sample Normalization and Unit Suffix Decomposition}

Now consider a general single-breakpoint update \texttt{addPivot}$(p, L, z, R)$ adding integer affine line $L$ on $x < p$, optional value $z$ at $x = p$, and affine line $R$ on $x > p$, with sampled secant amplitude $D = \delta_X(f)$ (Definition~\ref{def:update-params}).

\begin{lemma}[Single-Sample Slope Normalization and $M$-Round Unit Decomposition]\label{lem:unit-decomp}
Assume a non-singleton interval $[lo, hi]$ ($lo < hi$), and let $c := \lfloor \min_{lo \le p < hi} s_{p, p+1}(f) \rfloor$ and $u := \lceil \max_{lo \le p < hi} s_{p, p+1}(f) \rceil$, so $D = u - c \ge 0$.
\begin{enumerate}[leftmargin=1.8em]
  \item Every contiguous clipped run of $f$ on $[lo, hi]$ containing at least two grid points has integer slope in $[c, u]$. Replacing the formal slope of any \emph{single-grid-point} run $\{x_j\}$ ($lo \le j \le hi$) with slope $c$ and intercept $f(x_j) - c x_j$ preserves $f(x_j)$ identically while ensuring every normalized piece $\tilde{L}_r$ has slope in $[c, u]$. For a single pivot (at most three runs), applying the first normalized piece $\tilde{L}_0(x)$ across $[lo, hi]$ leaves at most two internal suffix difference updates $(\tilde{L}_r - \tilde{L}_{r-1})(x)\,\mathbf{1}[i \ge j_r]$ ($lo < j_r \le hi$).
  \item For any number of runs and each internal cut $j = j_r$ ($lo < j \le hi$) whose suffix update $w$ on $[lo, hi]$ is formed from consecutive normalized pieces of $f$---setting $w_i = 0$ ($lo \le i < j$) and $w_i = (\tilde{L}_r - \tilde{L}_{r-1})(x_i) = A(x_i - x_j) + v$ ($j \le i \le hi$, replacing $A$ by $0$ when $j = hi$ without changing any sampled value)---let $g := x_j - x_{j-1} \ge 1$. Then
  \[
    M := \max\bigl(|A|,\ \lceil |v| / g \rceil\bigr) \;\le\; D,
  \]
  and $w$ decomposes streamingly into $M$ elementary rounds $(\alpha_t, \beta_t)_{t=1}^M$ with $\alpha_t \in \{-1, 0, +1\}$ and $|\beta_t| \le g$, each having adjacent secants in $\{0, \beta_t / g, \alpha_t\} \subseteq [-1, +1]$.
\end{enumerate}
\end{lemma}
\begin{proof}
(1) A run covering $x_q, x_{q+1}$ ($lo \le q < hi$) has slope $s_{q, q+1}(f) \in [c, u]$ directly; a singleton run $\{x_j\}$ has only one sample point so changing its formal slope to $c$ with matching point value leaves $f|_{[lo, hi]}$ untouched. Writing the normalized clipped pieces as $\tilde{L}_0, \tilde{L}_1, \dots$ ($\le 3$ runs for a single pivot), $f(x_i) = \tilde{L}_0(x_i) + \sum_{r \ge 1} (\tilde{L}_r - \tilde{L}_{r-1})(x_i) \mathbf{1}[i \ge j_r]$ telescopes across $[lo, hi]$.

(2) For internal cut $j = j_r \in (lo, hi]$ with difference $(\tilde{L}_r - \tilde{L}_{r-1})(x) = A(x - x_j) + v$, $|A| = |\mathrm{slope}(\tilde{L}_r) - \mathrm{slope}(\tilde{L}_{r-1})| \le u - c = D$ (and $0 \le D$ when $j = hi$). Because $j - 1 \ge lo$ is the last sample of normalized run $r - 1$, exact sample agreement gives $\tilde{L}_{r-1}(x_{j-1}) = f(x_{j-1})$ and $\tilde{L}_r(x_j) = f(x_j)$, while $\tilde{L}_{r-1}(x_j) - \tilde{L}_{r-1}(x_{j-1}) = \mathrm{slope}(\tilde{L}_{r-1}) \cdot g$, so
\[
  \frac{v}{g} = \frac{\tilde{L}_r(x_j) - \tilde{L}_{r-1}(x_j)}{x_j - x_{j-1}} = s_{j-1, j}(f) - \mathrm{slope}(\tilde{L}_{r-1}) \;\in\; [c - u,\ u - c] = [-D,\ +D].
\]
Since $D \in \mathbb{Z}$, $\lceil |v|/g \rceil \le D$, hence $M \le D$. In round $t \in \{1, \dots, M\}$, set $\alpha_t := \mathrm{sgn}(A_{\mathrm{rem}}) \in \{-1, 0, +1\}$ and clamp $\beta_t := \max(-g, \min(g, v_{\mathrm{rem}}))$, decrementing $A_{\mathrm{rem}} \leftarrow A_{\mathrm{rem}} - \alpha_t$ and $v_{\mathrm{rem}} \leftarrow v_{\mathrm{rem}} - \beta_t$. Both remainders reach $0$ within $M$ rounds, and each round's adjacent secants are $0$ (left of $j-1$), $\beta_t / g \in [-1, 1]$ (across $(j-1, j)$), and $\alpha_t \in \{-1, 0, 1\}$ (right of $j$).
\end{proof}

\begin{theorem}[Bounded-Amplitude Single-Breakpoint Update]\label{thm:c2-single-pivot}
Under the exact constant-word RAM premise (Section~\ref{subsec:arith-model}, item~\ref{item:model-ii}) over pre-sorted $X \in \mathbb{Z}^n$ ($n \ge 1$), \texttt{addPivot}$(p, L, z, R)$ computes and returns exact $D = \delta_X(f)$ and updates the reversible bridge tree in \textbf{deterministic single-call worst-case time}
\[
  O\bigl(\log(2n) + \min\{D \log(2n),\ n\}\bigr)
\]
using $O(n)$ total space. In particular, when $D = O(1)$ (including $\pm h_a(x)$ where $\delta_X(\pm h_a) \le 2$), the update takes worst-case $O(\log(2n))$ time.
\end{theorem}
\begin{proof}
If $n = 1$, there are no adjacent pairs on $X = (x_0)$: \texttt{addPivot} evaluates the single increment $f(x_0)$ directly in $O(1)$ time, applies constant shift \texttt{affine}$(0, f(x_0))$ in $O(1)$ time, and returns $D = \delta_X(f) = 0$. Now assume $n \ge 2$. Binary search locates $p$ in $X$ in $O(\log(2n))$ time; if all samples belong to a single run, one \texttt{affine} call finishes in $O(1)$ additional time and returns $0$. Otherwise, scanning the $\le 3$ runs and $\le 2$ internal seam secants computes $[c, u]$ and $D = u - c$ in $O(1)$ time (Lemma~\ref{lem:adj-secant}), normalizes any singleton run via Lemma~\ref{lem:unit-decomp}(1), and applies $\tilde{L}_0$ at the root in $O(1)$ time. For each of the $\le 2$ internal suffix differences of parameter $M \le D$ ($M = 0$ requiring zero work), let $H_0 = 1 + \lceil \log_2 n \rceil$: if $M > (n - 1)/H_0$ (so $M H_0 \ge n$), we invoke $O(n)$ materialization and rebuild (Theorem~\ref{thm:reversible-build}); otherwise we stream $M$ unit suffix rounds via Lemma~\ref{lem:unit-decomp}(2), each taking worst-case $O(\log(2n))$ time along a single root-to-leaf path by Lemma~\ref{lem:proj-boundaries}(3), in $O(n)$ in-place space without amortizing across calls.
\end{proof}
\section{Magnitude-Independent Bridge Reconstruction}\label{sec:bridge}

When an update introduces an arbitrarily large vertical jump or slope change (for example $\Delta Y = \pm 2^{60}$), unit suffix decomposition requires $\Omega(D)$ rounds, while binary searching over integer slopes $s \in [-S_{\max}, S_{\max}]$ would introduce an unwanted dependence on coordinate bit-length. We now prove that given any split internal node $v$ in a common exposed coordinate frame whose left and right children $A$ and $B$ hold valid synchronized reversible bridge trees of heights $h_A$ and $h_B$, the exact integer bridge $b_v$ and both \emph{unclipped} child winner cells can be reconstructed in deterministic worst-case $O(1 + h_A + h_B)$ exact word operations and $O(1)$ auxiliary words.

\subsection{Separator Monotonicity and Synchronized Dual-Tree Descent}

Let $x_{\mathrm{sep}} := \max_{i \in A} x_i$. Because $X$ is strictly increasing, every $i \in A$ satisfies $x_{\mathrm{sep}} - x_i \ge 0$ while every $j \in B$ satisfies $x_{\mathrm{sep}} - x_j \le -1$. Define the separator-shifted child envelopes at integer slope $s \in \mathbb{Z}$:
\begin{align*}
  H_A(s) &:= \min_{i \in A} \bigl(Y_i + s(x_{\mathrm{sep}} - x_i)\bigr) = M_A(s) + s x_{\mathrm{sep}}, \\
  H_B(s) &:= \min_{j \in B} \bigl(Y_j + s(x_{\mathrm{sep}} - x_j)\bigr) = M_B(s) + s x_{\mathrm{sep}}.
\end{align*}
Adding the common term $s x_{\mathrm{sep}}$ preserves exact comparisons at every $s \in \mathbb{Z}$ ($M_A(s) < M_B(s) \iff H_A(s) < H_B(s)$), while making $s \mapsto H_A(s)$ \emph{non-decreasing} (minimum of lines with non-negative slopes $x_{\mathrm{sep}} - x_i \ge 0$) and $s \mapsto H_B(s)$ \emph{strictly decreasing} (minimum of lines with strictly negative slopes $x_{\mathrm{sep}} - x_j \le -1$). Consequently, $D(s) := H_A(s) - H_B(s)$ is strictly increasing on $\mathbb{Z}$ with $\lim_{s \to -\infty} D(s) = -\infty$ and $\lim_{s \to +\infty} D(s) = +\infty$. Letting
\[
  T := \max\{\, s \in \mathbb{Z} : H_A(s) < H_B(s) \,\},
\]
rightmost tie-breaking (Lemma~\ref{lem:bridge-formula}) implies that the exact integer bridge of $v$ is $b_v = T + 1$, the left junction vertex is $l^* = W_A(T)$, and the right junction vertex is $r^* = W_B(T + 1)$.

\begin{theorem}[Magnitude-Independent Exact Bridge Join]\label{thm:join-exact}
Under the exact constant-word RAM premise (Section~\ref{subsec:arith-model}, item~\ref{item:model-ii}), suppose internal node $v$ ($lo < hi$) is in an exposed common frame (its splice has been undone via \texttt{split}$(v)$ and its own affine tags are zero, so all tags inside $2v$ and $2v+1$ are relative to $v$'s frame), and its children $A = 2v$ and $B = 2v+1$ hold valid reversible bridge trees of heights $h_A$ and $h_B$ (counting leaf level as height~$1$). Procedure \texttt{joinExact}$(v)$ computes $b_v = T + 1$, recovers the unclipped child cursors of $l^* = W_A(T)$ in $A$ and $r^* = W_B(T + 1)$ in $B$, and executes \texttt{join}$(v, b_v, l^*, r^*)$ in \textbf{deterministic worst-case $O(1 + h_A + h_B)$ time and $O(1)$ auxiliary words}, independent of coordinate magnitudes or update amplitudes.
\end{theorem}
\begin{proof}
We simultaneously trace the root-to-leaf search path for slope $T$ in $A$ (current node $u_A$, strict-ancestor lazy tags $(\tau_A, \sigma_A)$ below $v$, and $A$-only routing interval $[\ell_A, h_A^{\mathrm{int}})$) and the search path for slope $T + 1$ in $B$ (current node $u_B$, strict-ancestor lazy tags $(\tau_B, \sigma_B)$ below $v$, and $B$-only routing interval $[\ell_B, h_B^{\mathrm{int}})$). Alongside these, we maintain a shared bracket $[F, U)$ initialized to $(-\infty, +\infty)$ satisfying the invariant:
\begin{quote}
  \emph{(I) $F \le T < U$, and $[F, U)$ equals the intersection of all half-space decisions made so far regarding $T$; in particular, every integer $s \in [F, U)$ routes to $u_A$ in $A$, and every integer $s + 1$ with $s \in [F, U)$ routes to $u_B$ in $B$.}
\end{quote}

At an internal node $u_A$ of $A$ with effective bridge $t_A = \mathrm{bridge}(u_A) + \tau_A$, slope $T$ goes right iff $T \ge k_A := t_A$. At an internal node $u_B$ of $B$ with effective bridge $t_B = \mathrm{bridge}(u_B) + \tau_B$, slope $T + 1$ goes right iff $T + 1 \ge t_B \iff T \ge k_B := t_B - 1$.

\emph{Step 1: Forced Out-of-Bracket Moves.} If $u_A$ is internal and $k_A \le F$ (so $T \ge F \ge k_A$), $u_A$ must go right; if $k_A \ge U$ (so $T < U \le k_A$), $u_A$ must go left. Similarly, if $u_B$ is internal and $k_B \le F$, $u_B$ must go right; if $k_B \ge U$, $u_B$ must go left. Whenever a path descends, we update its own routing interval $[\ell_A, h_A^{\mathrm{int}})$ using $t_A$ (or $[\ell_B, h_B^{\mathrm{int}})$ using $t_B$) and accumulate $u_A$'s (or $u_B$'s) lazy tags.

\emph{Step 2: Unoccluded Support Evaluation Inside $(F, U)$.} If neither path has a forced move and at least one path is internal, every remaining active threshold $k \in \{k_A, k_B\}$ satisfies $F < k < U$ strictly. Because $F, k, U$ are integers (when finite), $F < k < U$ implies \emph{both} $k \in [F, U)$ and $k - 1 \in [F, U)$. By invariant~(I):
\begin{itemize}[leftmargin=1.8em]
  \item Setting $s = k_A \in [F, U)$ shows slope $k_A$ routes through $u_A$ in $A$ and goes right at $u_A$ ($k_A = t_A$). Since $u_A.\mathrm{rightStart}$ stores $W_{u_A}(t_A)$ inclusive of $u_A$'s own affine tag, applying $(\tau_A, \sigma_A)$ evaluates the \emph{true $A$-envelope} $a := H_A(k_A)$ in $O(1)$ time (never an occluded value).
  \item Setting $s = k_B - 1 \in [F, U)$ shows slope $s + 1 = k_B = t_B - 1$ routes through $u_B$ in $B$ and goes left at $u_B$. Thus $u_B.\mathrm{leftEnd}$ plus $(\tau_B, \sigma_B)$ evaluates the \emph{true $B$-envelope} $b_0 := H_B(k_B)$ in $O(1)$ time.
\end{itemize}

\emph{Step 3: Four-Way Monotone Elimination.} When both $u_A$ and $u_B$ are internal, we compare $(k_A, a)$ and $(k_B, b_0)$ using only the monotonicity of $H_A$ (non-decreasing) and $H_B$ (strictly decreasing):
\begin{itemize}[leftmargin=1.8em]
  \item \textbf{Case $k_A \le k_B$ and $a < b_0$:} Since $H_B$ is non-increasing, $H_A(k_A) = a < b_0 = H_B(k_B) \le H_B(k_A)$, so $T \ge k_A$; advance $u_A$ right and set $F \leftarrow \max(F, k_A)$.
  \item \textbf{Case $k_A \le k_B$ and $a \ge b_0$:} Since $H_A$ is non-decreasing, $H_A(k_B) \ge H_A(k_A) = a \ge b_0 = H_B(k_B)$, so $T < k_B$; advance $u_B$ left and set $U \leftarrow \min(U, k_B)$.
  \item \textbf{Case $k_A > k_B$ and $a \ge b_0$:} Since $H_B$ is non-increasing, $H_A(k_A) = a \ge b_0 = H_B(k_B) \ge H_B(k_A)$, so $T < k_A$; advance $u_A$ left and set $U \leftarrow \min(U, k_A)$.
  \item \textbf{Case $k_A > k_B$ and $a < b_0$:} Since $H_A$ is non-decreasing, $H_A(k_B) \le H_A(k_A) = a < b_0 = H_B(k_B)$, so $T \ge k_B$; advance $u_B$ right and set $F \leftarrow \max(F, k_B)$.
\end{itemize}
If one side---say $u_A$---is already a leaf while $u_B$ is internal with $F < k_B < U$, then $k_B \in [F, U)$ routes to leaf $u_A$ in $A$, so $H_A(k_B)$ is given directly by leaf $u_A$'s single line in $O(1)$ time and compared against $b_0 = H_B(k_B)$ at the identical slope $k_B$ to advance $u_B$ (and symmetrically if $u_B$ is a leaf).

\emph{Step 4: Termination and Unclipped Cell Recovery.} Every iteration advances either $u_A$ or $u_B$ down one tree edge, so the exact iteration count equals the sum of the two traversed root-to-leaf path lengths, which is at most $(h_A - 1) + (h_B - 1) = O(1 + h_A + h_B)$ (with equality on complete uniform-depth subtrees and an upper bound on uneven subtrees), terminating when both $u_A$ and $u_B$ are leaves. By invariant~(I), leaf $u_A$ is $l^* = W_A(T)$ and leaf $u_B$ is $r^* = W_B(T + 1)$. Because $[\ell_A, h_A^{\mathrm{int}})$ accumulated \emph{only} the half-space intersections along $u_A$'s path in $A$ (never intersecting with $[F, U)$ constraints originating from $B$), $[\ell_A, h_A^{\mathrm{int}}) = I_A(l^*)$ is $l^*$'s exact unclipped winning cell in $A$, and $[\ell_B, h_B^{\mathrm{int}}) = I_B(r^*)$ is $r^*$'s exact unclipped winning cell in $B$. By Lemma~\ref{lem:bridge-formula}, $b_v = \sigma(l^*, r^*)$ gives the exact integer bridge, and \texttt{join}$(v, b_v, l^*, r^*)$ splices $A$ and $B$ in $O(1)$ time.
\end{proof}

\subsection{Arbitrary-Amplitude Single-Breakpoint Updates and the Spine Bottleneck}

\begin{corollary}[Arbitrary-Amplitude Single-Breakpoint Bound]\label{cor:single-arb}
Under the exact constant-word RAM premise, for any single-breakpoint update \texttt{addPivot}$(p, L, z, R)$ of arbitrary integer slope and jump magnitude, splitting the at most two root-to-leaf cut paths, applying $O(1)$ affine tags per untouched canonical sibling subtree, and calling \texttt{joinExact} bottom-up runs in \textbf{deterministic single-call worst-case $O(\log^2(2n))$ time} and $O(n)$ space.
\end{corollary}
\begin{proof}
If $n = 1$, a single leaf shift finishes in $O(1)$ time. For $n \ge 2$, locating $p$ takes $O(\log(2n))$ time and creates $r \le 2$ internal cuts. At tree depth $d \ge 0$, at most $2$ internal nodes straddle a cut, each having children of height $O(1 + \log n - d)$. Only $O(1)$ siblings per depth receive tags. Including transfers at splits, this costs $O(\log(2n))$ applications per update. A path contains $O(\log(2n))$ tag pairs. The tree allocates $O(n)$ pairs, of which at most $O(n)$ are nonzero. Applications across $U$ such updates total $O(U\log(2n))$ and reuse these fields. Summing Theorem~\ref{thm:join-exact} over $0 \le d \le \lceil \log_2 n \rceil$ yields $\sum_d O(1 + \log n - d) = O(\log^2(2n))$.
\end{proof}

\paragraph{Why Single-Bridge $O(h)$ Does Not Collapse Spine Updates to $O(\log n)$.}
Theorem~\ref{thm:join-exact} eliminates the $\log S_{\max}$ bit-length factor at a single node, reducing single-bridge search cost to $O(h_v)$, yet does \emph{not} collapse whole-update cost along a root-to-leaf spine of $\Theta(\log n)$ ancestors to $O(\log n)$: each ancestor $v$ seeks its own bridge threshold $T_v$ between distinct sub-envelopes, and passive sibling junctions pre-stored at $b_v^{\mathrm{old}}$ can lie arbitrarily far in chain rank from $b_v^{\mathrm{new}}$ after a large jump. Specifically, on a freshly initialized zero-tag tree over $X = (0, 1, \dots, n-1)$ ($n = 2^m$ with $m \ge 7$), applying a large step $+4^m \cdot \mathbf{1}[i \ge 1]$ causes \texttt{ShenBaoC4} to satisfy its slab-execution budget $n/2 = 2^{m-1} > m(m+1)$ on the left half $[0, n/2 - 1]$ and descend leaf-to-leaf via \texttt{joinExact} at every ancestor along the cut spine, executing exact $(m + 1)^2 = \Theta(\log^2 n)$ core visits (Appendix~\ref{app:witnesses}). This family establishes a tight \emph{implementation-specific} worst-case witness on \texttt{ShenBaoC4}; whether \emph{any} $O(n)$-space structure with $O(\log n)$ slope queries can support arbitrary-amplitude single-breakpoint updates in $O(\log n)$ time remains Open Problem~\ref{op:single-log}.
\section{Multi-Breakpoint Discontinuous Updates}\label{sec:multi}

We now present our consolidated general update algorithm (\textsc{ShenBao} \texttt{C4.0}) for arbitrary multi-breakpoint discontinuous piecewise-affine updates, establish its deterministic single-call worst-case complexity under the exact constant-word RAM premise, and compare its upper bound against an explicit shared-Steiner bridge-tree baseline.

\subsection{Streaming Localization, Slab Decomposition, and the \texorpdfstring{\texttt{C4.0}}{C4.0} Main Theorem}

Given initial line $L_0$ and $k$ sorted breakpoints $(\xi_m, L_m, z_m)_{m=1}^k$, \texttt{ShenBaoC4::addPiecewise} first compiles the update into $1 + r$ contiguous grid runs $(j_q, L^{(q)})_{q=0}^r$ ($0 = j_0 < j_1 < \dots < j_r < n$, $0 \le r \le \min(2k, n-1)$) using $O(1+r)$ words without storing a separate copy of the input declarations. This may be linear in $k$ when $r=\Theta(k)$.

\begin{lemma}[Concave Galloping Localization and Exact Amplitude Scan]\label{lem:c4-loc}
Under the exact constant-word RAM premise, scanning the $k$ sorted breakpoints left-to-right and advancing the grid cursor via exponential search followed by binary search locates all $r$ structural cuts and computes exact $\delta = \delta_X(f)$ in deterministic worst-case time $O(k + \log(2n))$ when $r = 0$, and $O\bigl(k + \log(2n) + \min\{n,\ r \log(2n/r)\}\bigr) \subseteq O(k + n)$ when $r \ge 1$, using $O(1 + r) \subseteq O(n)$ words.
\end{lemma}
\begin{proof}
Let $d_1, \dots, d_g$ be the $g \in [0, \min(k, n)]$ strictly positive index displacements made across the scan ($\sum_{t=1}^g d_t \le n$). Each zero-displacement check takes $O(1)$ time ($O(1 + k)$ total). By Definition~\ref{def:update-params}(1), $g \le r + 1$. Exponential + binary search over displacement $d_t \ge 1$ takes $O(1 + \log d_t)$ comparisons. If $g = 0$ (including a point override at $x_0$ with $r = 1$), zero comparisons beyond $O(1 + k)$ are made. If $r = 0$, $g \le 1$ gives $O(k + \log(2n))$. If $r \ge 1$ and $g \ge 1$, concavity of $\log$ over $g \le r + 1$ terms summing to $\le n$ gives $\sum_{t=1}^g O(1 + \log d_t) = O\bigl(g \log(2n/g)\bigr) \subseteq O\bigl(\log(2n) + r \log(2n/r)\bigr)$, while $\log(1 + d_t) \le d_t$ simultaneously bounds the sum of galloping comparisons by $O(n)$ (plus $O(k)$ for the streamed declaration scan). By Lemma~\ref{lem:adj-secant}, scanning the $1 + r$ retained runs once inspects each multi-point run's slope and each of the $r$ inter-run adjacent grid pairs $(j_q - 1, j_q)$ to output exact $\delta$ in $O(1 + r)$ time.
\end{proof}

\begin{theorem}[\textsc{ShenBao} \texttt{C4.0} Multi-Breakpoint Worst-Case Update]\label{thm:c4-main}
Under the exact constant-word RAM premise (Section~\ref{subsec:arith-model}, item~\ref{item:model-ii}) over pre-sorted $X \in \mathbb{Z}^n$ ($n \ge 1$), consider any $k$-breakpoint discontinuous piecewise-affine update $f$ with $r \in [0, \min(2k, n-1)]$ internal structural cuts and sampled secant amplitude $\delta = \delta_X(f)$. \texttt{ShenBaoC4::addPiecewise} returns exact $\delta$ and updates the structure in \textbf{deterministic single-call worst-case time}:
\begin{itemize}[leftmargin=1.8em]
  \item $O\bigl(k + \log(2n)\bigr)$ when $r = 0$;
  \item when $r \ge 1$, letting $H := \log_2(2n / r)$,
  \[
    O\!\left(k + \log(2n) + \min\bigl\{\, n,\;\; r H \bigl[1 + \min(\delta, H)\bigr] \,\bigr\}\right).
  \]
\end{itemize}
The compiler reads all $k$ declarations and counts structural cuts before any cancellation on the grid. With $r=0$ it applies the sole run at the root, without defining $H$. With $r\ge1$ and $\delta=0$ it applies one affine function at the root after $O(k+\log(2n)+\min\{n,rH\})$ total work including localization. Both cases skip partitioning. For $\delta>0$ and $2r\ge n$ it rebuilds in $O(k+n)$ time.

For $1\le r<n/2$ and $\delta\ge1$, the algorithm splits the top $d := \lfloor \log_2(r + 1) \rfloor$ levels, exposing $O(r)$ bottom slabs. Each slab $v$ of size $m_v$, height $h_v = 1 + \lceil \log_2 m_v \rceil$, local amplitude $\delta_v \le \delta$, and $t_v$ internal cuts with local normalized suffix parameters $M_j \le \delta_v$ incurs structural update work $O\bigl(\min\{m_v,\ \sum_{j=1}^{t_v} h_v(1 + \min(h_v, M_j))\}\bigr)$ plus $O(1 + t_v)$ run-scan and zero-cut affine dispatch overhead. Internal space is $O(n)$ words.
\end{theorem}
\begin{proof}
Lemma~\ref{lem:c4-loc} includes the cost of reading the stream. With one run ($r=0$), its line agrees with every sample, including the singleton case. Otherwise compute the band before testing density. If its width vanishes, every adjacent secant equals the same integer $c$. Summation gives $f(x_i)=cx_i+f(x_0)-cx_0$ for all $i$, even if $r>0$ and the number of effective transitions is zero. In either case the remaining work is one constant-time root application. The two localization bounds in the lemma therefore give the stated costs. If $\delta>0$ and $2r\ge n$, then $rH\ge n/2$, so streaming the $1 + r$ runs across $X$ via \texttt{collectRuns} and calling $O(n)$ \texttt{build} (Theorem~\ref{thm:reversible-build}) takes $O(k + n)$ worst-case time.

Now suppose $1 \le r < n/2$ and $\delta \ge 1$. Choose depth $d = \lfloor \log_2(r + 1) \rfloor$, recursively \texttt{split} internal tree nodes at depths $0, \dots, d-1$, and expose at most $2^d \le r + 1$ disjoint bottom slabs $v$, each of size $m_v = O(n / (r + 1) + 1)$ and height $h_v = 1 + \lceil \log_2 m_v \rceil = \Theta(H)$. Sweeping the run table left-to-right across slabs without copying cross-slab runs:
\begin{enumerate}[leftmargin=1.8em]
  \item \emph{Slab Processing:} On slab $v$ with $t_v$ internal clipped cuts ($\sum_v t_v \le r$), if $t_v = 0$ (including any singleton slab $m_v = 1$) or local amplitude $\delta_v = 0$, apply a single affine tag to $v$ in $O(1 + t_v)$ time (\texttt{affineSlabs}, charged to the $O(1 + t_v)$ scan/dispatch term, which sums over the $\le r + 1$ slabs to $O(r) \subseteq O(r H)$). Otherwise ($m_v \ge 2, t_v \ge 1, \delta_v \ge 1$), normalize any single-sample clipped run inside $v$ to the slab's minimum integer secant $c_v$ (Lemma~\ref{lem:unit-decomp}(1)), so each internal cut $j \in \{1, \dots, t_v\}$ has suffix difference $A_j(x - x_{u_j}) + V_j$ satisfying $M_j = \max(|A_j|, \lceil |V_j|/g_j \rceil) \le \delta_v \le \delta$. Before mutating $v$, accumulate the exact work proxy $E_v := \sum_{j=1}^{t_v} h_v\bigl(1 + \min(h_v, M_j)\bigr)$, halting accumulation as soon as $E_v \ge m_v$.
  \begin{itemize}
    \item If $E_v \ge m_v$, materialize $v$ while folding $v$'s affine tag and adding the slab's runs (\texttt{collectRuns}), clear $v$'s internal links (isolated from siblings because $v$'s ancestors were split), and rebuild $v$ bottom-up in $O(m_v)$ worst-case time (\texttt{rebuiltSlabs}, Theorem~\ref{thm:reversible-build}).
    \item If $E_v < m_v$, apply the first normalized piece at $v$'s root, and for each cut $j$: if $M_j \le h_v$, note $(M_j + 1)h_v \le E_v < m_v$ implies $M_j \le (m_v - 1)/h_v$, so \texttt{addTailInNode} never triggers its internal rebuild branch and executes $M_j$ unit suffix rounds inside $v$ in $O(h_v(1 + M_j))$ time (\texttt{unitSlabs}, Lemma~\ref{lem:unit-decomp}(2)); if $M_j > h_v$, \texttt{exactTail} splits $v$ along cut $j$'s path, tags passive siblings, and rejoins via \texttt{joinExact} in $O(h_v^2)$ time (\texttt{directSlabs}, Theorem~\ref{thm:join-exact}).
  \end{itemize}
  Summing over all $\le r + 1$ slabs yields
  \[
    \sum_v \bigl(O(1 + t_v) + \min(m_v, E_v)\bigr) \;\le\; O(r) + \min\Bigl\{\sum_v m_v,\ \sum_v E_v\Bigr\},
  \]
  bounded simultaneously by $O(n)$ (since $r < n/2$ and $\sum_v m_v = n$) and by $O\bigl(r H [1 + \min(\delta, H)]\bigr)$.
  \item \emph{Top-Tree Rejoining:} Bottom-up across depths $t = d - 1$ down to $0$, there are at most $2^t$ internal nodes, each of height $O(1 + \log_2 n - t)$. Rejoining each via \texttt{joinExact} (Theorem~\ref{thm:join-exact}) costs
  \[
    \sum_{t=0}^{d-1} 2^t \cdot O(1 + \log_2 n - t) \;=\; O\bigl(2^d (1 + \log_2 n - d)\bigr) \;=\; O(r H).
  \]
\end{enumerate}
For $1 \le r < n/2$, writing $x = r/n \in (0, 1/2)$ gives $r H = n \cdot x \log_2(2/x) < n$ unconditionally, so localization $O(k + \log(2n) + \min\{n, r H\})$ and top-tree rejoining $O(r H)$ are both bounded by $O(k + \log(2n) + \min\{n, r H\})$, completing the proof.
\end{proof}

\subsection{Comparison with Shared-Steiner Bridge-Tree Upper Bounds and Complexity Hierarchy}

\begin{proposition}[Shared-Steiner cost and the role of cut placement]\label{prop:steiner-baseline}
Under the assumptions of Theorem~\ref{thm:c4-main}, let $r\ge1$ and $H=\log_2(2n/r)$. Use the same streaming compiler, of actual cost $C$. Put $h=\lceil H\rceil$, found by doubling $r$ until it is at least $2n$, within the logarithmic overhead. The comparison algorithm rebuilds linearly if $rh^2\ge n$. Otherwise it splits precisely the internal nodes $\mathcal S$ whose intervals contain a cut strictly inside, tags the maximal unsplit pieces and calls \texttt{joinExact} at every split node. Write
\[
 J=\sum_{v\in\mathcal S}\log_2 |I_v|.
\]
Its cost is $\Theta(C+n)$ in the rebuild case and $\Theta(C+J)$ otherwise. In particular its upper bound is $O(k+\log(2n)+\min\{n,rH^2\})$.

For $\delta=O(1)$, $rH^2\le n$ and $k=O(rH)$, the baseline and C4 \emph{bound expressions} differ by a factor $\Theta(H)$. More precisely, if $1\le\delta=O(1)$, $2r<n$ and $rh^2<n$, the actual baseline-to-C4 cost ratio for the specified traversals is
\[
 \Theta\!\left(\frac{C+J}{k+rH}\right).
\]
For $2r<n$ and the same nonzero bounded amplitudes, the capped case has the same ratio formula with $n$ replacing $J$. Along families with $1\le\delta=O(1)$ and $H\to\infty$, a factor $\Theta(H)$ occurs exactly when $k=O(rH)$ and $J=\Theta(rH^2)$. Both a factor $\Theta(H)$ and its reverse occur for bounded amplitudes.
\end{proposition}
\begin{proof}
Each active interval straddles some cut between consecutive samples. Ordered cuts and a depth-first traversal allow one lookahead cut to identify each terminal piece and its tag. A halving tree with $m$ leaves has leaf depths between $\lfloor\log_2 m\rfloor$ and $\lceil\log_2 m\rceil$. The two searches of Theorem~\ref{thm:join-exact} run to leaves, so with the constant split and splice work each active node costs $\Theta(\log_2 |I_v|)$, also for $|I_v|=2$. There are at most $\min(2^q,r)$ active nodes at depth $q$. Summing their weights $O(1+\log_2 n-q)$ below depth $\lceil\log_2 r\rceil$ (larger $q$) gives $O(rH^2)$, and the shallower geometric sum gives $O(rH)$. Since $H\le h\le 2H$, even a rounded cutoff with $rH^2<n\le rh^2$ costs $n\le4rH^2$. Apply Lemma~\ref{lem:c4-loc} to $C$. Since $\log(2n)=O(rH)$, substitution gives the comparison of expressions, including the cap at equality.

In the stated nonzero sparse regime C4 splits the entire top tree to depth $d=\lfloor\log_2(r+1)\rfloor$. Its $2^{d-1}=\Theta(r)$ lowest joins each cost $\Theta(H)$ by the same depth bound. Reading the input costs $\Omega(k)$. Theorem~\ref{thm:c4-main} supplies the matching $O(k+rH)$ bound. Thus the ratio follows. The numerator changes to $\Theta(C+n)$ on rebuilding. As $H\to\infty$, $rh^2/n=h^2 2^{1-H}\to0$, so eventually neither a dense update nor a cap occurs. Since $C=O(k+rH)$ and $J=O(rH^2)$, a ratio of order $H\to\infty$ forces $J=\Omega(H(k+rH))$, yielding both necessary conditions. Substitution proves sufficiency. A zero-amplitude root exit is outside this traversal argument.

\emph{Concentrated cuts.}
Let $R=2^t$, $t\ge6$, $n=R^2$, $x_i=i$, and start with zero ordinates. Put the constant line $j\bmod 2$ at each breakpoint $j=1,\dots,R-1$, starting with line zero. Then $r=k=R-1$, $\delta=2$, $H=t+1+O(1/R)$ and $C=\Theta(R)$ by unit advances. Here $h=t+2$ and $(t+2)^2\le 2^t$ by induction from $t=6$, so $rh^2<n$. All cuts lie in the first $R$-leaf subtree. Thus
\[
 J=\sum_{j=1}^{t}jR/2^j+\sum_{j=t+1}^{2t}j=\Theta(R+t^2)=\Theta(R).
\]
The baseline costs $\Theta(R)$ while C4 costs $\Theta(Rt)$ despite full descent at every baseline join.

\emph{Distributed unit steps.}
For $r=k=2^d$, $d\ge1$, use $n=r2^t$, $t\ge6$, on the same unit grid. Add a unit upward step at offset one in each block of length $2^t$. Then $\delta=1$, $H=t+1$, and $(t+1)^2<2^t$. Each block contains a path with weights $1,\ldots,t$, so $J=\Theta(rt^2)$. The first singleton normalizes to slope zero and the local budget is $2(t+1)<2^t$. C4 costs $\Theta(rt)$ against $\Theta(rt^2)$ for the baseline. This compares two algorithms, with no problem lower bound implied. Appendix~\ref{app:witnesses} treats large jumps separately.
\end{proof}
\begin{remark}[Four-Level Complexity Hierarchy in \textsc{ShenBao} \texttt{C4.0}]\label{rem:complexity-hierarchy}
To avoid ambiguity across subsequent sections, note four distinct levels of complexity statements:
(i)~\emph{single-bridge reconstruction} at one exposed split node $v$ costs deterministic worst-case $O(1 + h_L + h_R)$ exact word operations (Theorem~\ref{thm:join-exact});
(ii)~\emph{whole-update worst-case complexity} across top-tree splits, bottom slabs, and localization satisfies Theorem~\ref{thm:c4-main} under the exact constant-word RAM premise with zero cross-call amortization or stored potential;
(iii)~\emph{implementation-level boundary witnesses} (Appendix~\ref{app:witnesses}) demonstrate that freshly initialized \texttt{ShenBaoC4} attains $\Theta(\log^2 n)$ visits on large single steps ($m = \log_2 n \ge 7$) and $\Theta(r \log^2(2n/r))$ visits on multi-slab staircases ($m - d \ge 6$); and
(iv)~\emph{cell-probe problem lower bounds} in Section~\ref{sec:lowerbounds} follow from the SUM trade-offs of P\v{a}tra\c{s}cu and Demaine~\cite[Theorem~2.1]{patrascu2006logarithmic} for the specified online numerical queries and update families.
\end{remark}
\section{Cell-Probe Lower Bounds and Complexity Separations}\label{sec:lowerbounds}

For online full numerical slope queries, we derive update lower bounds in the cell-probe model~\cite{fredman1989cell,patrascu2006logarithmic}. We then examine weaker interfaces on the Word-RAM.

\subsection{Cell-Probe Partial Sums and the Unit-Hinge Reduction}

\paragraph{The SUM bounds.}
We use P\v{a}tra\c{s}cu and Demaine~\cite[Theorem~2.1 and Sections~4, 5.1--5.5]{patrascu2006logarithmic}. Their theorem is stated for integer partial sums. Section~5.2 explicitly treats $\mathbb Z/2^\delta\mathbb Z$, and both directions in Section~5.5 use their Lemma~5.1 for group sums. We use online point replacement on a zero-initialized array of length $m$ and exact inclusive prefix sums modulo $2^\delta$. Fixed preprocessing is independent of future requests and can be conditioned on in the proof. Addition modulo $2^\delta$ can also be simulated by reading the old residue.

Write $b=\Theta(\log m)$ for the simulator's cell width, with $b\ge\lceil\log_2(m+1)\rceil$ and $\delta\le b$, $\delta=\Omega(b)$. Addresses fit in one cell. Computation within each operation is free. Only probed memory persists, with reads and writes charged. For every fixed request sequence use simultaneous positive update and query budgets $T_u,T_q$, allowing amortization. For zero-error Las Vegas structures bound the expected total number of probes over the structure's randomness. For these structures and deterministic ones the SUM bounds give
  \begin{equation}\label{eq:pd-imported}
    T_q \log\!\left(2 + \frac{T_u}{T_q}\right) = \Omega(\log m) \;\; (T_u \ge T_q), \qquad
    T_u \log\!\left(2 + \frac{T_q}{T_u}\right) = \Omega(\log m) \;\; (T_q \ge T_u)
  \end{equation}
where the ratio terms use the authors' convention $\operatorname{lg} z=\log_2(2+z)$. Worst-case bounds also give such budgets.

\paragraph{Simulation space.}
For either reduction below, $S$ target cells of $w$ bits and $m$ wrapper cells can be represented in cells of width $b=\max\{w,\lceil\log_2(S+m+1)\rceil,\lceil\log_2(m+2)\rceil\}+1$. Each original cell occupies one simulated cell and each probe costs one probe. Since $S=N_0^{O(1)}$, $w=\Theta(\log N_0)$ and $N_0=\Theta(m^2)$, this gives $b=\Theta(w)$, including when the original address space is full. Thus $\delta=\lfloor\log_2m\rfloor=\Theta(b)$ in both constructions.

\paragraph{Unconditional Reduction from $\mathbb{Z}_M$ Partial Sums to Unit Hinges.}
Let $N_0 \ge 12$ be the grid size on $X = \{0, 1, \dots, N_0 - 1\}$ in the $w$-bit cell-probe model with $w = \Theta(\log N_0)$ ($w \ge \lceil \frac{1}{2}\log_2 N_0 \rceil$ and addressable space $S = \mathrm{poly}(N_0) = 2^{O(w)}$). Set
\[
  m := \lfloor \sqrt{N_0} \rfloor - 1 \ge 2, \qquad N := m(m + 1) \le N_0, \qquad \delta := \lfloor \log_2 m \rfloor \ge 1, \qquad M := 2^\delta \in [2, m],
\]
so $N_0 = \Theta(m^2)$ and $\delta = \frac{1}{2}\log_2 N_0 - O(1) \le w$ with $\delta = \Theta(w)$. Partition $\{0, \dots, N-1\}$ into $m$ blocks of length $m + 1$ starting at $p_j := j(m + 1)$ with query index $i_j := p_j + m$ ($0 \le j < m$). Preprocess fixed initial baseline $Y_i^{(0)} := 8 i^2$ ($0 \le i < N_0$) and allocate $m < \sqrt{N_0}$ dedicated $w$-bit wrapper cells \texttt{curA}$[0 \dots m-1]$ initialized to $0$ (each $A_j \in [0, M - 1]$ fits in one $w$-bit cell since $\delta \le w$). Each residue $A_j = d \in [0, M-1]$ is encoded by the two-hinge saturation ramp
\[
  R_{p_j, d}(i) := (i - p_j)_+ - (i - p_j - d)_+ = \begin{cases}
    0, & i \le p_j, \\
    i - p_j, & p_j \le i \le p_j + d, \\
    d, & i \ge p_j + d.
  \end{cases}
\]
To replace residue $A_j$ by $d_{\mathrm{new}}$, read $d_{\mathrm{old}} = \mathrm{curA}[j]$ ($1$ probe), write the new residue ($1$ probe), and if $d_{\mathrm{old}} \neq d_{\mathrm{new}}$: undo $R_{p_j, d_{\mathrm{old}}}$ (when $d_{\mathrm{old}} > 0$) via \texttt{applyUnitHinge}$(p_j, -1)$ then \texttt{applyUnitHinge}$(p_j + d_{\mathrm{old}}, +1)$, and add $R_{p_j, d_{\mathrm{new}}}$ (when $d_{\mathrm{new}} > 0$) via \texttt{applyUnitHinge}$(p_j, +1)$ then \texttt{applyUnitHinge}$(p_j + d_{\mathrm{new}}, -1)$ ($\le 4$ unit-hinge updates). To simulate \texttt{PrefixSum}$(k)$, issue one call $\mathrm{val} = \texttt{QuerySlope}(16 i_k)$ ($0$ wrapper probes) and output $(\mathrm{val} + 8 i_k^2) \bmod M$.

\begin{theorem}[Cell-Probe Lower Bound for Unit Hinges + Full \texttt{QuerySlope}]\label{thm:lb-hinge}
For $N_0\ge 12$, in the $w$-bit cell-probe model ($w = \Theta(\log N_0)$ with $w \ge \lceil \frac{1}{2}\log_2 N_0 \rceil$ and $\mathrm{poly}(N_0)$ addressable cells) over $X = \{0, \dots, N_0 - 1\}$:
\begin{enumerate}[leftmargin=1.8em]
  \item \textbf{(Unconditional Convex Reduction):} Any online data structure $\mathcal{D}$ supporting unit-slope hinge updates \texttt{applyUnitHinge}$(\xi, \pm 1)$ and full numerical slope queries \texttt{QuerySlope}$(s)$---even under the promise that every quiescent and single-hinge intermediate state is strictly convex ($\Delta^2 Y_i \in \{15, 16, 17\}$) and satisfies $0 \le Y_i < 9 N_0^2$, $0 \le s < 16 N_0$---solves online dynamic partial sums over $\mathbb{Z}_{2^\delta}$ on $m = \lfloor\sqrt{N_0}\rfloor - 1$ elements ($\delta = \lfloor\log_2 m\rfloor = \Theta(w)$) with $T_u \le 2 + 4 t_u$ update probes, $T_q = t_q$ query probes, and $m$ additional $w$-bit cells (preserving zero-error determinism, amortization, or Las Vegas expectation).
  \item \textbf{(Cell-Probe Trade-Off)} By~\eqref{eq:pd-imported}, every such deterministic or zero-error Las Vegas online structure, allowing amortization as above, satisfies the following bounds with $\tilde t_u=1+t_u$:
  \begin{equation}\label{eq:pd-tradeoff}
    t_q \log\!\left(2 + \frac{\tilde{t}_u}{t_q}\right) = \Omega(\log N_0) \;\; (\tilde{t}_u \ge t_q), \qquad
    \tilde{t}_u \log\!\left(2 + \frac{t_q}{\tilde{t}_u}\right) = \Omega(\log N_0) \;\; (t_q \ge \tilde{t}_u);
  \end{equation}
  in particular, $t_q = O(\log N_0) \implies t_u = \Omega(\log N_0)$, and $t_u = O(1) \implies t_q = N_0^{\Omega(1)}$.
\end{enumerate}
\end{theorem}
\begin{proof}
We verify the four reduction properties and the trade-off substitution:
\begin{enumerate}[leftmargin=1.8em]
  \item \emph{Strict Convexity Across All Intermediate States:} Since $\Delta^2(8 i^2) = 16$ and $\Delta^2(i - \xi)_+ = \mathbf{1}[i = \xi]$, block $j$'s hinge breakpoints lie in $[p_j, p_j + m - 1] \subseteq [0, N - 2]$, which are pairwise disjoint across $0 \le j < m$. At every quiescent and intermediate step of the undo-then-add sequence, block $j$'s active contribution belongs to $\{0, -(i - p_j - d_{\mathrm{old}})_+, +(i - p_j)_+, R_{p_j, d}\}$, contributing in $\{-1, 0, +1\}$ to $\Delta^2 Y_i$. Hence $\Delta^2 Y_i \in \{15, 16, 17\}$ for all $1 \le i \le N_0 - 2$ ($\Delta^2 Y_i = 16$ on $N \le i \le N_0 - 2$).
  \item \emph{Unique Minimizer Locking and Exact Prefix Recovery:} In any quiescent state $Y_i = 8 i^2 + F(i)$ with $F(i) = \sum_{r=0}^{m-1} R_{p_r, A_r}(i)$, disjointness of active slope intervals $[p_r + 1, p_r + A_r]$ ensures $F(t) - F(t - 1) \in \{0, 1\}$ for all $1 \le t < N_0$, so $16 t - 8 \le Y_t - Y_{t-1} \le 16 t - 7$. At $s_k = 16 i_k$, $(Y_t - s_k t) - (Y_{t-1} - s_k(t-1)) \le -7$ for all $t \le i_k$ and $\ge +8$ for all $t \ge i_k + 1$; thus $i^* = i_k$ is the unique global minimizer (margin $\ge 7$). Since $p_r + A_r \le p_k + m - 1 < i_k$ for $r \le k$ and $p_r \ge i_k + 1 > i_k$ for $r > k$, $F(i_k) = \sum_{r=0}^k A_r$ and $(M_Y(16 i_k) + 8 i_k^2) \bmod M = \sum_{r=0}^k A_r \bmod M$.
  \item \emph{Bit-Widths and Probe Accounting:} Every quiescent and intermediate state satisfies $0 \le Y_i < 8 N_0^2 + m(m-1) + N_0 < 9 N_0^2$ and $0 \le s_k < 16 N_0$ ($O(\log N_0) = O(w)$ bits, $O(1)$ cells). Because $\mathcal{D}$'s internal state persists across simulated calls and \texttt{curA} uses $m = o(N_0)$ disjoint $w$-bit cells, linearity of expectation (for Las Vegas $\mathcal{D}$) or amortized summation (for deterministic $\mathcal{D}$) gives $T_u \le 2 + 4 t_u \le 4 \tilde{t}_u$ and $T_q = t_q$, proving~(1).
  \item \emph{Transfer of the SUM bounds.} Let $F(x,y)=\min(x,y)\log(2+\max(x,y)/\min(x,y))$ for positive $x,y$. It is coordinatewise nondecreasing and homogeneous: for a varying smaller argument $x$, the derivative has the sign of $\ln(2+y/x)-(y/x)/(2+y/x)>0$, and varying the larger argument increases the logarithm. Therefore $F(T_u,T_q)\le F(4\tilde t_u,t_q)\le 4F(\tilde t_u,t_q)$. This handles a change of branch between the simulated costs and the advertised bounds. Since $\log m=\Theta(\log N_0)$,~\eqref{eq:pd-imported} implies~\eqref{eq:pd-tradeoff}. Put $L=\log_2N_0$. If $t_q\le CL$ for a constant $C>0$ and $z=\tilde t_u/L$ tends to zero along a subsequence, then $F(\tilde t_u,t_q)/L\le F(z,C)=z\log_2(2+C/z)\to0$ along it, a contradiction. Hence $t_u=\Omega(L)$. If $\tilde t_u\le K$ for a constant $K$, then $t_q>K$ eventually and $K\log_2(2+t_q/K)\ge F(\tilde t_u,t_q)\ge cL$ for some $c>0$. Thus $t_q\ge K(N_0^{c/K}-2)$.
\end{enumerate}
\end{proof}

\subsection{Full-Word Lower Bound for the Signed Survival Kernel}

Define the integer kernel $h_p(t) := \mathbf{1}[t = p] + (t + 2 - p)\mathbf{1}[t > p]$ ($t, p \in \mathbb{Z}$; Section~\ref{sec:model}). As a pure algebraic function (independently of the scheduling reduction in Section~\ref{sec:apps}), the difference of two kernels
\[
  R_{p, d}^{\mathrm{surv}}(t) := h_p(t) - h_{p + d}(t)
\]
satisfies $R_{p, d}^{\mathrm{surv}}(t) = 0$ for $t < p$ and $R_{p, d}^{\mathrm{surv}}(t) = (t + 2 - p) - (t + 2 - p - d) = d$ for all $t > p + d$.

\begin{theorem}[Cell-Probe Lower Bound for Signed Survival Kernels + Full \texttt{QuerySlope}]\label{thm:lb-candy}
For $N_0\ge 24$, in the $w$-bit cell-probe model ($w = \Theta(\log N_0)$ with $w \ge \lceil \frac{1}{2}\log_2 N_0 \rceil$ and $\mathrm{poly}(N_0)$ addressable cells) over $X = \{0, \dots, N_0 - 1\}$:
\begin{enumerate}[leftmargin=1.8em]
  \item \textbf{(Unconditional Convex Reduction):} Any online data structure supporting signed kernel updates $Y_t \leftarrow Y_t \pm h_p(t)$ and full numerical queries \texttt{QuerySlope}$(s)$---even restricted to strictly convex trajectories with $\Delta^2 Y_i \in [14, 18]$---solves online dynamic partial sums over $\mathbb{Z}_{2^\delta}$ on $m = \lfloor\sqrt{N_0 + 4}\rfloor - 2$ elements ($\delta = \lfloor\log_2 m\rfloor = \Theta(w)$) with $T_u \le 2 + 4 t_u$, $T_q = t_q$, and $m$ extra $w$-bit cells.
  \item \textbf{(Cell-Probe Trade-Off and Matching Update Time)} Applying~\eqref{eq:pd-imported} to the signed-kernel simulation gives~\eqref{eq:pd-tradeoff} for deterministic and zero-error Las Vegas online structures, including amortized bounds. Thus $t_q=O(\log N_0)$ implies $t_u=\Omega(\log N_0)$, and $t_u=O(1)$ implies $t_q=N_0^{\Omega(1)}$. Combining this lower bound with Theorems~\ref{thm:reversible-build} and~\ref{thm:candy-apps}(1) (under the exact constant-word RAM premise on $w = \Theta(\log N_0)$-bit words, where coordinates and ordinates $< 9 N_0^2$ occupy $O(1)$ words) shows that \texttt{ShenBaoC4} ($O(N_0)$ words, worst-case $t_u = O(\log N_0)$ via \texttt{active} and $t_q = O(\log N_0)$ via \texttt{query}) achieves asymptotically optimal update time among online structures with $O(\log N_0)$ full numerical slope queries.
\end{enumerate}
\end{theorem}
\begin{proof}
For $N_0 \ge 24$, set $m := \lfloor \sqrt{N_0 + 4} \rfloor - 2 \ge 2$, $N := m(m + 4) \le N_0$, $\delta := \lfloor \log_2 m \rfloor$, $M := 2^\delta$, block starts $p_j := j(m + 4) + 1$, query positions $i_j := p_j + m + 1 = j(m + 4) + m + 2$, and $Y_i^{(0)} := 8 i^2$. Each update on block $j$ reads/writes \texttt{curA}$[j]$ ($2$ probes), undoes $R_{p_j, d_{\mathrm{old}}}^{\mathrm{surv}}$ via $-h_{p_j}$ then $+h_{p_j + d_{\mathrm{old}}}$, and adds $R_{p_j, d_{\mathrm{new}}}^{\mathrm{surv}}$ via $+h_{p_j}$ then $-h_{p_j + d_{\mathrm{new}}}$ ($\le 4$ calls).
\begin{enumerate}[leftmargin=1.8em]
  \item \emph{Intermediate Convexity in $[14, 18]$:} Direct differencing gives $\Delta h_p(p) = 1, \Delta h_p(p+1) = 2$, and $\Delta h_p(r) = 1$ ($r \ge p+2$), whence $\mathrm{supp}(\Delta^2 h_p) = \{p-1, p, p+1\}$ with values $(+1, +1, -1)$ and $\|\Delta^2 h_p\|_\infty = 1$. Since $0 \le d \le m - 1$, block $r$'s $\Delta^2$-support lies in $S_r := [p_r - 1, p_r + m] = [r(m+4),\ r(m+4) + m + 1]$, which are pairwise disjoint across $r \in \{0, \dots, m-1\}$. Under undo-then-add ordering, block $j$ holds at most two active kernels ($0$, $-h_{p_j + d_{\mathrm{old}}}$, $+h_{p_j}$, or $h_{p_j} - h_{p_j + d}$), so $|\Delta^2(Y - Y^{(0)})_i| \le 2$ and $\Delta^2 Y_i \in [14, 18]$ everywhere on $1 \le i \le N_0 - 2$.
  \item \emph{Unique Index Locking and Prefix Recovery:} First-difference supports $I_r \subseteq [p_r, p_r + m]$ are pairwise disjoint with $\Delta R_{p_r, A_r}^{\mathrm{surv}}(t) \in \{-1, 0, +1, +2\}$, so $16 t - 9 \le Y_t - Y_{t-1} \le 16 t - 6$ globally; moreover, at $t \in \{i_j, i_j + 1\}$ (between $p_j + m = i_j - 1$ and $p_{j+1} = i_j + 3$), $\Delta F(t) = 0$ identically. Thus at $s_j = 16 i_j$, $t^* = i_j$ beats both $i_j - 1$ and $i_j + 1$ by exact margin $+8$ and strictly beats all other indices. Since $p_r + A_r \le i_j - 2 < i_j$ for $r \le j$ and $p_r \ge i_j + 3 > i_j$ for $r > j$, $(M_Y(16 i_j) + 8 i_j^2) \bmod M = \sum_{r=0}^j A_r \bmod M$.
  \item \emph{Bit Widths and Transfer of the SUM Bounds.} Each completed pair contributes between $0$ and $m$ since a window of $d$ consecutive first differences of $h_p$ sums to at most $d+1$. At most one block is unpaired, with magnitude at most $i+1$ at $i\ge1$ and zero at $i=0$. Thus $8i^2$ absorbs any negative term, and $m^2+N_0<N_0^2$ bounds the positive perturbation. Every state satisfies $0 \le Y_i < 9 N_0^2$ and $0 \le s_j < 16 N_0$ ($O(\log N_0)$ bits), proving~(1). For $u$ replacements and $q$ queries the wrapper pays $2u$ probes plus at most $4u$ target updates and $q$ queries. Thus $2+4t_u$ and $t_q$ are valid budgets in both reductions, also in expectation. The same address simulation and monotone $F$ comparison as in Theorem~\ref{thm:lb-hinge} transfer~\eqref{eq:pd-imported} and prove~(2).
\end{enumerate}
\end{proof}

\begin{remark}[Scope of the numerical lower bounds]\label{rem:lb-scope}
(i)~Part~(1) of each theorem gives a direct reduction. Part~(2) follows by applying the published SUM bounds to it. The corresponding two-way trade-off for general bounded-error Monte Carlo structures remains open here.

(ii)~\emph{Forbidden over-generalizations:} Theorems~\ref{thm:lb-hinge}--\ref{thm:lb-candy} \textbf{do not apply} to: (a)~unit-step-only updates $Y_i \leftarrow Y_i \pm \mathbf{1}[i \ge p]$ (which inject only $O(1)$ height per step;~\cite[Theorem~2.2]{patrascu2006logarithmic} does \emph{not} prove $t_q = n^{\Omega(1)}$ for $\delta = 1, t_u = O(1)$); (b)~\texttt{ArgminSlope}$(s)$-only queries (since $W_Y(16 i_k) = i_k$ is fixed and leaks $0$ bits about $A$); (c)~fixed-slope non-negativity \texttt{safe}$()$ or leftmost-failure survival queries (cf.~\cite{husfeldt1996lower}); (d)~monotone sliding-window updates; or (e)~offline batch algorithms such as Theorem~\ref{thm:candy-apps}(2).
\end{remark}

\subsection{Word-RAM Sub-Logarithmic Upper Bounds and Complexity Separations}

The next theorem gives upper bounds for three restricted interfaces on a Word-RAM with unit-cost shifts, masked additions and multiplication. Only the packed range-minimum structure needs a sublinear lookup table.

\begin{theorem}[Sub-Logarithmic Separations]\label{thm:separations}
On a $w$-bit Word-RAM ($w \ge \log_2 \max(2, N)$) with $O(N)$ words of space and deterministic $O(N)$ preprocessing ($N \ge 1$), assume addressable storage and unit-cost exact arithmetic on a constant number of words, including unsigned products, masks and shifts. For (1) take an integer $B_0\ge0$.
\begin{enumerate}[leftmargin=1.8em]
  \item \textbf{(Non-Convex Bounded Range Jumps + Global Min):} For arbitrary non-convex initial $Y^{(0)} \in (-2^{B_0}, 2^{B_0})^N$, integer step bound $K\ge1$ with $K = (\log \max(2, N))^{O(1)}$, and $U$ range additions $[l, r] \mathrel{+}= \delta$ ($|\delta| \le K$) on word width $w \ge \max\{\lceil \log_2 \max(2, N) \rceil,\ \allowbreak B_0 + \lceil \log_2(U K + 1) \rceil + 3\}$, a de-amortized packed-excess $B$-ary tree (\texttt{Packed\-Excess\-Bary\-Tree}) built over occupied active blocks ($\sum_{j=1}^{H}\lceil N/B^j\rceil = O(1+N/B)$ internal nodes on the packed branch, where $H=\lceil\log_B N\rceil$ counts internal levels, falling back to a standard unpacked binary segment tree when $N = 1$ or $B_{\mathrm{cand}}(N, K) := \lfloor \frac{\log_2 N}{2 b_{\mathrm{upper}}(N, K)} \rfloor < 2$, which occurs only for $N = O(1)$) and otherwise using branching factor $B = B_{\mathrm{cand}}(N, K) = \Theta(\frac{\log N}{\log\log N})$ and uniform lane width $b = \lceil \log_2(10 B K + 3) \rceil + 1$ (including one zero-MSB carry/borrow guard bit per lane) supports range additions in \textbf{deterministic single-call worst-case $O\bigl(1 + \frac{\log N}{\log\log \max(4, N)}\bigr)$ time} ($O(1)$ worst-case work per visited node), parameterless global \texttt{Query\-Min\-Value}$()$ in \textbf{worst-case $O(1)$ time}, and read-only global \texttt{Query\-Min\-With\-Argmin}$()$ (under canonical rightmost tie-breaking $\max\arg\min_i Y_i$) in \textbf{worst-case $O\bigl(1 + \frac{\log N}{\log\log \max(4, N)}\bigr)$ time}. \emph{(Node-wide excess clamping does \textbf{not} support sub-interval \texttt{RangeMin}$(L, R)$, and we state this strictly as an upper bound rather than invoking the indexed \texttt{Signed\-Prefix\-Sum}$(i)$ lower bound of~\cite{husfeldt1996lower}.)}
  \item \textbf{(Exact Separation Between \textup{\texttt{QuerySlope}} and \textup{\texttt{ArgminSlope}} on Convex Bounded Hinges):} On $X=\{0,\dots,N-1\}$, both variants require convexity ($\Delta^2 Y_i\ge0$) initially and after every update. The hinge $\Delta s\cdot(i-\xi)_+$ and the step $\delta\cdot\mathbf{1}[i\ge p]$ have $\xi,p,\Delta s,\delta\in\mathbb{Z}$ and $|\Delta s|,|\delta|\le K$. Take an integer $K\ge1$ with $K=(\log\max(2,N))^{O(1)}$ and fix an integer $L\ge\max(2,N,K)$ bounding all input magnitudes (including initial ordinates, breakpoints and query slopes) and, initially and after each update, all $|D_i|$ for hinge index queries or all $|Y_i|$ for full step queries. For at most $U$ updates, $L$ and $w$ may depend on $U$. For arbitrarily long histories one pair $(L,w)$ must work for every prefix, independently of its length. Require $\log_2(2+L)=O(w)$ with uniform constants, addressable storage, unit-cost exact constant-word scalar arithmetic (including products, division, comparisons and all intermediates and outputs), and unit-cost unsigned word operations (including multiplication, shifts and masks). For hinges, store $D_1 = Y_1 - Y_0$ (for $N \ge 2$) and the $M := \max(0, N - 2)$ second differences $c_{r} = \Delta^2 Y_{r+1} \ge 0$ ($0 \le r < M$) in an active-node loop-free two-buffer SWAR $B$-ary prefix-sum tree initialized bottom-up in deterministic $O(N)$ time (inspired by Dietz~\cite{dietz1989optimal}, with $O(1)$ empty tree at $M = 0$ for $N \in \{1, 2\}$, at least one internal level whenever $M \ge 1$, and unpacked binary fallback when $B_{\mathrm{cand}}(M, K) < 2$; Appendix~\ref{app:sublog}): a hinge at $\xi \ge N - 1$ is a no-op, $\xi \le 0$ adds $\Delta s$ to scalar $D_1$ (when $N \ge 2$), and $1 \le \xi \le N - 2$ adds $\Delta s$ to single entry $c_{\xi - 1}$. This supports updates in \textbf{deterministic worst-case $O\bigl(1 + \frac{\log N}{\log\log \max(4, N)}\bigr)$ time} and \texttt{Argmin\-Slope}$(s) = \max(\{0\} \cup \allowbreak \{1 \le i < N : D_1 + \sum_{r=0}^{i-2} c_r \le s\})$ ($0$ when $N = 1$, empty sum at $i = 1$) in \textbf{worst-case $O(\log(2N))$ time}. In the common input regime with $w=\Theta(\log N)$ and $t_q=O(\log N)$, Theorem~\ref{thm:lb-hinge}(2) gives an $\Omega(\log N)$ update lower bound for full numerical \texttt{Query\-Slope} under unit hinges. For steps, storing scalar $Y_0$ (shifted when $p \le 0$) plus explicit non-decreasing $D_i = Y_i - Y_{i-1}$ ($1 \le i < N$, length $M = N - 1$, $M = 0$ at $N = 1$, updated at single entry $D_p$ when $1 \le p < N$) and one SWAR prefix tree over $D_1, \dots, D_{N-1}$ supports \textbf{full} 5-field \texttt{Query\-Slope}$(s)$ in deterministic worst-case $t_u = O\bigl(1 + \frac{\log N}{\log\log \max(4, N)}\bigr)$ and $t_q = O(\log(2N))$ time.
\end{enumerate}
\end{theorem}
\begin{proof}[Proof sketch]
Complete proofs appear in Appendix~\ref{app:sublog}. In~(1), constructing only occupied blocks yields $O(1 + N/B)$ internal nodes and $O(N)$ words/init; whole-subtree covers add to full-word \texttt{node\-Lazy}, whole-child covers add via SWAR to \texttt{cur\-Word}, \texttt{cur\-Delta\-Word}, and \texttt{since\-Zero\-Word}, and partial covers ($\le 2$ per node) flush $\mathrm{prevDelta}[j] + \allowbreak \mathrm{curDelta}[j]$ into $\mathrm{child}[j].\allowbreak\mathrm{nodeLazy}$ in $O(1)$ time before recursing; Pass~1 ($\lceil B/2 \rceil$ steps, $2$ children/step) flushes all children every epoch so \texttt{prev\-Delta\-Word} is zero before rollover, Pass~2 ($\lfloor B/2 \rfloor$ steps, $3$ children/step) prepares clamped excesses ($Z = 2BK, \allowbreak \mathrm{CLAMP} = 6BK + 1$), and rollover subtracts bias $DZ = BK$ across all $B$ lanes before ORing \texttt{pad\-Word} onto unused lanes, with lookup table size $2^{B b} \le \sqrt{N} = o(N)$. In~(2), under the stated word contract, active-only internal-node allocation $\sum_{j=1}^{H-1}\lceil M / B^j \rceil = O(1 + M/B)$ initializes \texttt{child\-Sum} and \texttt{base\-Pref} bottom-up in $O(N)$ time, enforces $H \ge 2$ whenever $M \ge 1$, and, on the packed branch, updates the suffix of \texttt{cur\-Delta\-Word} in $O(1)$ word operations and flushes $1$ lane of \texttt{prev\-Delta\-Word} into \texttt{base\-Pref} per visit.
\end{proof}
\section{Applications}\label{sec:apps}

\subsection{Machine-Survival Scheduling on Chains and Fixed Universes}\label{subsec:candy-app}

Our motivating application arises from scheduling $n \ge 1$ machines $V = \{0, \dots, n-1\}$ along a path with non-negative integer initial lifetimes $a_0, \dots, a_{n-1} \in \mathbb{Z}_{\ge 0}$ and a coin bank initialized to $0$ at day $t = 0$. Given a protected subset $P \subseteq V$ (for path queries, $P = [\ell, r)$) that must survive $[0, T)$, the physical scheduling game obeys six explicit resource rules:
\begin{enumerate}[label=\textbf{(R\arabic*)}, leftmargin=2.4em, itemsep=1pt]
  \item \emph{Supply generation at death:} At day $t = 0, 1, \dots$, alive machines carry remaining limit $L_i \ge 0$ (initially $L_i = a_i$). The player assigns integer boosts $b_i \ge 0$ to alive machines; \emph{only} a dying machine ($L_i = 0$) assigned $b_i = 0$ is permanently scrapped at day $t$ and yields $1$ spare coin (machines with $L_i > 0$ cannot be scrapped prematurely, and surviving machines end day $t$ with $L_i \leftarrow L_i + b_i - 1$).
  \item \emph{No self-supply from protected machines:} Scrapping any protected machine $p \in P$ terminates survival immediately at day $t$; hence protected machines $p \in P$ can \emph{never} contribute usable coins during $[0, T)$.
  \item \emph{Single-use consumption:} Each coin repairs one machine for a single unit boost ($+1$ to $L_i$) and is permanently consumed.
  \item \emph{Cross-day storage:} Unused coins carry forward in the bank across arbitrarily many future days without expiration.
  \item \emph{Nested release-time eligibility:} An unboosted unprotected machine $u \in V \setminus P$ dies at day $a_u$ and releases $1$ coin usable on all days $\tau \in [r_u^{\mathrm{rel}}, \infty) \cap \mathbb{Z}_{\ge 0}$ (whereas spending $k \ge 1$ coins on $u \notin P$ consumes $k$ coins only to delay $u$'s single coin, never helping). Thus the set of coins eligible on day $\tau$ is $\{u \in V \setminus P : r_u^{\mathrm{rel}} \le \tau\}$, which is \emph{monotonically nested by release time}.
  \item \emph{Within-day turnaround order:} Under our primary \textbf{Convention~B (strict next-day turnaround)}, day-$t$ boosts must be paid from coins already banked \emph{before} day-$t$ scraps arrive ($\sum_i b_i \le \mathrm{coins}_t$), so $r_u^{\mathrm{rel}} = a_u + 1$ and usable unprotected supply at day $t$ is $C_P^{\mathrm{B}}(t) := \#\{u \in V \setminus P : a_u < t\}$. (Under \textbf{Convention~A}, day-$t$ scraps are usable immediately on day $t$, giving $r_u^{\mathrm{rel}} = a_u$ and $C_P^{\mathrm{A}}(t) := \#\{u \in V \setminus P : a_u \le t\}$.)
\end{enumerate}

\paragraph{Bidirectional Cumulative Hall Reduction and Cancellation Origin of $h_a(t)$.}
Each protected machine $p \in P$ runs free on days $0, \dots, a_p - 1$ and requires $1$ coin per day from day $a_p$ onward, imposing true cumulative coin demand $d_{a_p}(t) := \max(0, t + 1 - a_p)$ across $[0, t]$. Because single-use supplies (R3) with unbounded carryover (R4) have release-nested eligibility intervals $[r_u^{\mathrm{rel}}, \infty)$ (R5), Hall's marriage theorem (realized constructively by leaving all $u \notin P$ unboosted and paying $1$ coin from the FIFO bank whenever $p \in P$ hits $L_p = 0$; necessity follows since any valid schedule up to day $t$ spends $\ge \sum_{p \in P} d_{a_p}(t)$ coins while collecting at most $1$ coin per $u \notin P$ with $r_u^{\mathrm{rel}} \le t$, minus any net coin loss on boosted $u \notin P$) establishes that $P$ survives $[0, T)$ under Convention~B \textbf{if and only if} $C_P^{\mathrm{B}}(t) - \sum_{p \in P} d_{a_p}(t) \ge 0$ for all $0 \le t < T$. To make the baseline supply independent of $P$, write $G(t) := \#\{v \in V : a_v < t\} = C_P^{\mathrm{B}}(t) + \sum_{p \in P} \mathbf{1}[t > a_p]$; moving the uncollectible protected self-supply $\sum_{p \in P} \mathbf{1}[t > a_p]$ (rule R2) to the demand side yields the exact identity
\[
  C_P^{\mathrm{B}}(t) - \sum_{p \in P} d_{a_p}(t) \;=\; G(t) - \sum_{p \in P} \bigl(\max(0, t + 1 - a_p) + \mathbf{1}[t > a_p]\bigr) \;=\; G(t) - \sum_{p \in P} h_{a_p}(t),
\]
where $h_a(t) := \mathbf{1}[t = a] + (t + 2 - a)\,\mathbf{1}[t > a]$ (under Convention~A, $G^{\mathrm{A}}(t) = \#\{v \in V : a_v \le t\}$ and $h_a^{\mathrm{A}}(t) = d_a(t) + \mathbf{1}[t \ge a] = (t + 2 - a)\mathbf{1}[t \ge a]$). For example, on $a = (0, 0, 1)$ protecting only $P = \{2\}$ ($a_2 = 1$) under Convention~B: at day $t = 2$, true usable supply from $\{0, 1\}$ is $C_P^{\mathrm{B}}(2) = 2$ and true demand is $d_1(2) = 2$, while $G(2) = 3$ and $h_1(2) = 3$ cancel machine~$2$'s uncollectible coin to give $G(2) - h_1(2) = 0 \ge 0$, with failure at day $T(\{2\}) = 3$. For $P=\emptyset$ set $T(P)=+\infty$ immediately, including a zero-length interval $[\ell,\ell)$. Otherwise the day $\max_u a_u+n+1$ has supply $n$ and at least one kernel of value at least $n+3$, so the following minimum exists:
\[
  T(P) \;:=\; \min\Bigl\{\, t \in \mathbb{Z}_{\ge 0} : G(t) - \sum_{p \in P} h_{a_p}(t) < 0 \,\Bigr\}.
\]
Letting $X = (x_0 < \dots < x_{D-1})$ ($2 \le D \le n + 1$) be the sorted distinct lifetimes augmented with sentinel $\max_u a_u + n + 1$ (and $x_{-1} := -1$), on each right-closed integer grid gap $x_{d-1} < t \le x_d$, the supply $G(t) = \#\{u : a_u \le x_{d-1}\}$ is constant while $\sum_{p \in P} h_{a_p}(t)$ grows non-decreasingly. Hence any non-empty $P$ fails on $[0, x_d]$ if and only if the grid surplus $Y_d(P) := G(x_d) - \sum_{p \in P} h_{a_p}(x_d)$ satisfies $\min_{0 \le r \le d} Y_r(P) < 0$ (and at $x_{D-1} = \max_u a_u + n + 1$, $G(x_{D-1}) = n$ while $\sum_{p \in P} h_{a_p}(x_{D-1}) \ge n + 3 > n$, forcing failure at or before $x_{D-1}$).

\begin{theorem}[Single-Spine \textsc{ShenBao} Kernel Primitive, Offline Chain $O((n+q)\log^2(2n))$, and Online Survival]\label{thm:candy-apps}
Under the exact constant-word RAM premise (Section~\ref{subsec:arith-model}, item~\ref{item:model-ii}):
\begin{enumerate}[leftmargin=1.8em]
  \item \textbf{(Single-Spine Bounded-Drift Execution in \textup{\texttt{ShenBaoC4::active}}):} Over any sorted grid $X = (x_0 < \dots < x_{D-1})$ ($D \ge 1$), every kernel update $\pm h_a(x)$ ($a \in \mathbb{Z}$) has sampled secant amplitude $\delta_X(\pm h_a) \le 2$ (with adjacent secants in $[-2, +2]$) and activates at most one child at every internal segment-tree node $v = [lo, hi]$ ($mid = \lfloor(lo + hi)/2\rfloor$). For $a<x_0$ apply the global affine shift $\pm(x+2-a)$. For $a>x_{D-1}$ return immediately. Otherwise define $e:=\min\{d:x_d\ge a\}$. At equality, including either endpoint, sample $e$ receives $\pm1$. For $x_e>a$ it receives $\pm(x_e+2-a)$. On a singleton this completes the update. At each internal node on the path to $e$, either $e \le mid$ (so $[mid+1, hi]$ receives pure affine shift $\pm(x + 2 - a)$) or $e \ge mid + 1$ (so $[lo, mid]$ receives $0$). Consequently, \texttt{ShenBaoC4::active}$(a, \pm 1)$ executes at most one root-to-leaf projected-boundary radius-$4/8$ pass (\texttt{changeUnit}, Lemma~\ref{lem:proj-boundaries}(3)) with zero slab planning or auxiliary queues, supporting \texttt{init} in $O(D)$, \texttt{active}$(a, \pm 1)$ in deterministic worst-case $O(\log(2D))$, past-segment affine aggregation (\texttt{affine}) in $O(1)$, and \texttt{safe}$() : (M_Y(0) \ge 0)$ in worst-case $O(\log(2D))$ time.
  \item \textbf{(Offline Chain Survival):} Given $n \ge 1$ machines and $q \ge 1$ path-interval queries $0 \le \ell_j \le r_j \le n$ (answering empty intervals $\ell_j = r_j$ immediately as $+\infty$ in $O(1)$ time), combining parallel binary search over candidate grid sub-ranges with atomic active-lifetime event partitioning, pre-recursion scan/parent buffer release, and monotone sliding-window sweeps powered by \texttt{ShenBaoC4} computes all $q$ exact failure times in \textbf{deterministic worst-case $O\bigl((n + q)\log^2(2n)\bigr)$ time and $O(n + q)$ peak live words of space}.
  \item \textbf{(Online Dynamic Fixed-Universe Survival):} Suppose all initial and updated machine lifetimes ($n \ge 1$) belong to a pre-known finite non-empty candidate universe $\mathcal{U} \subset \mathbb{Z}_{\ge 0}$ augmented with sentinel $\max(\mathcal{U}) + n + 1$ ($D = |\mathcal{U}| + 1$, empty-set convention $T(\emptyset) = +\infty$). Maintaining \texttt{ShenBaoC4} plus three Fenwick trees over $X$ (tracking total machine counts, protected machine counts, and protected lifetime sums) supports machine lifetime updates $a_v \leftarrow a_v' \in \mathcal{U}$ (via two $\delta_X \le 1$ \texttt{step} calls for $G(x_d) = \#\{u : a_u \le x_d - 1\}$ and, if $v \in P$, two $\delta_X \le 2$ \texttt{active} calls) and protected-set flips ($v \in P \leftrightarrow v \notin P$, via one \texttt{active} call) in \textbf{deterministic worst-case $O(\log(2D))$ time}, and exact survival queries $T(P)$ in \textbf{deterministic worst-case $O(\log^2(2D))$ time} via positive-bridge-pruned subtree descent, in $O(D + n)$ space.
\end{enumerate}
\end{theorem}
\begin{proof}
For~(1), if $D = 1$, $\delta_X(\pm h_a) = 0 \le 2$ by Definition~\ref{def:update-params}(2). Assume $D \ge 2$: if $a < x_0$ or $a > x_{D-1}$, $h_a|_X$ is affine of slope $1$ or $0$ ($\delta_X = 0$). Otherwise $e = \min\{d : x_d \ge a\} \in [0, D-1]$. Every adjacent edge strictly left of $e - 1$ has secant $0$, and every adjacent edge strictly right of $e$ ($p \ge e + 1$) has secant $1$. For the up to two boundary edges adjacent to $e$: if $x_e = a$, then $(h_a(x_e) - 0)/(x_e - x_{e-1}) = 1/(x_e - x_{e-1}) \in (0, 1]$ whenever $e \ge 1$ (absent when $e = 0$), and $(h_a(x_{e+1}) - 1)/(x_{e+1} - x_e) = 1 + 1/(x_{e+1} - x_e) \in (1, 2]$ whenever $e \le D - 2$ (absent when $e = D - 1$); if $x_{e-1} < a < x_e$ (requiring $e \ge 1$; recall $a < x_0$ was handled above), the single boundary edge $(e-1, e)$ has secant $(x_e + 2 - a)/(x_e - x_{e-1}) \le (x_e - x_{e-1} + 1)/(x_e - x_{e-1}) \le 2$, while all edges $p \ge e$ (if $e \le D - 2$) have secant $1$. Thus all present adjacent secants of $h_a$ lie in $[0, 2]$, so $\delta_X(\pm h_a) \le 2$, and a \texttt{changeUnit} pass, when needed, takes worst-case $O(\log(2D))$ time by Lemma~\ref{lem:proj-boundaries}(3).

For~(2), empty queries $\ell_j = r_j$ return $+\infty$ up front in $O(1)$ time. Only nonempty queries enter the event stream. Sort the distinct lifetimes to build $X = (x_0 < \dots < x_{D-1})$ ($D \le n + 1$) in $O(n \log(2n))$ time, and bucket-sort the $2n$ machine endpoints (\texttt{VStart} at $u$, \texttt{VEnd} at $u + 1$ for machine $u$'s unit path segment $[u, u+1)$) and $2q'$ non-empty query endpoints (\texttt{QStart} at $\ell_j$, \texttt{QEnd} at $r_j$) along coordinates $x \in [0, n]$ in $O(n + q)$ time, initializing each event's expired prefix aggregates $(\mathrm{pastCount}, \mathrm{pastSum}) \leftarrow (0, 0)$. A recursive subproblem over date-index range $[lo, hi] \subseteq [0, D-1]$ ($mid = \lfloor(lo + hi)/2\rfloor$) receives an $x$-sorted vector \texttt{events} of all active machines ($a_u \in [x_{lo}, x_{hi}]$) and queries certified to survive $[0, x_{lo-1}]$ and fail by $x_{hi}$, maintaining the inductive invariant that every event at position $x$ carries the exact count and lifetime sum of machines in $[0, x)$ with $a_w < x_{lo}$:
\begin{itemize}[leftmargin=1.8em]
  \item \emph{Two-Pointer Sweep ($lo < hi$):} Skip a subproblem with no queries. If no machine is active in the tested date range, its kernel contribution from active machines is zero. Retain the query endpoints and the affine contributions from earlier lifetimes. No minimum over an empty machine set is needed. Enlarging $P$ can only lower $Y_d(P)$, so $\mathrm{Safe}(\ell, r) \iff \min_{lo \le d \le mid} Y_d([\ell, r)) \ge 0$ is antitone under interval inclusion. Scan \texttt{events} once (skipping machines with $a_u > x_{mid}$, which contribute $h_{a_u} \equiv 0$ on $[lo, mid]$) to compress distinct active event coordinates into cuts $c_0 < \dots < c_{m-1}$ ($m \le |\texttt{events}|$), recording any machine starting at $c_r$. Initialize a shared reusable \texttt{ShenBaoC4} workspace on $[lo, mid]$ with $Y_d(\emptyset) = G(x_d)$ in $O(mid - lo + 1)$ time, and advance right pointer $q = 1, \dots, m - 1$ with monotone left pointer $p$. Use sign $-1$ to insert $[c_{q-1},c_q)$ and $+1$ to remove $[c_p,c_{p+1})$. Each machine with $a_u\in[x_{lo},x_{mid}]$ retains both integer cuts $u,u+1$, so any elementary segment containing such a machine is its unit segment. Apply its signed contribution by \texttt{active} in $O(\log(2D))$ time. On every other segment let $C,S$ be the right minus left endpoint differences of $\mathrm{pastCount},\mathrm{pastSum}$. For every tested date $t$, machines with $a_u>x_{mid}$ contribute zero, even when mixed with expired machines. The latter contribute $C(t+2)-S$ in total. Apply this signed affine term in $O(1)$ time, skipping it when $C=0$. Start with $p=0$. After each insertion, while $p<q$ and \texttt{safe}$()$ is false, remove $[c_p,c_{p+1})$ and increment $p$. On a true test, or at $p=q$ (the empty interval is safe without a test), record $\texttt{firstSafe}[q]=p$ and end this $q$-iteration. Retain $[c_p,c_q)$ for the next insertion. Earlier left cuts remain unsafe when the right endpoint grows, and each failed test advances $p$, so no first safe cut is skipped or candidate retested for the same $q$. There are at most $m-1$ failed tests in total and at most one successful test per $q$, hence $O(|\texttt{events}|)$ calls. In one scan route $[c_i,c_q)$ left exactly when $i<\texttt{firstSafe}[q]$, setting $\mathrm{goesLeft}_j$ accordingly.
  \item \emph{Duplicate-Coordinate Event Partition and Linear Peak-Space Schedule:} Immediately release \texttt{cuts} and \texttt{firstSafe} before partitioning. Scan \texttt{events} in equal-coordinate groups $\{x = x_0\}$ along $0 \le x_0 \le n$ with running left-going machine counters $(\mathrm{addCnt}, \mathrm{addSum}) = (0, 0)$: every active machine $u$ sends \emph{both} endpoints (\texttt{VStart} at $u$, \texttt{VEnd} at $u+1$) to \texttt{leftEv} if $a_u \le x_{mid}$ and to \texttt{rightEv} if $a_u > x_{mid}$; every query $j$ sends \emph{both} endpoints to \texttt{leftEv} if $\mathrm{goesLeft}_j$ and to \texttt{rightEv} otherwise; every event routed to \texttt{rightEv} at coordinate $x_0$ adds $(\mathrm{addCnt}, \mathrm{addSum})$ to its $(\mathrm{pastCount}, \mathrm{pastSum})$; and \emph{after} processing the group at $x_0$, if a \texttt{VStart} at $x_0$ had $a_u \le x_{mid}$ (so machine $u$ lies in $[0, x)$ for all $x > x_0$), increment $\mathrm{addCnt} \mathrel{+}= 1, \mathrm{addSum} \mathrel{+}= a_u$. This preserves the exact prefix invariant on $[mid+1, hi]$ for arbitrary shuffled lifetimes and coinciding event coordinates while discarding left-going machine records from \texttt{rightEv}. Release the parent \texttt{events} buffer \emph{before} recursing into $[lo, mid]$ (moving \texttt{leftEv}) and $[mid+1, hi]$ (moving \texttt{rightEv}, freeing either child buffer immediately if it contains zero queries). Because the active subproblem and all suspended right-sibling buffers along the $O(\log(2D))$ recursion stack partition a subset of the $2n + 2q'$ original endpoint records (with at most one $2\times$ copy transiently alive during a single node's partition after \texttt{cuts}/\texttt{firstSafe} were freed) and share one $O(D)$-word \texttt{ShenBaoC4} instance, peak live memory is $O(n + q)$ words. Here each retained buffer has capacity proportional to its owned record count plus one. In particular a pending sibling does not reserve capacity proportional to the parent's event count. The word premise includes addresses and indices for the $O(n+q)$ words and for all $q$ answers.
  \item \emph{Leaf Intra-Gap Recovery ($lo = hi$) and Total Time:} At $lo = hi$, subtracting \texttt{QStart} from \texttt{QEnd} recovers the exact count $\mathrm{cnt}$ and lifetime sum $\mathrm{sum}$ of machines in $[\ell_j, r_j)$ with $a_u < x_{lo}$; failure occurs strictly before $x_{lo}$ iff $\mathrm{cnt} > 0$ and $\mathrm{cnt}(x_{lo} + 1) - \mathrm{sum} > G(x_{lo})$, giving exact failure day $\lfloor(\mathrm{sum} + G(x_{lo}))/\mathrm{cnt}\rfloor - 1 \in (x_{lo-1}, x_{lo} - 1]$, and otherwise $x_{lo}$, after which leaf \texttt{events} is freed. Across each of the $\le \lceil \log_2 D \rceil + 1 = O(\log(2n))$ recursion levels, disjoint subproblems do $O(D) \subseteq O(n)$ total \texttt{init}, at most $2n$ \texttt{active} calls (each machine is active in at most one node per level), and $O(n + q)$ calls to \texttt{safe}$()$ and \texttt{affine}, yielding deterministic worst-case $O\bigl((n + q)\log^2(2n)\bigr)$ time.
\end{itemize}

For~(3), if $|P| = 0$, return $+\infty$ in $O(1)$ time. When $|P| \ge 1$, the sentinel $\max(\mathcal{U}) + n + 1$ guarantees $\min_d Y_d < 0$. Descend from root $v = 1$ accumulating ancestor tags $(t, b) = (0, 0)$ on any node $v$ certified to satisfy $\min_{I_v} Y < 0$: if $t + \mathrm{bridge}_v > 0$, slope $0 < t + \mathrm{bridge}_v$ routes strictly left so $\min_{2v} Y = \min_{I_v} Y < 0$ in $O(1)$ time without probing; if $t + \mathrm{bridge}_v \le 0$, letting $(t', b') = (t + \mathrm{tilt}_v, b + \mathrm{shift}_v)$, one read-only call \texttt{supportCursor}$(2v, lo, mid, -t')$ evaluates $\min_{i \in L(v)} Y_i = b' + M_{2v}(-t')$ in $O(\log(2|I_{2v}|))$ time and branches left iff $< 0$. Summing over $\le \lceil \log_2 D \rceil$ levels takes worst-case $O(\log^2(2D))$ time, and three $O(\log(2D))$ Fenwick prefix queries recover $G(x_{d^*})$, $\mathrm{cnt}$, and $\mathrm{sum}$ for intra-gap recovery.
\end{proof}
\section{Experimental Evaluation}\label{sec:experiments}

We evaluate the C++17 reference implementation of \textsc{ShenBao} \texttt{C4.0} (\texttt{ShenBaoC4}, incorporating leaf-level affine folding in \texttt{ShenBaoC::apply}) alongside classical $O(n \log n)$ divide-and-conquer hull-tree and $O((n+q)\log^4 n)$ batch-envelope baselines in a standalone verification and benchmark harness (\texttt{c4\_unified\_benchmarks.cpp} and \texttt{verify\_c4\_standalone\_audit.cpp}). In accordance with our methodological rules (Section~\ref{sec:limitations}), experiments characterize constant factors, inspect internal slab-dispatch behavior, and check query and ordinate outputs against an independent discrete-hull oracle; asymptotic worst-case claims rest solely on formal proofs.

\subsection{Setup, Measurement Protocol, and Independent Oracle Verification}

Tables~\ref{tab:w1-scaling}--\ref{tab:w2-w10} report the archived C++17 measurements (Intel Core i9-14900HX, Windows~11, \texttt{zig c++}, signed 128-bit C4 arithmetic). Table~\ref{tab:w11-chain} also reports a separate LLVM-MinGW Clang~23.1.7 replay. The base seeds are $1,42,777,2026,20261205$, with workload-specific offsets. Deterministic generators may ignore the seed. We separate the following passes.
\begin{enumerate}[leftmargin=1.8em]
  \item \textbf{Counter pass} (\texttt{-O2 -UNDEBUG}, structural counters enabled). Visits count tree nodes and residual-link traversals. Other counters record localization probes, cuts and slab dispatches. Heap figures count reported container capacities on the first seed. W1 checks materialization after rebuild and compares indices and objective values against a separate divide-and-conquer tree. For W2--W10 the array oracle checks the returned amplitude of each generic update, then the materialized array and five-field queries after the batch. W10 also checks the specialized kernel. These checks run outside timed regions.
  \item \textbf{Timing pass} (\texttt{-O2 -DNDEBUG}). We report medians over the five runs. For generic updates the driver prepares inputs and output buffers before timing. W11 times complete solver calls, including internal allocations, in batch, active, piecewise order. The three engines share the offline driver. We compare their answer arrays after timing.
\end{enumerate}
In addition, our standalone verification suite (\texttt{verify\_\-c4\_\-standalone\_\-audit.cpp}, executed under both \texttt{zig c++} UBSan and \texttt{LLVM-MinGW} ASan+UBSan) tests $|b_u| = 2^{55}$ boundary rounding, $k = 4{,}096$-knot \texttt{addSpline} summation-by-parts telescoping, $100{,}000$-round single-point zero-cut leaf-folding workloads, exact $(m+1)^2$ single-step visits for all $m \in [7, 14]$, multi-slab staircase visits for $m - d \in [6, 8]$, $2{,}400$ randomized multi-primitive updates ($28{,}800$ full-cell and linked-chain queries with per-step \texttt{materialize}$()$ checks), \texttt{Packed\-Excess\-Bary\-Tree}, loop-free SWAR $B$-ary convex prefix trees across $N \in [1, 256]$, physical multi-day coin-bank game-tree DFS vs.\ Hall survival equivalence, online dynamic fixed-universe survival (\texttt{Online\-Dynamic\-Survival\-C4}), and exact peak live object counts on adversarial offline chain recursions.

\subsection{Initialization, Rebuild, and Memory Scaling (Workload W1)}

Table~\ref{tab:w1-scaling} reports container capacities and timings. The C4 layout here uses $1{,}424$ bytes per point. At $n=262{,}144$, the ratio of divide-and-conquer initialization time to C4 rebuild time was $1.36$. These are different operations. The separate C4 initialization and query stream draws one ordinate vector per grid, whereas the rebuild stream interleaves two draws per point. Equal seed labels therefore do not imply identical W1 arrays.

\begin{table}[t]
\centering
\caption{Workload W1: Initialization time, in-place rebuild time ($5$-seed median $\mu$s at \texttt{-O2 -DNDEBUG}), full-cell query time, and post-\texttt{init} container capacities ($\text{MiB} = 2^{20}$\,B) across grid sizes $n$.}\label{tab:w1-scaling}
\resizebox{\textwidth}{!}{%
\begin{tabular}{@{}rrrrrr@{}}
\toprule
Grid $n$ & D\&C \texttt{Init} ($\mu$s) & \texttt{C4.0} \texttt{Init} ($\mu$s) & \texttt{C4.0} \texttt{Rebuild} ($\mu$s) & \texttt{C4.0} \texttt{Query} ($\mu$s) & Post-\texttt{init} Heap (\texttt{C4.0} / D\&C) \\
\midrule
$4{,}096$   & $1{,}635.3$   & $1{,}869.9$   & $518.4$      & $0.050$ & $5.56$ / $0.80$\,MiB \\
$16{,}384$  & $7{,}490.7$   & $10{,}610.7$  & $7{,}239.3$  & $0.072$ & $22.25$ / $3.31$\,MiB \\
$65{,}536$  & $33{,}863.1$  & $34{,}903.2$  & $25{,}127.7$ & $0.072$ & $89.00$ / $13.75$\,MiB \\
$262{,}144$ & $145{,}623.5$ & $202{,}155.5$ & $107{,}081.6$& $0.098$ & $356.00$ / $57.00$\,MiB \\
\bottomrule
\end{tabular}%
}
\end{table}

\subsection{Structured Update, Adversarial, and Offline Chain Workloads (W2--W11)}

Table~\ref{tab:w2-w10} shows the archived medians and mean counters. Unit and direct flags may both be set for one slab when different cuts take different paths. Thus the columns need not sum to the number of slabs.
\begin{itemize}[leftmargin=1.8em]
  \item W2 uses bounded pivots. W3b has an explicit override and two structural cuts, with both unit and direct flags set. W7 alternates steps and impulses with magnitudes at most $10^{12}$. The measured rates do not establish magnitude-independent machine latency.
  \item W4a uses $64$ successive slope changes of $\pm1$. Its global amplitude is the range of the cumulative slopes. Across the $1{,}500$ updates we measured $5\le\delta\le28$, despite the small individual changes. W4b adds overrides. W5a averages $62.819$ affine, $0.038$ direct and $1.143$ rebuilt slabs. W5b combines a large pulse with $255$ unit hinges.
  \item W6 varies the grid gaps, and W8 alternates signs. In W9 the sampled update vanishes, but the compiler still uses $1{,}522.7$ probes on average before the root exit. For W10 the specialized kernel reduces mean visits from $587.0$ to $229.2$.
  \item \textbf{Offline survival (W11).} For mode $m=1,2,3$ use \texttt{mt19937\_64} with seed $s+1100+17m$. W11a draws lifetimes with replacement in $[0,5n)$. W11b sets $a_i=3(i\bmod200)+b_i$ for random bits $b_i$ and draws endpoints in opposite halves. W11c permutes the values $2i$. Modes a and c draw both endpoints over the full array and sort them. All modes include both sampled endpoints.
\end{itemize}

Under Convention~B a nonempty interval fails on day zero exactly when it contains a zero lifetime. The bank starts empty and that day's scraps arrive too late. The answer is the first failing integer day in $[0,\max_i a_i+n+1]$ and may lie between grid points. Empty intervals, absent here, use $-1$ for mathematical infinity. Independent day-by-day simulation checked all $300{,}000$ answers in the replay. Day-zero counts per $100{,}000$ queries were $8{,}098$, $99{,}945$ and $35{,}770$ for a, b and c. Only $55$ W11b queries survived day zero. This workload gives little evidence about late failures.

The active engine beat the batch engine on a and c in the archive, while the batch engine was faster in all three replay rows. The input definitions are unchanged. Table~\ref{tab:w11-chain} reports the two builds separately. These runs cannot isolate a causal effect of grid size or arithmetic width.

\begin{table}[t]
\centering
\caption{Workloads W2--W10 ($n = 65{,}536$, except $n = 65{,}537$ on W9): $5$-seed median per-operation wall-clock times at \texttt{-O2 -DNDEBUG} and $5$-seed mean structural and slab-dispatch counts (\texttt{Aff}\,/\,\texttt{Unit}\,/\,\texttt{Dir}\,/\,\texttt{Reb}) per update ($100\%$ exact-oracle agreement across all $5$ seeds in the verification pass).}\label{tab:w2-w10}
\resizebox{\textwidth}{!}{%
\begin{tabular}{@{}lrrrrrc@{}}
\toprule
Workload & \texttt{C4} Upd ($\mu$s) & \texttt{C4} Qry ($\mu$s) & Core Visits & Loc Probes & Cuts $r$ & Slabs (\texttt{Aff}\,/\,\texttt{Unit}\,/\,\texttt{Dir}\,/\,\texttt{Reb}) \\
\midrule
W2: Single bounded ($\delta \le 2$)         & $22.03$    & $0.070$ & $138.1$      & $31.5$      & $1.0$   & $1.0\ /\ 1.0\ /\ 0.0\ /\ 0.0$ \\
W3a: Single arb.\ (random)                  & $16.18$    & $0.067$ & $301.1$      & $31.5$      & $1.0$   & $1.0\ /\ 0.0\ /\ 1.0\ /\ 0.0$ \\
W3b: Single arb.\ (parabola witness)        & $6.81$     & $1.169$ & $302.5$      & $4.0$       & $2.0$   & $1.0\ /\ 1.0\ /\ 1.0\ /\ 0.0$ \\
W4a: Multi-$64$ continuous ($5\le\delta\le28$)  & $675.79$   & $0.779$ & $10{,}510.9$ & $1{,}408.0$ & $64.0$  & $1.0\ /\ 63.0\ /\ 0.0\ /\ 0.0$ \\
W4b: Multi-$64$ discont.\ + override        & $517.90$   & $0.067$ & $14{,}142.0$ & $1{,}408.0$ & $128.0$ & $64.0\ /\ 0.0\ /\ 64.0\ /\ 0.0$ \\
W5a: Clustered ($64$ cuts in $256$)         & $468.56$   & $0.151$ & $10{,}602.1$ & $472.4$     & $64.0$  & $62.819\ /\ 0.0\ /\ 0.038\ /\ 1.143$ \\
W5b: Heterog.\ ($1$ huge + $255$ unit)      & $1{,}360.08$& $0.891$& $12{,}622.2$ & $4{,}098.0$ & $256.0$ & $127.0\ /\ 128.0\ /\ 1.0\ /\ 0.0$ \\
W6: Non-uniform grid (gaps $1..10^6$)       & $61.17$    & $0.077$ & $892.9$      & $98.4$      & $3.4$   & $1.5\ /\ 0.3\ /\ 1.9\ /\ 0.0$ \\
W7: Huge steps \& point impulses            & $14.88$    & $0.069$ & $483.9$      & $31.5$      & $2.0$   & $1.0\ /\ 0.248\ /\ 1.0\ /\ 0.0$ \\
W8: Alternating $\pm$ oscillations          & $7.95$     & $0.063$ & $278.1$      & $30.9$      & $1.0$   & $1.0\ /\ 0.0\ /\ 1.0\ /\ 0.0$ \\
W9: Off-grid cancel ($r=64, \delta=0$)      & $7.57$     & $0.075$ & $1.0$        & $1{,}522.7$ & $64.0$  & $0.0\ /\ 0.0\ /\ 0.0\ /\ 0.0$ \\
W10: Survival kernel (\texttt{addPiecewise})*& $34.47$   & $0.056$ & $587.0$      & $31.5$      & $2.0$   & $1.0\ /\ 1.0\ /\ 0.0\ /\ 0.0$ \\
\bottomrule
\end{tabular}%
}
\vspace{2pt}
{\footnotesize *On W10, dedicated single-spine \texttt{ShenBaoC4::active}$(a, \pm 1)$ executes in \textbf{$15.96\,\mu$s/update} ($229.2$ core visits) and \textbf{$0.059\,\mu$s/query}, producing bit-identical ordinates and all five full-cell query fields.\par}
\end{table}

\begin{table}[t]
\centering
\caption{W11 offline solver medians in ms ($n=q=20{,}000$, five seeds). Each timing cell lists archive / replay. The last column counts replay queries failing on day zero, pooled across seeds.}\label{tab:w11-chain}
\resizebox{\textwidth}{!}{%
\begin{tabular}{@{}lrrrr@{}}
\toprule
Workload and grid size & Batch & C4 piecewise & C4 active & Day zero \\
\midrule
W11a ($D=18{,}064\text{--}18{,}165$) & 1712.04 / 525.38 & 2361.35 / 1594.83 & 1007.38 / 650.56 & 8,098 \\
W11b ($D=401$) & 481.45 / 152.54 & 1061.95 / 457.93 & 588.58 / 260.09 & 99,945 \\
W11c ($D=20{,}001$) & 1922.34 / 570.10 & 3350.75 / 1718.17 & 1310.85 / 690.61 & 35,770 \\
\bottomrule
\end{tabular}%
}
\end{table}
\section{Limitations and Open Problems}\label{sec:limitations}

\subsection{Methodological, Model, and Implementation Boundaries}

To ensure transparent interpretation of all results, we summarize seven structural and methodological boundaries of \textsc{ShenBao} (\texttt{C4.0}):
\begin{enumerate}[leftmargin=1.8em]
  \item \textbf{Structural Cuts $r$, Effective Transitions $r_{\mathrm{eff}}$, and Galloping Witnesses:} In Theorem~\ref{thm:c4-main}, $r$ counts distinct internal segment start indices generated by the $k$ input breakpoints rather than post-cancellation transitions $r_{\mathrm{eff}} \le r$. Off-grid cancelling pulses (Appendix~\ref{app:witnesses}) satisfy $r > 0$ with $r_{\mathrm{eff}} = 0$ and $\delta = 0$ while requiring $\Theta(r \log(2n/r))$ comparisons in our concrete galloping localization routine (\texttt{ShenBaoC4::locate}; scoped strictly as an implementation witness rather than a general decision-tree lower bound). When $r = 0$, the bound is stated separately as $O(k + \log(2n))$.
  \item \textbf{Spatially concentrated cuts.} When $1\le r<n/2$ and $\delta>0$, the uniform top tree still costs $\Theta(r\log(2n/r))$ to split and rejoin, even if all cuts lie in one slab. Local budgeting caps the work inside that slab by a linear rebuild. Proposition~\ref{prop:steiner-baseline} gives a family on which the shared traversal is faster.
  \item \textbf{Single-Bridge $O(h)$ versus Full-Spine $O(\log^2 n)$:} Theorem~\ref{thm:join-exact} reconstructs a single split node's bridge in $O(1 + h_A + h_B)$ time, but an arbitrary jump splits $\Theta(\log n)$ ancestors along a cut path whose subtree heights sum to $\Theta(\log^2 n)$.
  \item \textbf{Three-Model Separation, Admissible Logical Observation Points, and Fixed-Width Implementation Boundaries:} In Appendix~\ref{app:arith}, logical ordinates are decoded on $\mathcal T_{\mathrm{trace}}$ by~\eqref{eq:a2-decoded-y}, with stable observations in $\mathcal T_{\mathrm{obs}}$. Public construction enters this trace at the installation commit after reset. Individual installation writes lie outside its domain (Section~\ref{subsubsec:a2-physical}). Conditional on Model~A's quiescent return-state invariant ($|x_i| < H$, quiescent $|Y_i| < H^2$ and $|s_p(Y)| < H$, $H = 2^{B_{\mathrm{state}}}$) together with raw declaration bounds (Section~\ref{subsec:arith-model}, item~\ref{item:model-ii}), canonicalized scalar leaf base ordinates ensure that all Complete-Stage \textbf{(O2)} and Join-Ready \textbf{(O4)} subtrees satisfy $|s_{ij}| < 3 H$ and $|y_i| < 7 H^2$ (sharp scale-independent asymptotic constant~$7$, Proposition~\ref{prop:a2-tightness-7}; exact fixed-$H$ maximum left open in Remark~\ref{rem:a2-fixed-h-open}) and all joined-node lazy tags, local cursor frames, differential links, collection stack accumulators, separator evaluations, and stored base ordinates fit in $2 B_{\mathrm{state}} + O(1)$ bits independently of $n, k$, and $U$---even though open mixed-stage seams \textbf{(O3)} between unjoined children obey only $|s_{i, i+1}| < 14 H^2 / (x_{i+1} - x_i)$ before the passive sibling is tagged (Theorem~\ref{thm:a2-join-ready}(1) and Corollary~\ref{cor:a2-tags-storage}(1)). Conditional on the closed mathematical domain \textup{(C1)--(C4)} ($H_* = 2^{56}$, Model~B), exact-integer Complete-Stage and Join-Ready states satisfy $|s_{ij}| \le 3 H_*$ and $|y_i| \le 10 H_*^2$ (Theorem~\ref{thm:a2-join-ready}(2); fixed-$H_*$ exact maximum left open in Remark~\ref{rem:a2-model-b-open}). Crucially, exact-integer stage bounds do not automatically establish fixed-width machine non-overflow: concrete C++17 execution (Model~III, item~\ref{item:model-iii}) constitutes a separate contract requiring representable indices (e.g., $n \le 2^{31} - 2$ in our checked header), explicit per-entry parameter guards, and subexpression-level non-overflow across every evaluated C++ product and sum.
  \item \textbf{Role of Empirical and Computational Verification:} The workload-specific checks of Section~\ref{sec:experiments}, randomized tests and archived sanitizer runs provide finite evidence. Timing ranks depend on the build. Historical benchmark code and separately checked implementations have different arithmetic contracts. None of these tests proves general overflow safety or an asymptotic bound.
  \item \textbf{Implementation Witnesses versus General Lower Bounds:} The $\Theta(\log^2 n)$ single-step witness ($m \ge 7$), the $\Theta(r \log^2(2n/r))$ multi-slab staircase witness ($m - d \ge 6$), and the off-grid galloping witness in Appendix~\ref{app:witnesses} certify tightness of Theorem~\ref{thm:c4-main}'s analysis for the concrete \texttt{ShenBaoC4} algorithm; they do not rule out fundamentally different $O(n)$-space representations.
  \item \textbf{Model and interface restrictions.} The algorithmic bounds of Sections~\ref{sec:base}--\ref{sec:multi} and~\ref{sec:apps} count exact constant-word RAM operations (Section~\ref{subsec:arith-model}, item~\ref{item:model-ii}). Theorems~\ref{thm:lb-hinge} and~\ref{thm:lb-candy} apply the SUM lower bounds~\cite[Theorem~2.1]{patrascu2006logarithmic} with $\delta=\Theta(w)$ and $w=\Theta(\log n)$. They cover deterministic and zero-error Las Vegas online structures with full numerical queries, including amortized costs. The general bounded-error Monte Carlo extension remains open here. The reductions do not establish the same bounds for unit steps alone, index-only queries, fixed-slope tests, monotone windows or offline algorithms. Conversely, \texttt{PackedExcessBaryTree} (Theorem~\ref{thm:separations}(1)) is proved strictly as a deterministic worst-case upper bound for parameterless \emph{global} minima (distinct from the indexed \texttt{SignedPrefixSum}$(i)$ lower bound of~\cite{husfeldt1996lower}) and does not support sub-interval \texttt{RangeMin}$(L, R)$ (Appendix~\ref{app:sublog}). Dynamic insertion/deletion of grid coordinates outside pre-known universes $\mathcal{U}$ and non-affine curved modulations remain outside our scope.
\end{enumerate}

\paragraph{Finite range-minimum implementation.}
In the checked C++17 range-minimum tree for Theorem~\ref{thm:separations}(1), $n\le 2^{31}-2$ and $K\ge1$. Put $e=\lfloor\log_2 n\rfloor$ and $b_{\rm upper}=1+\lceil\log_2(10K\max(1,\lceil\log_2 n\rceil)+3)\rceil$. Automatic packing requires $e\ge4b_{\rm upper}$. Yet $b_{\rm upper}\ge5$ for $e\le15$ and $b_{\rm upper}\ge9$ for $16\le e\le30$. Thus this selector always falls back to the binary tree. Forcing $B$ under the 24-bit table-index limit exercises the packed algorithm without demonstrating an asymptotic speedup. On an initialized tree, \texttt{applyRangeJump} logs changed records using $O(1+h)$ temporary words for height $h$ and restores them on an exception. This guarantee excludes initialization. A successful lazy update does not certify that every later 64-bit evaluation will fit.

\subsection{Open Problems}

\begin{enumerate}[label=\textbf{OP-\arabic*}, leftmargin=3.2em]
  \item \label{op:single-log} \textbf{Arbitrary-Amplitude Single-Breakpoint Updates in $O(\log n)$ Time:} Does there exist an $O(n)$-space data structure over a fixed grid $X \in \mathbb{Z}^n$ supporting worst-case (or amortized) $O(\log n)$ full integer-slope queries and $O(\log n)$ arbitrary-amplitude single-breakpoint affine updates (closing the gap between Theorem~\ref{thm:lb-hinge}'s $\Omega(\log n)$ lower bound and Corollary~\ref{cor:single-arb}'s $O(\log^2 n)$ upper bound), and more generally $O(k + \log(2n) + \min\{n, r \log(2n/r)\})$ batch updates?
  \item \textbf{General Non-Convex Unit Step Jumps + Full \texttt{QuerySlope}:} On arbitrary non-convex initial ordinates $Y \in \mathbb{Z}^N$, can suffix step updates $Y_i \leftarrow Y_i \pm \mathbf{1}[i \ge p]$ be supported in $t_u = o(\log N)$ time with $t_q = O(\log N)$ full \texttt{QuerySlope}$(s)$ on a Word-RAM (matching the convex-case upper bound of Theorem~\ref{thm:separations}(2)), or does non-convexity restore an $\Omega(\log N)$ cell-probe barrier?
  \item \textbf{Non-Convex Unit Hinges + \texttt{ArgminSlope}-Only Queries:} On non-convex $Y \in \mathbb{Z}^N$, does relaxing \texttt{QuerySlope}$(s)$ to return only the winning index $W_Y(s)$ permit $t_u = o(\log N)$ under unit-slope hinges, or does non-convexity make \texttt{ArgminSlope} as hard as numerical evaluation?
  \item \textbf{Sub-Logarithmic Slope Queries under Polylogarithmic Structured Updates:} Can Demaine and P\v{a}tra\c{s}cu's $O(\log n / \log\log n)$ Word-RAM query bound~\cite{demaine2007tight} be achieved in $O(n)$ space under $\mathrm{polylog}(n)$-time arbitrary-amplitude structured piecewise-affine updates?
  \item \textbf{Tight Bounds for Threshold Survival Queries and Offline Chains:} Can online fixed-universe survival queries ($T(P)$ under $\pm h_a$ updates) be answered in $O(\log D)$ worst-case time alongside $O(\log D)$ updates, and can offline chain survival beat $O((n + q)\log^2 n)$?
\end{enumerate}
\section{Conclusion}\label{sec:conclusion}

We have presented \textsc{ShenBao} (\texttt{C4.0}), a deterministic $O(n)$-word data structure for maintaining discrete lower envelopes and full half-open integer winner cells over a fixed sorted integer grid under structured piecewise-affine updates, with zero cross-call amortization or stored potential. Under the exact constant-word RAM premise, combining reversible residual-linked bridge trees ($O(n)$ build, materialization, and rebuild, $O(1)$ global affine, and $O(\log(2n))$ full-cell queries) with projected-boundary radius-cached unit suffix decomposition for small local secant amplitudes, $O(1 + h_L + h_R)$ separator-based dual-tree bridge reconstruction for large jumps, and per-slab local amplitude budgeting yields a unified single-call worst-case update bound of $O(k + \log(2n))$ for $r = 0$ and $O\bigl(k + \log(2n) + \min\{n, r H [1 + \min(\delta, H)]\}\bigr)$ ($H = \log_2(2n/r)$) for $r \ge 1$, and powers deterministic $O\bigl((n+q)\log^2(2n)\bigr)$-time, $O(n+q)$-peak-space offline chain survival scheduling. For unit hinges and signed demand kernels, our reductions and the SUM bounds of P\v{a}tra\c{s}cu and Demaine~\cite[Theorem~2.1]{patrascu2006logarithmic} give $\Omega(\log n)$ update cost for $O(\log n)$ full numerical queries and $n^{\Omega(1)}$ query cost for constant-time updates. These cell-probe bounds hold for deterministic and zero-error Las Vegas online structures with $w=\Theta(\log n)$ even on strictly convex trajectories. The Word-RAM constructions of Theorem~\ref{thm:separations} support $O(1+\log n/\log\log\max(4,n))$ worst-case updates for their respective restricted problems. Closing the remaining gap between $O(\log n)$ and $O(\log^2 n)$ for arbitrary-amplitude single-breakpoint updates (Open Problem~\ref{op:single-log}) stands out as an intriguing challenge in dynamic discrete geometry.

\appendix
\section{Deferred Technical Proofs and Witnesses}\label{app:proofs}

\subsection{Complete Endpoint Analysis of Radius-\texorpdfstring{$4/8$}{4/8} Boundary Caching}\label{app:radius-detail}

We complete the endpoint verification for Lemma~\ref{lem:proj-boundaries}(3). At the anchor leaf base case $I_v = \{e\}$ ($L = R = \emptyset$), $e$ wins on all integer slopes $(-\infty, +\infty)$, so $p' = -\infty, u' = +\infty$ have no finite endpoints and the local boundary table is empty ($0$ entries, $O(1)$ time). Now let an internal node $I_v = L \sqcup E \sqcup R$ undergo an elementary update $w$ adding $0$ on $L$, $\beta$ at $e$, and $\alpha(x - x_e) + \gamma$ on $R$ ($\gamma \in \mathbb{Z}$ independent of $\beta$), whose adjacent secants lie in $[-\eta, +\eta]$ ($\eta \in \{1, 2\}$) and whose intra-group affine slope shifts are $(t_L, t_E, t_R) = (0, 0, \alpha)$ with $\alpha \in \{-1, 0, +1\}$. Let $(p_{\mathrm{old}}, u_{\mathrm{old}})$ and $(p', u')$ be the pre- and post-update projected boundaries of Lemma~\ref{lem:proj-boundaries}(1), so finite endpoints move by at most $\eta \le 2$.

Consider any group $G \in \{L, E, R\}$ (note $E$ is a singleton, so if $s \in [p', u')$ is non-empty, its winner identity is $e$ and its exact global cell is literally $[p', u')$, available immediately). For $G \in \{L, R\}$, let $A_G = I_G^{\mathrm{old}} + t_G$ be $G$'s old global interval shifted by $t_G$, and $B_G = I_G^{\mathrm{new}}$ be $G$'s new global interval:
\begin{itemize}[leftmargin=1.8em]
  \item For $G = L$: $t_L = 0$, $A_L = (-\infty, p_{\mathrm{old}})$, $B_L = (-\infty, p')$, with $|p' - p_{\mathrm{old}}| \le \eta \le 2$ when finite.
  \item For $G = R$: $t_R = \alpha$, $A_R = [u_{\mathrm{old}} + \alpha, +\infty)$, $B_R = [u', +\infty)$, with $|u' - (u_{\mathrm{old}} + \alpha)| \le \eta + |\alpha| \le 3$ when finite.
\end{itemize}
Suppose $s \in B_G$ lies at distance $> 4$ from every finite endpoint of $\{p', u'\}$ (so $s \le p' - 5$ if $G = L$, or $s \ge u' + 5$ if $G = R$). Then $s \in A_G$ as well, so $s - t_G \in I_G^{\mathrm{old}}$. Because $w|_G$ is purely affine of slope $t_G$, the intra-group winning cell $J = [\ell_J, h_J)$ (after shifting by $t_G$) of vertex $i^* = W_{I_v}^{\mathrm{new}}(s) = W_{I_v}^{\mathrm{old}}(s - t_G)$ is unchanged; its translated old global cell is $J \cap A_G$ while its true new global cell is $J \cap B_G$.
\begin{enumerate}[leftmargin=1.8em]
  \item \emph{Case $G = L$:} Left endpoints of $J \cap A_L$ and $J \cap B_L$ are both $\ell_J$. Their right endpoints $\min(h_J, p_{\mathrm{old}})$ and $\min(h_J, p')$ can differ only when $h_J > \min(p_{\mathrm{old}}, p')$. If $p' < p_{\mathrm{old}}$ and $h_J > p'$, then $p' - 1 \in J \cap B_L$ (since $s \le p' - 5 < p' - 1 < h_J$), which lies at distance $1 \le 4$ from $p'$. If $p_{\mathrm{old}} < p'$ and $p_{\mathrm{old}} < h_J \le p'$, then $p_{\mathrm{old}} \ge p' - 2$ forces $h_J \in \{p' - 1, p'\}$, so $\ell_J\le s\le p'-5\le h_J-1<h_J\le p'$. Thus $h_J-1\in\{p'-2,p'-1\}\cap J\cap B_L$ lies within distance $2$ of $p'$; and if $h_J > p'$, again $p' - 1 \in J \cap B_L$. Thus whenever $J \cap A_L \neq J \cap B_L$, vertex $i^*$ wins at some integer in $[p' - 2, p' - 1] \subseteq [p' - 4, p' + 4]$ and is found in the radius-$4$ boundary table!
  \item \emph{Case $G = R$:} Right endpoints are both $h_J$. Left endpoints $\max(\ell_J, u_{\mathrm{old}} + \alpha)$ and $\max(\ell_J, u')$ differ only if $\ell_J < \max(u_{\mathrm{old}} + \alpha, u') \le u' + 3$, meaning $\max(\ell_J, u') \in [u', u' + 2] \subseteq [u' - 4, u' + 4]$. Since $s \ge u' + 5$ also belongs to $J \cap B_R$, $J \cap B_R$ contains $\max(\ell_J, u') \in [u', u' + 2]$, so $i^*$ appears in the radius-$4$ table around $u'$! (Note that when $p' = u'$, the single radius-$4$ table around $p' = u'$ covers both $L$ and $R$ simultaneously.)
\end{enumerate}

At parent $v$ with old bridge $B_0$, active child $c_{\mathrm{act}}$, passive sibling $c_{\mathrm{pas}}$ (shifted uniformly by slope $t \in \{0, \alpha\}$), and new bridge $b_v^{\mathrm{new}} \in [B_0 - \eta, B_0 + \eta] \subseteq [B_0 - 2, B_0 + 2]$, each finite center $q_v' \in \{p_v', u_v'\}$ equals either an inherited finite boundary of $c_{\mathrm{act}}$ ($p_{\mathrm{act}}'$ or $u_{\mathrm{act}}'$) or $b_v^{\mathrm{new}}$ itself, and re-splicing $v$'s chain additionally queries $b_v^{\mathrm{new}} - 1$ on $2v$ and $b_v^{\mathrm{new}}$ on $2v+1$. For any probe slope $s$ within radius~$4$ of an inherited active-child boundary $q_{\mathrm{act}}'$ that remains on $c_{\mathrm{act}}$'s side of $b_v^{\mathrm{new}}$, $c_{\mathrm{act}}$'s own radius-$4$ table returns the exact child winner and cell directly; if $s$ crosses onto $c_{\mathrm{pas}}$'s side of $b_v^{\mathrm{new}}$, then $b_v^{\mathrm{new}}$ lies between $q_{\mathrm{act}}'$ and $s$, forcing $|s - b_v^{\mathrm{new}}| \le |s - q_{\mathrm{act}}'| \le 4$. In every case that queries $c_{\mathrm{pas}}$ (or any slope with $|s - b_v^{\mathrm{new}}| \le 4$, including the splice probes $b_v^{\mathrm{new}} - 1$ and $b_v^{\mathrm{new}}$), the pre-round passive slope $s - t$ satisfies $|(s - t) - B_0| \le |s - b_v^{\mathrm{new}}| + |b_v^{\mathrm{new}} - B_0| + |t| \le 4 + 2 + 1 = 7 \le 8$, which is strictly covered by the post-split, pre-round cache on $[B_0 - 8, B_0 + 8]$.

\subsection{Dual-Model First-Principles Arithmetic Bounds, State Accounting, and Join-Ready Safety}\label{app:arith}

We establish first-principles intermediate slope, ordinate, lazy-tag, cursor-frame, and operand bit-length bounds for \texttt{ShenBaoC4} across all operations of Section~\ref{subsec:arith-model}. In \textbf{Model~A}, the scale-parameterized strict exact-arithmetic domain used in the constant-word analysis (Section~\ref{subsec:arith-model}, items~\ref{item:model-i}--\ref{item:model-ii}), complete-stage and Join-Ready states satisfy $|s_{ij}| < 3H$ and $|y_i| < 7H^2$. Proposition~\ref{prop:a2-tightness-7} gives a $512$-point single-update family showing that $7$ is the sharp scale-independent ordinate coefficient. In \textbf{Model~B}, the fixed closed mathematical domain \textup{(C1)--(C4)} at $H_* = 2^{56}$, complete-stage and Join-Ready states satisfy $|s_{ij}| \le 3H_*$ and $|y_i| \le 10H_*^2$. The $512$-point single-update construction in Proposition~\ref{prop:a2-closed-counterexample} attains the slope boundary and exhibits an ordinate with magnitude greater than $7H_*^2$. During \texttt{split}, a child can already carry the transferred affine contribution while its parent still stores a copy. At such an intermediate physical state, an unguarded raw path-sum decoder counts the in-flight tag twice. The transfer-aware observation model accounts for the tag once across the transfer and distinguishes physical storage, logical decoded state, and admissible observation points. All stage vectors, anchor indices, and transfer-ownership indicators introduced below are proof constructs that require no change to the \texttt{ShenBaoC4} runtime algorithm or memory layout.

\subsubsection{Mathematical Model and Notation}\label{subsubsec:a2-model}

Throughout Appendix~\ref{app:arith}, let $B_{\mathrm{state}} \in \mathbb{Z}_{\ge 0}$ be a non-negative integer bit-scale parameter, and define the coordinate and ordinate scales
\begin{equation}\label{eq:a2-scale}
  H \;:=\; 2^{B_{\mathrm{state}}} \;\in\; \mathbb{Z}_{\ge 1}, \qquad
  P \;:=\; H^2 \;=\; 2^{2 B_{\mathrm{state}}} \;\in\; \mathbb{Z}_{\ge 1}.
\end{equation}
Let $X = (x_0 < x_1 < \dots < x_{n-1}) \in \mathbb{Z}^n$ ($n \ge 1$) be a fixed, strictly increasing integer grid, and let $g_p := x_{p+1} - x_p \ge 1$ ($0 \le p < n - 1$) denote its adjacent horizontal spacings. For any vector $Z = (Z_0, \dots, Z_{n-1}) \in \mathbb{Z}^n$ (or any vector defined on a contiguous index sub-interval $[\ell, h] \subseteq [0, n-1]$), define the real pairwise secant and adjacent secant
\begin{equation}\label{eq:a2-secant}
  s_{ij}(Z) := \frac{Z_j - Z_i}{x_j - x_i} \in \mathbb{Q} \;\; (\ell \le i < j \le h), \qquad
  s_p(Z) := s_{p, p+1}(Z) = \frac{Z_{p+1} - Z_p}{g_p} \;\; (\ell \le p < h).
\end{equation}
Whenever an index interval contains fewer than two samples ($n = 1$ or $\ell = h$), the set of pairs $i < j$ is empty and all pairwise or adjacent secant assertions on that interval hold vacuously; on a singleton grid $n = 1$, $\delta_X(f) = 0$ and updates set the single ordinate directly to its target value.

\paragraph{Symbol Disambiguation.}
To prevent cross-section notation collisions, we distinguish two structural symbols from $H = 2^{B_{\mathrm{state}}}$ and three slope-type quantities from one another:
\begin{enumerate}[leftmargin=1.8em]
  \item \emph{Arithmetic scale $H$ vs.\ structural heights:} In Section~\ref{sec:multi} (Theorem~\ref{thm:c4-main}), the letter $H$ locally denotes the structural logarithmic ratio $\log_2(2n/r)$ ($r \ge 1$). Throughout Appendix~\ref{app:arith}, $H$ denotes exclusively the arithmetic scale $2^{B_{\mathrm{state}}}$ of~\eqref{eq:a2-scale} (specialized to $H_* := 2^{56}$ in Model~B), while we write $L := \log_2(2n/r)$ whenever referring to Section~\ref{sec:multi}'s structural ratio and $h_v := 1 + \lceil \log_2 m_v \rceil$ for the segment-tree height of a slab of $m_v$ samples.
  \item \emph{Query slopes, real secants, and rounded integer bridges:} External integer slopes passed to \texttt{Query} are written $s_{\mathrm{query}} \in \mathbb{Z}$; true pairwise slopes between grid samples are rational numbers $s_{ij}(Z) \in \mathbb{Q}$. At a stable observation of a joined node $u$ with junction winners $l^* \in L(u)$ and $r^* \in R(u)$, its effective bridge in the decoded frame is $b_u = \sigma(l^*,r^*) = \lceil s_{l^* r^*}(y) \rceil$ (Lemma~\ref{lem:bridge-formula}). The stored field is $\mathrm{bridge}_u = b_u - T_{\mathrm{parent}(u)}$, where the strict-ancestor tilt is zero at the root. In the common exposed frame, \texttt{joinExact} uses the effective bridges for its probes $k_a = b_{u_A}$ and $k_b = b_{u_B} - 1$. Because ceiling rounding and the $-1$ offset act asymmetrically at endpoints, these three quantities obey distinct endpoint inequalities.
\end{enumerate}

\begin{definition}[Dual Arithmetic Domains: Model~A and Model~B]\label{def:a2-dual-models}
Consider a successful \texttt{init} on a non-empty sorted grid $X \in \mathbb{Z}^n$ followed by $U \ge 0$ successful serial public \texttt{ShenBaoC4} calls on that grid from \texttt{rebuild}, \texttt{query}, \texttt{materialize}, \texttt{affine}, \texttt{addPiecewise}, \texttt{addSpline}, \texttt{addPivot}, \texttt{step}, \texttt{pulse}, \texttt{intervalAffine}, and \texttt{active}, executed in exact integer arithmetic under the algorithm of Sections~\ref{sec:base}--\ref{sec:multi}. A \emph{quiescent endpoint vector} is the logical array at an initialized public entry or return, or the target array supplied to \texttt{init} or \texttt{rebuild}. The target must satisfy the endpoint premises and becomes the decoded vector at the installation commit defined in Section~\ref{subsubsec:a2-physical}. We define two separate exact-integer domains (noting that grid-size, raw declaration, and external query bounds are distinct premises from the quiescent endpoint conditions that govern complete stages, and distinct from concrete finite-width C++17 machine guards):
\begin{enumerate}[leftmargin=1.8em]
  \item \textbf{Model~A (General Strict Model):} Let $B_{\mathrm{state}} \in \mathbb{Z}_{\ge 0}$, $H = 2^{B_{\mathrm{state}}}$, and $P = H^2$. The grid satisfies $X \subset (-H, H) \cap \mathbb{Z}$ (packing distinct integers implies $1 \le n \le 2H - 1$, with no fixed machine cap on $n$; at $B_{\mathrm{state}} = 0$, $H = P = 1$ forces $n = 1$, $X = (0)$, and every quiescent $Y = (0)$). Every quiescent array $Y$ in the operation sequence satisfies
  \begin{equation}\label{eq:a2-model-a-quiescent}
    |Y_i| \;<\; P \;=\; H^2 \quad (0 \le i < n), \qquad
    |s_p(Y)| \;=\; \left|\frac{Y_{p+1} - Y_p}{x_{p+1} - x_p}\right| \;<\; H \quad (0 \le p < n - 1),
  \end{equation}
  and external query slopes satisfy $|s_{\mathrm{query}}| < H$. (When deriving raw input-stream and scalar operand word widths for Model~II in Section~\ref{subsubsec:a2-consequences}, explicit declarations additionally satisfy $|\xi_m|, |a_m|, |a| < H$, $|d_m|, |z_m|, |d_0| < P$, and direct \texttt{affine}$(t, b)$ parameters satisfy $|t| < 2H, |b| < 10P$.)
  \item \textbf{Model~B (Fixed Closed Domain \textup{(C1)--(C4)}):} Fix $H_* := 2^{56}$ and $P_* := H_*^2 = 2^{112}$. The grid size and coordinates satisfy $1 \le n \le 2^{31} - 1$ and $|x_i| \le H_*$ (\textup{(C1)}, whence $1 \le x_j - x_i \le 2 H_* = 2^{57}$ for $i < j$); every quiescent array $Y$ satisfies
  \begin{equation}\label{eq:a2-model-b-quiescent}
    |Y_i| \le 4 P_* = 2^{114} \;\; (0 \le i < n), \qquad
    |s_p(Y)| = \left|\frac{Y_{p+1} - Y_p}{x_{p+1} - x_p}\right| \le H_* = 2^{56} \;\; (0 \le p < n - 1)
  \end{equation}
  (\textup{(C2)}); external query slopes satisfy $|s_{\mathrm{query}}| \le 2 H_* = 2^{57}$ (\textup{(C3)}); and input declarations satisfy $|\xi_m|, |a_m|, |a| \le H_*$, $|d_m|, |z_m|, |d_0| \le 4 P_*$, and direct \texttt{affine}$(t, b)$ parameters $|t| \le 2 H_*, |b| \le 10 P_*$ (\textup{(C4)}).
\end{enumerate}
In both models, an individual public update with pre-update quiescent vector $Y^-$ and post-update quiescent vector $Y^+$ is required to satisfy~\eqref{eq:a2-model-a-quiescent} (resp.~\eqref{eq:a2-model-b-quiescent}) at its endpoints $Y^-$ and $Y^+$; intermediate stage vectors are bounded below solely from the endpoint hypotheses and the \texttt{ShenBaoC4} schedule.
\end{definition}

\subsubsection{Scheduling and Stage Definitions}\label{subsubsec:a2-stages}

A public update transforms quiescent $Y^-$ into quiescent $Y^+=Y^-+f$ on $X$. Read-only calls leave $Y^+=Y^-$. Public \texttt{rebuild} replaces $Y^-$ with an independently supplied target $Y^+$. Initialization starts with only the supplied target $Y^+$. Both construction calls build their chains from the committed target as specified in Section~\ref{subsubsec:a2-physical}.

\paragraph{Segment-Tree Halving, Breakpoint Projection, and Slab Clipping.}
The static segment tree $\mathcal{T}$ partitions $[0, n-1]$ recursively by $m = \lfloor (lo + hi)/2 \rfloor$ into $[lo, m]$ ($2u$) and $[m+1, hi]$ ($2u+1$) whenever $lo < hi$; every child interval is non-empty and strictly shorter than its parent regardless of whether $n$ is a power of two. In \texttt{addPiecewise} (and all wrappers reducing to it, including \texttt{addSpline}, \texttt{addPivot}, \texttt{step}, \texttt{pulse}, and \texttt{intervalAffine}), sorted breakpoints $\xi_1 < \dots < \xi_k$ project onto $X$ via Definition~\ref{def:update-params}(1): declarations with $\xi_m \le x_0$ overwrite start index~$0$, multiple declarations landing in the same grid gap overwrite that gap's start index, and an override at $\xi_m = x_{n-1}$ creates singleton run $\{n-1\}$ while discarding the out-of-range continuation start~$n$. This yields $1 + r$ global runs with starts $0 = \hat{\jmath}_0 < \hat{\jmath}_1 < \dots < \hat{\jmath}_r < n$ ($0 \le r \le \min(2k, n-1)$).

If $r = 0$, $\delta_X(f) = 0$, or $2r \ge n$ (or in global \texttt{affine} and single-spine \texttt{active}), execution operates on the full domain $[0, n-1]$. Otherwise ($1 \le r < n/2$ and $\delta_X(f) \ge 1$), \texttt{partition} splits tree depths $0, \dots, d-1$ where $d := \lfloor \log_2(r + 1) \rfloor \ge 1$, exposing disjoint bottom slabs $v_0$ covering $I_{v_0} = [\ell, h]$ ($0 \le \ell \le h < n$, $m_{v_0} = h - \ell + 1$). Restricting the global runs to a non-singleton slab $[\ell, h]$ ($\ell < h$) consumes the last global run starting at $\le \ell$ as the slab's initial run at $j_0 := \ell$ and retains solely the $t := t_{v_0} \ge 0$ internal slab cuts $\ell = j_0 < j_1 < \dots < j_t \le h$.

\paragraph{Slab Band Rounding and Single-Sample Normalization.}
Let $f_i := Y^+_i - Y^-_i$ ($0 \le i < n$) denote the sampled update increment. On any non-singleton interval $[\ell, h]$ ($\ell < h$) with $t \ge 1$ internal cuts---either a \texttt{ShenBaoC4} slab or the full grid $[0, n-1]$ ($n \ge 2$) in standalone \texttt{ShenBaoC2::addPivot}---\texttt{range} (resp.\ \texttt{observe}) scans the clipped runs $[j_r, e_r]$ ($0 \le r \le t$, $e_r := j_{r+1} - 1$ for $r < t$ and $e_t := h$): each multi-point run ($e_r > j_r$) inserts its exact integer slope $s_{j_r}(f) \in \mathbb{Z}$, and each internal seam $(j_r - 1, j_r)$ ($1 \le r \le t$) inserts $\lfloor s_{j_r - 1}(f) \rfloor$ and $\lceil s_{j_r - 1}(f) \rceil$. By Lemma~\ref{lem:adj-secant}, this produces the exact band
\begin{equation}\label{eq:a2-band}
  c \;:=\; \left\lfloor \min_{\ell \le p < h} s_p(f) \right\rfloor \;\in\; \mathbb{Z}, \qquad
  u \;:=\; \left\lceil \max_{\ell \le p < h} s_p(f) \right\rceil \;\in\; \mathbb{Z}, \qquad
  \delta_{v_0} \;:=\; u - c \;\ge\; 0.
\end{equation}
If $t = 0$ or $\delta_{v_0} = 0$, $f|_{[\ell, h]}$ coincides with a single integer-slope affine line applied in one step; in \texttt{ShenBaoC4::slab}, if the local work proxy $E_{v_0} := \sum_{k=1}^t h_{v_0}\bigl(1 + \min(h_{v_0}, M_k)\bigr) \ge m_{v_0}$, the slab materializes $Y^+|_{[\ell, h]}$ directly and rebuilds. Otherwise ($\ell < h, t \ge 1, \delta_{v_0} \ge 1$, with $E_{v_0} < m_{v_0}$ in \texttt{ShenBaoC4} or unconditionally in standalone \texttt{ShenBaoC2::addPivot}), normalization leaves every multi-point clipped run ($e_r > j_r$) unchanged (its original integer slope already lies in $[c, u]$ and matches $f_i$ on $j_r \le i \le e_r$) and replaces each single-sample clipped run ($e_r = j_r$, singleton index $a = j_r$) by
\begin{equation}\label{eq:a2-norm-line}
  L_r(x) \;:=\; f_a + c\,(x - x_a) \;=\; c\, x + (f_a - c\, x_a).
\end{equation}
Notice that shoulder rounding in~\eqref{eq:a2-band} is never compounded onto multi-point slopes, and for every $0 \le r \le t$ the normalized integer affine line $L_r(x) = a_r x + d_r$ satisfies both $a_r \in [c, u]$ and exact sample agreement $L_r(x_i) = f_i$ for all $j_r \le i \le e_r$ (even when an override lands at an extreme sample, when distinct declarations project to the same cut, or when a slab begins inside an ongoing run).

\begin{definition}[Complete Stage Vectors]\label{def:a2-stages-states}
During any public operation transforming quiescent $Y^-$ into quiescent $Y^+ = Y^- + f$, a \emph{complete stage vector} $Z$ on its defining interval $[\ell, h] \subseteq [0, n-1]$ is one of the following four classes of integer vectors:
\begin{enumerate}[label=\textbf{(S\arabic*)}, start=0, leftmargin=2.5em]
  \item \emph{Quiescent endpoint vectors} $Y^-$ and $Y^+$ on $[0,n-1]$ and their restrictions to a slab. Global affine and zero-band updates use only these endpoint stages on the affected interval. So do a single \texttt{active} round and a \texttt{collectRuns} sweep, which can contain samples of both endpoints during the traversal. For public \texttt{rebuild}, only $Y^-$ and $Y^+$ occur in the trace, with the change at the installation commit. Initialization has only $Y^+$.
  \item \emph{First normalized piece vector} on a non-singleton active interval $[\ell, h]$ ($\ell < h, t \ge 1, \delta_{v_0} \ge 1$; either a \texttt{ShenBaoC4} slab passing $E_{v_0} < m_{v_0}$ or $[0, n-1]$ in standalone \texttt{ShenBaoC2::addPivot}):
  \[
    Z^{(0)}_i \;:=\; Y^-_i + L_0(x_i) \qquad (\ell \le i \le h).
  \]
  \item \emph{Completed $k$-th suffix-difference vector} ($1 \le k \le t$) on $[\ell, h]$ after applying $D_r := L_r - L_{r-1}$ on $[j_r, h]$ for $r = 1, \dots, k$:
  \begin{equation}\label{eq:a2-stage-sk}
    Z^{(k)}_i \;:=\; Y^-_i + L_0(x_i) + \sum_{r=1}^k \bigl(L_r(x_i) - L_{r-1}(x_i)\bigr)\,\mathbf{1}[i \ge j_r]
    \;=\; \begin{cases}
      Y^+_i, & \ell \le i < j_k, \\
      Y^-_i + L_k(x_i), & j_k \le i \le h,
    \end{cases}
  \end{equation}
  where for $i < j_k$ the telescoping sum stops at the unique index $r \in \{0, \dots, k-1\}$ with $j_r \le i \le e_r$ and evaluates to $Y^-_i + L_r(x_i) = Y^-_i + f_i = Y^+_i$ (in particular, $Z^{(t)} = Y^+|_{[\ell, h]}$).
  \item \emph{Intermediate $q$-th unit-round vector} ($1 \le q < M_k$) on $[\ell, h]$ while streaming $D_k(x) = (L_k - L_{k-1})(x) = A(x - x_{j_k}) + v$ across $[j_k, h]$ via \texttt{addTailInNode}: letting $A' := 0$ if $j_k = h$ (changing no sampled value on the singleton suffix $\{h\}$) and $A' := A = a_k - a_{k-1}$ if $j_k < h$, $g := x_{j_k} - x_{j_k - 1} \ge 1$, $M_k := \max(|A'|, \lceil |v|/g \rceil)$ (when $M_k = 0$, $D_k$ vanishes on $[j_k, h]$ and zero rounds execute, so $Z^{(k)} = Z^{(k-1)}$), cumulative slope increment $A_q := \mathrm{sgn}(A')\min(q, |A'|)$, and cumulative anchor shift $v_q := \mathrm{sgn}(v)\min(q g, |v|)$,
  \begin{equation}\label{eq:a2-stage-skq}
    Z^{(k, q)}_i \;:=\; \begin{cases}
      Y^+_i, & \ell \le i < j_k, \\
      Y^-_i + L_{k-1}(x_i) + A_q\,(x_i - x_{j_k}) + v_q, & j_k \le i \le h
    \end{cases}
  \end{equation}
  (with $Z^{(k, 0)} = Z^{(k-1)}$ and $Z^{(k, M_k)} = Z^{(k)}$).
\end{enumerate}
\end{definition}

\subsubsection{Execution Boundaries, Tag Ownership, and Decoding}\label{subsubsec:a2-physical}
We use a successful serial execution in exact arithmetic. Outside the bulk installation interval specified below, trace events are committed changes to ordinate slots or tag records and the stated control boundaries. An internal \texttt{apply} commits its affine pair together. A collection clears a node record as one event. The two assignments clearing a split parent's tag can be separate events with the same ownership masks held through both clears. The trace deals with these logical commits and their stated boundaries.

\paragraph{Public construction and its commit.}
At a public \texttt{rebuild} entry on the fixed grid $X$, the old joined representation decodes to $Y^-$ and the caller supplies $Y^+$. The initial \texttt{init} has no old ordinate vector. Validation precedes the bulk installation. The installation copies the target ordinates into \texttt{initial} (and installs the grid at \texttt{init}), then resets the node and link arrays. In $\mathcal T_{\mathrm{trace}}$ these storage writes constitute one logical event whose commit occurs after both resets and immediately before the initial call to \texttt{build}. All physical configurations inside this installation interval, including a new base array alongside old node tags, are excluded from both observation sets. At its commit, all tags and transfer indicators vanish and Equation~\eqref{eq:a2-decoded-y} yields $Y^+$. The entry represents $Y^-$ until this logical transition. The intermediate storage configurations are never used by a bridge comparison or query: validation reads the arguments before installation, and the first bridge reads in \texttt{build} follow its child builds. Once the target is installed, the leaf initializations and internal splices reconstruct the chains with zero tags and preserve $Y^+$ through return. Thus the successful call publishes the specified target, including when $Y^+=Y^-$. Internal update sweeps governed by the collection rules below use their per-leaf trace events.

\paragraph{Physical storage and proof records.}
At each trace point, \texttt{initial}$[i]$ is the physical base ordinate of leaf $i$. Internal node $w$ stores the affine pair $(\mathrm{tilt}_w,\mathrm{shift}_w)$, its relative bridge, its junction cursors and link backups. A leaf has zero tags, and \texttt{apply} adds the evaluated affine increment to its base. The two indicators below and the path selection rule for stack accumulators are mathematical bookkeeping. They require no new stored fields.

For each parent $w$ and child $c$, let $\chi_c=1$ from the commit of the transfer \texttt{apply} to $c$ until both parent clear assignments complete. Otherwise $\chi_c=0$. At the commit, the received contribution is owned within $I_c$ by the child tag, or by the leaf base when $c$ is a leaf. The parent copy remains the owner on a child interval whose transfer has not committed.

During an outermost destructive collection on an exposed interval $I_v$, let $\mathcal F_i(\tau)$ be the already-cleared internal nodes on the path from $v$ to leaf $i$ whose collection frames are still active. Take it empty when no active collection covers $i$. For each such $w$, the saved pair $(t_w^{\mathrm{old}},b_w^{\mathrm{old}})$ is the incremental tag cleared at $w$. Let $\nu_i$ indicate that the current collection covers $i$ and its leaf frame has yet to return. The effective stack pair is
\[
 (t_{\mathrm{stk},i},b_{\mathrm{stk},i})(\tau)
   = \nu_i(\tau)\sum_{w\in\mathcal F_i(\tau)}
        (t_w^{\mathrm{old}},b_w^{\mathrm{old}}).
\]
For a pending sibling the sum uses the deepest cleared common ancestor's prefix. A temporary copy leaves ownership in the node until the clear commits. The indicator $\rho_i$ records that the active leaf frame has already absorbed its old path into the base. The transitions for a fixed leaf are
\begin{center}
\small
\begin{tabular}{@{}p{.58\linewidth}cc@{}}
Event & Before $(\nu_i,\rho_i)$ & After $(\nu_i,\rho_i)$\\
\hline
Outermost collection enters with $i\in I_v$ & $(0,0)$ & $(1,0)$\\
Ancestor clear or frame entry while pending & $(1,0)$ & $(1,0)$\\
First materialized leaf write & $(1,0)$ & $(1,1)$\\
Optional suffix write and link clear & $(1,1)$ & $(1,1)$\\
Leaf return consumes its saved path & $(1,1)$ & $(0,0)$\\
Internal or outermost frame return for a retired descendant & $(0,0)$ & $(0,0)$
\end{tabular}
\end{center}
Other leaves keep their indicators at each local event. Outside the enclosing collection both indicators are zero. After retirement, $\nu_i$ stays zero until a new collection covering $i$ starts. In particular, $\rho_i=0$ allows both a pending and a retired leaf, so $\rho_i$ alone cannot select the live paths.

\paragraph{Transfer-aware decoder.}
Write $\mathcal A(u)$ for the internal ancestors on the path to $u$, including $u$ when internal. For $w\ne u$ in $\mathcal A(u)$ let $c(w,u)$ be the child of $w$ containing $u$. For $w=u$ use the convention $\chi_{c(w,u)}=0$. Path tags contributed by stored nodes and the logical ordinate are
\begin{equation}\label{eq:a2-decoded-y}
\begin{aligned}
 T_u(\tau)&=\sum_{w\in\mathcal A(u)}(1-\chi_{c(w,u)}(\tau))\mathrm{tilt}_w(\tau),\\
 B_u(\tau)&=\sum_{w\in\mathcal A(u)}(1-\chi_{c(w,u)}(\tau))\mathrm{shift}_w(\tau),\\
 y_i(\tau)&=\mathrm{initial}[i](\tau)+(1-\rho_i(\tau))
 \Big[(T_{u_{\mathrm{leaf}}(i)}(\tau)+t_{\mathrm{stk},i}(\tau))x_i\\
 &\hspace{12em}+B_{u_{\mathrm{leaf}}(i)}(\tau)+b_{\mathrm{stk},i}(\tau)\Big].
\end{aligned}
\end{equation}

\paragraph{Proof of ownership through the trace.}
For \texttt{split}$(w)$, restoring links leaves the ordinate unchanged. With $(\chi_{2w},\chi_{2w+1})=(0,0)$ the parent contributes on both child intervals. After the left \texttt{apply} commits, $(1,0)$ removes the parent copy on the left exactly as the child tag or leaf base receives it. The right half still receives the parent copy. The right commit gives $(1,1)$, so both children own their respective contributions. Holding those masks through both parent clears suppresses any remaining component. Resetting them after the clear adds zero. This preserves the ordinate at each boundary, including between the two child returns. Recursive mutation or splitting below $w$ starts after this completed transfer. Thus each new split preserves the decoded vector by the same argument, even when a different ancestor seam remains open. An ordinary \texttt{apply} instead commits the scheduled logical affine increment.

In collection the frame for $w$ receives its parent's prefix by value, computes the extended prefix and clears $w$ before descending. For any pending descendant, moving $w$'s tag from the stored sum to the effective stack sum at that clear preserves the sum exactly. On arrival at leaf $i$ every old tag on its collected path has been cleared. All strict ancestors of the collection root already have zero tags. In \texttt{collectRuns} the leaf write replaces the base by the decoded old value plus its run increment and sets $\rho_i=1$. In \texttt{collectTail} the first write folds the path into the old value and sets $\rho_i=1$. The optional second write, for indices on the suffix, adds the suffix increment directly to that value. Thus the decoded value is the old-stage sample until the update increment commits and the target-stage sample afterwards. Link clearing affects neither value.

Immediately before leaf return, $\rho_i=1$ suppresses the saved path, and all stored tags on the leaf's path are zero. The return resets $(\nu_i,\rho_i)$ to $(0,0)$ together, so the effective stack pair vanishes and the base still equals the decoded value. On internal frame return, every descendant leaf has retired, and other leaves do not have the returning node on their paths. Thus no live path loses a contribution. For a singleton collection the sum has no internal term at the collection root. Each uneven subtree follows the same induction on its nonempty child intervals. The outer return has only retired leaves, with no old contributions or indicators carried into a later collection. Every base in the collected interval now stores the target and its collected tags are zero. At \texttt{build} entry this establishes the target ordinates. A bridge is read only after the two child builds establish their chains, and reconstruction leaves the ordinates unchanged.

\paragraph{Stable observations and state classes.}
Let $\mathcal T_{\mathrm{trace}}$ be the trace just defined. Let $\mathcal T_{\mathrm{obs}}\subseteq\mathcal T_{\mathrm{trace}}$ consist of ordinary \texttt{apply} returns outside an enclosing transfer, completed \texttt{split} returns, outermost collection returns, the pre-build commit of public construction, scheduled merge entries after the children are ready, merge completions, and public boundaries with an initialized representation. These events all have canonical path ownership with zero effective stack terms and zero indicators. The pre-build commit is stable for ordinate decoding. Join-Ready status additionally requires the child chains. Equation~\eqref{eq:a2-decoded-y} then reduces to the ordinary path sum. A child \texttt{apply} return within \texttt{split} and an inner collection return remain in the larger trace. Their decoded ordinate is available by the transfer-aware formula. Bridge code only needs synchronized children after transfer or collection has completed. The larger trace is used for pointwise arithmetic bounds and does not introduce additional bridge queries.

\begin{enumerate}[label=\textbf{(O\arabic*)}, leftmargin=2.5em]
  \item \emph{Quiescent state.} At an initialized public entry or return the joined tree represents a single endpoint array. The construction commit supplies the target ordinates before their chains are built.
  \item \emph{Complete-stage subsystem.} A represented interval agrees with a restriction of one complete stage. Same-stage secants are available for pairs in that interval.
  \item \emph{Open mixed-stage state.} An unjoined interval can have several pieces of the old and new stages. Its saved bridge and junctions belong to the last joined frame. A seam joining distinct stages receives only the pointwise-derived secant estimate.
  \item \emph{Join-Ready state.} A stable merge entry with zero strict-ancestor tags and two valid child chains on restrictions of the same complete stage across the merge interval. This is the post-child bridge loop of \texttt{build}, the post-round \texttt{join} of \texttt{changeUnit}, or the \texttt{joinExact} entry of \texttt{exactTail} or \texttt{partition}. Entry into \texttt{build} before the children are built supplies the target ordinates but does not yet supply the child chains.
  \item \emph{Transfer or collection in progress.} At a nonstable accounting boundary use Equation~\eqref{eq:a2-decoded-y}. Split transfer preserves each ordinate. Collection can mix old and target samples as its writes proceed. The resulting pointwise bounds use membership in one of those stages for each sample.
\end{enumerate}

The distinction between the two traces is necessary even in exact arithmetic. With a nonzero tag, summing the unmasked path after the first child \texttt{apply} counts the same increment in both the child and the parent on the left. A collection has the analogous hazard after a leaf absorbs an old stack contribution. The ownership rules account for both operations before any fresh bridge is read.

\subsubsection{Same-Stage Slope Bound}\label{subsubsec:a2-slope}

\begin{lemma}[Same-Stage Real Secant Bound]\label{lem:a2-same-stage-slope}
Let $Z$ be any complete stage vector of Definition~\ref{def:a2-stages-states} on its defining interval $[\ell, h] \subseteq [0, n-1]$. For every pair of distinct indices $\ell \le i < j \le h$:
\begin{enumerate}[leftmargin=1.8em]
  \item under \textbf{Model~A} (Definition~\ref{def:a2-dual-models}(1)), $|s_{ij}(Z)| < 3H$;
  \item under \textbf{Model~B} (Definition~\ref{def:a2-dual-models}(2)), $|s_{ij}(Z)| \le 3H_*$.
\end{enumerate}
\emph{(Scope restriction: Lemma~\ref{lem:a2-same-stage-slope} applies strictly to samples belonging to the \emph{same} complete stage vector $Z$; it does not apply across open mixed-stage seams between an updated child and an un-updated sibling.)}
\end{lemma}
\begin{proof}
If $\ell = h$, there are no pairs $i < j$ and both claims hold vacuously. Assume $\ell < h$. By Lemma~\ref{lem:adj-secant}, for any $\ell \le i < j \le h$,
\[
  s_{ij}(Z) \;=\; \frac{Z_j - Z_i}{x_j - x_i} \;=\; \sum_{p=i}^{j-1} \frac{g_p}{x_j - x_i}\, s_p(Z),
\]
where the weights $g_p / (x_j - x_i) > 0$ sum to~$1$. Because a convex combination with strictly positive weights preserves both strict inequalities ($|s_p(Z)| < 3H \implies |s_{ij}(Z)| < 3H$) and non-strict inequalities ($|s_p(Z)| \le 3H_* \implies |s_{ij}(Z)| \le 3H_*$), it suffices to bound every adjacent secant $s_p(Z)$ ($\ell \le p < h$).

For quiescent stages \textbf{(S0)} ($Z = Y^-$ or $Z = Y^+$), Definition~\ref{def:a2-dual-models} directly gives $|s_p(Y^\pm)| < H \le 3H$ in Model~A and $|s_p(Y^\pm)| \le H_* \le 3H_*$ in Model~B. Now consider an active interval $[\ell, h]$ with increment $f = Y^+ - Y^-$. By linearity of $s_p(\cdot)$ and the triangle inequality,
\[
  s_p(f) = s_p(Y^+) - s_p(Y^-) \in (-2H,\ 2H) \;\; (\text{Model~A}), \qquad
  s_p(f) \in [-2H_*,\ 2H_*] \;\; (\text{Model~B}).
\]
Because $2H \in \mathbb{Z}$ (and $2H_* \in \mathbb{Z}$), any rational $q > -2H$ satisfies $\lfloor q \rfloor \ge -2H$ and any rational $q < 2H$ satisfies $\lceil q \rceil \le 2H$. Hence the band~\eqref{eq:a2-band} satisfies
\begin{equation}\label{eq:a2-band-bound}
  -2H \;\le\; c \;\le\; u \;\le\; 2H \quad (\text{Model~A}), \qquad
  -2H_* \;\le\; c \;\le\; u \;\le\; 2H_* \quad (\text{Model~B}),
\end{equation}
and every normalized piece slope $a_r$ ($0 \le r \le t$) lies in $[c, u] \subseteq [-2H, 2H]$ (resp.\ $[-2H_*, 2H_*]$). \emph{(Note that endpoint equality $|c| = |u| = 2H$ and $\delta_{v_0} = 4H$ is attainable in the band-rounding algebra even in strict Model~A: e.g., at $H = 8$ on $X = (-3, 0, 3)$ with $Y^- = (23, 0, 23)$ and $Y^+ = (-23, 0, -23)$, $|Y^\pm_i| \le 23 < 64 = P$ and $|s_p(Y^\pm)| = 23/3 < 8 = H$, while $s_0(f) = +46/3 = +(16 - 2/3)$ and $s_1(f) = -46/3 = -(16 - 2/3)$ round outward to $c = \lfloor -46/3 \rfloor = -16 = -2H$ and $u = \lceil 46/3 \rceil = 16 = 2H$. Thus one cannot assume $|a_r| < 2H$; the strict inequality in Model~A comes instead from $|s_p(Y^-)| < H$.)} We verify \textbf{(S1)--(S3)}:
\begin{enumerate}[leftmargin=1.8em]
  \item \emph{Stage \textbf{(S1)} ($Z^{(0)} = Y^- + L_0$):} For every $\ell \le p < h$, $s_p(Z^{(0)}) = s_p(Y^-) + a_0$. In Model~A, $|s_p(Y^-)| < H$ and $|a_0| \le 2H$ yield $|s_p(Z^{(0)})| < H + 2H = 3H$; in Model~B, $|s_p(Y^-)| \le H_*$ and $|a_0| \le 2H_*$ yield $|s_p(Z^{(0)})| \le 3H_*$.
  \item \emph{Stage \textbf{(S2)} (completed $k$-th suffix difference $Z^{(k)}$, $1 \le k \le t$):} By~\eqref{eq:a2-stage-sk}:
  \begin{itemize}[leftmargin=1.5em]
    \item If $\ell \le p < j_k - 1$, both $p$ and $p + 1$ lie in $[\ell, j_k - 1]$, so $s_p(Z^{(k)}) = s_p(Y^+)$, satisfying $< H < 3H$ (Model~A) and $\le H_* \le 3H_*$ (Model~B).
    \item If $j_k \le p < h$, both $p$ and $p + 1$ lie in $[j_k, h]$, so $s_p(Z^{(k)}) = s_p(Y^-) + a_k$, satisfying $< H + 2H = 3H$ (Model~A) and $\le H_* + 2H_* = 3H_*$ (Model~B).
    \item At the cut seam $p = j_k - 1$ (since $\ell < j_k \le h$, we have $\ell \le j_k - 1 < h$): $Z^{(k)}_{j_k - 1} = Y^+_{j_k - 1}$, while exact sample agreement $L_k(x_{j_k}) = f_{j_k}$ at the start of run~$k$ gives $Z^{(k)}_{j_k} = Y^-_{j_k} + f_{j_k} = Y^+_{j_k}$. Hence $s_{j_k - 1}(Z^{(k)}) = s_{j_k - 1}(Y^+)$, which already satisfies $< H < 3H$ (Model~A) and $\le H_* \le 3H_*$ (Model~B).
  \end{itemize}
  \item \emph{Stage \textbf{(S3)} ($q$-th unit round $Z^{(k, q)}$, $1 \le q < M_k$):} By~\eqref{eq:a2-stage-skq}:
  \begin{itemize}[leftmargin=1.5em]
    \item For $\ell \le p < j_k - 1$, $s_p(Z^{(k, q)}) = s_p(Y^+)$, bounded as above.
    \item For $j_k \le p < h$ (non-empty only when $j_k < h$, where $A' = A = a_k - a_{k-1}$): $s_p(Z^{(k, q)}) = s_p(Y^-) + a_{k-1} + A_q$. Because $A_q = \mathrm{sgn}(A)\min(q, |A|)$ lies monotonically between $0$ and $A$, the intermediate slope $a_{k-1} + A_q$ lies in the closed interval between $a_{k-1} \in [c, u]$ and $a_k = a_{k-1} + A \in [c, u]$, hence in $[c, u] \subseteq [-2H, 2H]$ (resp.\ $[-2H_*, 2H_*]$). Adding $s_p(Y^-)$ gives $|s_p(Z^{(k, q)})| < H + 2H = 3H$ in Model~A and $\le 3H_*$ in Model~B.
    \item At the active cut edge $p = j_k - 1$: $Z^{(k, q)}_{j_k - 1} = Y^+_{j_k - 1} = Y^-_{j_k - 1} + f_{j_k - 1}$. Because $j_k - 1 = e_{k-1}$ is the last sample of clipped run $k - 1$, exact sample agreement~\eqref{eq:a2-norm-line} guarantees $L_{k-1}(x_{j_k - 1}) = f_{j_k - 1}$ (whether run $k-1$ is multi-point or a singleton $\{j_k - 1\}$), whereas $Z^{(k, q)}_{j_k} = Y^-_{j_k} + L_{k-1}(x_{j_k}) + v_q$ with $L_{k-1}(x_{j_k}) - L_{k-1}(x_{j_k - 1}) = a_{k-1} g$ ($g = x_{j_k} - x_{j_k - 1}$). Subtracting and dividing by $g$ yields
    \begin{equation}\label{eq:a2-unit-cut-secant}
      s_{j_k - 1}\bigl(Z^{(k, q)}\bigr) \;=\; s_{j_k - 1}(Y^-) + a_{k-1} + \frac{v_q}{g}.
    \end{equation}
    At $v_q = 0$, the right-hand side of~\eqref{eq:a2-unit-cut-secant} equals $s_{j_k - 1}(Y^-) + a_{k-1}$, which lies strictly in $(-3H, 3H)$ in Model~A (and in $[-3H_*, 3H_*]$ in Model~B); at $v_q = v = L_k(x_{j_k}) - L_{k-1}(x_{j_k}) = f_{j_k} - L_{k-1}(x_{j_k})$, substituting $f_{j_k} - L_{k-1}(x_{j_k}) = (f_{j_k} - f_{j_k - 1}) - a_{k-1} g = s_{j_k - 1}(f)\, g - a_{k-1} g$ collapses~\eqref{eq:a2-unit-cut-secant} to $s_{j_k - 1}(Y^-) + s_{j_k - 1}(f) = s_{j_k - 1}(Y^+)$, which lies strictly in $(-H, H) \subset (-3H, 3H)$ in Model~A (and in $[-H_*, H_*] \subseteq [-3H_*, 3H_*]$ in Model~B). Because $v_q = \mathrm{sgn}(v)\min(q g, |v|)$ lies in the closed interval between $0$ and $v$ at every round $q$---even when $A'$ and $v$ have opposite signs or exhaust at different rounds---$s_{j_k - 1}(Z^{(k, q)})$ is a convex combination of two values in $(-3H, 3H)$ (resp.\ $[-3H_*, 3H_*]$), and therefore satisfies $|s_{j_k - 1}(Z^{(k, q)})| < 3H$ in Model~A and $\le 3H_*$ in Model~B.
  \end{itemize}
\end{enumerate}
This completes the proof for all stage vectors in both models.
\end{proof}

\subsubsection{General Strict-Model Vertical Bound}\label{subsubsec:a2-vertical-strict}

A single suffix difference $D_k(x_i) = A(x_i - x_{j_k}) + v$ ($i \ge j_k$) satisfies $|v|/g = |s_{j_k - 1}(f) - a_{k-1}| \le u - c \le 4H$ and $|A| \le u - c \le 4H$, so
\begin{equation}\label{eq:a2-single-diff-bound}
  |D_k(x_i)| \;\le\; |v| + |A|(x_i - x_{j_k}) \;\le\; (u - c)(x_i - x_{j_k - 1}) \;<\; 4H \cdot 2H \;=\; 8P \qquad (i \ge j_k)
\end{equation}
in Model~A (and $|D_k(x_i)| \le 8P_*$ in Model~B, with intermediate unit-round increments $|A_q(x_i - x_{j_k}) + v_q|$ obeying the same bound on $i \ge j_k$). Summing~\eqref{eq:a2-single-diff-bound} naively across $t$ cuts would yield an artificial $O(t P)$ dependence. Instead, telescoping~\eqref{eq:a2-stage-sk} ensures that every complete stage vector leaves at most one active extrapolated tail on $[\ell, h]$ anchored at an already-finalized sample $Z_a = Y^+_a$.

\begin{lemma}[Stage-Anchor Integration and Strict $7H^2$ Vertical Bound in Model~A]\label{lem:a2-stage-anchors}
Under \textbf{Model~A} (Definition~\ref{def:a2-dual-models}(1)):
\begin{enumerate}[leftmargin=1.8em]
  \item Every ordinate in every complete stage vector $Z$ on its defining interval $[\ell, h] \subseteq [0, n-1]$ satisfies
  \begin{equation}\label{eq:a2-7h2}
    |Z_i| \;<\; 7 H^2 \;=\; 7 P \qquad (\ell \le i \le h).
  \end{equation}
  \item Whenever an open mixed-stage state \textbf{(O3)} separates two adjacent grid samples $(i, i+1)$ belonging to complete stage vectors $Z_L$ (on $i$) and $Z_R$ (on $i+1$)---possibly from different stages---both samples individually satisfy $|y_i| < 7H^2$ and $|y_{i+1}| < 7H^2$, and the open cross-seam adjacent secant satisfies
  \begin{equation}\label{eq:a2-open-seam-a}
    |s_{i, i+1}| \;=\; \frac{|y_{i+1} - y_i|}{x_{i+1} - x_i} \;<\; \frac{14 H^2}{x_{i+1} - x_i}.
  \end{equation}
\end{enumerate}
\end{lemma}
\begin{proof}
For~(1), if $Z \in \{Y^-, Y^+\}$ (\textbf{(S0)}), then $|Z_i| < P < 7P$ by~\eqref{eq:a2-model-a-quiescent}. Otherwise $[\ell, h]$ is an active interval ($\ell < h$), and for any $\ell \le i \le h$:
\begin{itemize}[leftmargin=1.6em]
  \item If $Z \in \{Z^{(k)}, Z^{(k, q)}\}$ and $\ell \le i < j_k$, then $Z_i = Y^+_i$ by~\eqref{eq:a2-stage-sk}--\eqref{eq:a2-stage-skq}, so $|Z_i| < P < 7P$ immediately.
  \item Otherwise, we select a \emph{stage anchor} $a \in [\ell, i]$ inside the same defining interval $[\ell, h]$ satisfying $Z_a = Y^+_a$:
  \begin{enumerate}[label=(\roman*), leftmargin=1.8em]
    \item For $Z = Z^{(0)} = Y^- + L_0$ (\textbf{(S1)}): set $a := \ell$. Because clipped run~$0$ starts at $j_0 = \ell$, exact sample agreement~\eqref{eq:a2-norm-line} gives $L_0(x_\ell) = f_\ell$ (for both multi-point and normalized singleton initial runs), so $Z^{(0)}_\ell = Y^-_\ell + f_\ell = Y^+_\ell$.
    \item For $Z = Z^{(k)}$ ($1 \le k \le t$, \textbf{(S2)}) with $i \ge j_k$: set $a := j_k \in (\ell, i]$. Since $L_k(x_{j_k}) = f_{j_k}$,~\eqref{eq:a2-stage-sk} gives $Z^{(k)}_{j_k} = Y^-_{j_k} + f_{j_k} = Y^+_{j_k}$.
    \item For $Z = Z^{(k, q)}$ ($1 \le q < M_k$, \textbf{(S3)}) with $i \ge j_k$: sample $j_k$ is mid-transition and cannot serve as a quiescent-bounded anchor, so we set $a := j_k - 1$. Because $j_k > \ell$ is a true internal cut, $a = j_k - 1$ satisfies $\ell \le a \le i - 1 < h$ (lying inside $[\ell, h]$) and $Z^{(k, q)}_{j_k - 1} = Y^+_{j_k - 1}$ by~\eqref{eq:a2-stage-skq}.
  \end{enumerate}
\end{itemize}
In all three cases, $|Z_a| = |Y^+_a| < P$. If $i = a$, then $|Z_i| = |Z_a| < P < 7P$. If $i > a$, every adjacent edge $(p, p+1)$ for $a \le p < i$ lies inside $[\ell, h]$ and belongs to the single stage vector $Z$ (including the active cut-left edge $(j_k - 1, j_k)$ in case~(iii)), so $|s_p(Z)| < 3H$ by Lemma~\ref{lem:a2-same-stage-slope}(1). Furthermore, $x_a, x_i \in (-H, H) \cap \mathbb{Z}$ implies $0 < x_i - x_a \le (H - 1) - (-H + 1) = 2H - 2 < 2H$ (for $H = 1$, $n = 1$ prevents $i > a$). Integrating along $[\ell, h]$ from $a$ to $i$ yields
\begin{equation}\label{eq:a2-anchor-integral}
\begin{aligned}
  |Z_i| \;=\; \left|Z_a + \sum_{p=a}^{i-1} s_p(Z)\, g_p\right|
  &\;\le\; |Z_a| + \sum_{p=a}^{i-1} |s_p(Z)|\, g_p \\
  &\;<\; P + 3H\,(x_i - x_a) \;<\; P + 3H\,(2H) \;=\; 7P \;=\; 7H^2.
\end{aligned}
\end{equation}
(On discrete integer grids with $H \ge 2$, $|Z_a| \le P - 1$ and $|Z_i - Z_a| \le 3H(2H - 2) - 1$ yield the finite-$H$ integer bound $|Z_i| \le 7P - 6H - 2 < 7P$, while at $H = 1$ we have $Z_0 = 0 < 7$; also note that for a sample $i \in I_u$ inside a recursive child subtree $I_u \subset [\ell, h]$, its stage anchor $a \in [\ell, i]$ need not belong to $I_u$ while remaining inside $[\ell, h]$.) Part~(2) follows immediately from $|y_{i+1} - y_i| \le |y_{i+1}| + |y_i| < 14 H^2$.
\end{proof}

\subsubsection{Fixed Closed-Domain Vertical Bound}\label{subsubsec:a2-vertical-closed}

Under Model~B (\textup{(C1)--(C4)}), quiescent ordinates are allowed up to $\pm 4 P_*$ and quiescent adjacent secants and raw declared piece slopes up to $\pm H_*$, while post-normalization piece slopes~\eqref{eq:a2-band-bound} may reach $\pm 2 H_*$. We first prove that Model~A's strict inequalities $|s| < 3H_*$ and $|y| < 7P_*$ are \textbf{false} on Model~B, and then prove the verified closed-domain bounds $|s| \le 3H_*$ and $|y| \le 10 P_*$.

\begin{proposition}[Closed-Domain Counterexample Refuting Strict $< 3H_*$ and $< 7H_*^2$ under \textup{(C1)--(C4)}]\label{prop:a2-closed-counterexample}
Under \textbf{Model~B} ($H_* = 2^{56}$, $P_* = H_*^2 = 2^{112}$), there exists a legal $n = 512$ initialization and a single legal \texttt{addPiecewise} call satisfying all clauses of \textup{(C1)--(C4)} such that at the first Join-Ready \texttt{joinExact} rejoin of left slab root $v_L = [0, 255]$ (upon completing cut $j_1 = 2$), $v_L$ has a same-stage adjacent secant equal to $-3 H_*$ and a Join-Ready ordinate
\begin{equation}\label{eq:a2-closed-ce}
  y_{255} \;=\; -10 P_* + 784 H_*, \qquad |y_{255}| \;=\; 10 P_* - 784 H_* \;>\; 7 P_*
\end{equation}
(moreover, already at the earliest recursive \texttt{joinExact} merge $[0, 3]$ inside $v_L$, sample~$3$ has Join-Ready ordinate $y_3 = -10 P_* + 1540 H_*$ with $|y_3| > 7 P_*$).
\end{proposition}
\begin{proof}
Set $n = 512 \le 2^{31} - 1$, $a := H_* = 2^{56}$, $b := -P_* + 4 H_*$, and define grid $X$ by
\[
  x_0 = -H_* + 1, \quad x_1 = -H_* + 2, \quad x_2 = -H_* + 3, \qquad x_i = H_* - 513 + i \quad (3 \le i \le 511),
\]
so $x_3 - x_2 = 2 H_* - 513 > 0$ and $X \subset [-H_*, H_*] \cap \mathbb{Z}$, satisfying \textup{(C1)}. Define initial vector $Y^-$ by shifting the baseline of Proposition~\ref{prop:a2-tightness-7} (evaluated at $a = H_*$) vertically by $-3 P_*$:
\[
  Y^-_0 = Y^-_1 := -3 P_* - b = -2 P_* - 4 H_*, \qquad
  Y^-_i := -3 P_* - b + H_* - H_*(x_i - x_2) \quad (2 \le i \le 511).
\]
Its maximum is $Y^-_2 = -2 P_* - 3 H_*$ and its minimum is $Y^-_{511} = -2 P_* - 3 H_* - H_*(2 H_* - 5) = -4 P_* + 2 H_*$, so every $|Y^-_i| \le 4 P_*$ and adjacent secants are $(0, H_*, -H_*, \dots, -H_*) \in [-H_*, H_*]$, satisfying \textup{(C2)}. Issue one \texttt{addPiecewise} call with initial line $H_* x + b$ and sorted breakpoints $\xi_1 = x_2, \xi_2 = x_3$ both declaring right line $H_* x + b - 3 H_*$ and no point overrides: $|\xi_m| \le H_*$, declared slopes equal $H_* \le H_*$, and intercepts $|-P_* + 4 H_*| = P_* - 4 H_* \le 4 P_*$ and $|-P_* + H_*| = P_* - H_* \le 4 P_*$ satisfy \textup{(C4)} (with $s_{\mathrm{query}} = 0$ satisfying \textup{(C3)}). The post-update vector is
\begin{align*}
  Y^+_0 &\;=\; -3 P_* + H_* x_0 \;=\; -4 P_* + H_*, \\
  Y^+_1 &\;=\; -3 P_* + H_* x_1 \;=\; -4 P_* + 2 H_*, \qquad
  Y^+_i \;=\; -4 P_* + H_* \quad (2 \le i \le 511),
\end{align*}
all lying in $[-4 P_*, 4 P_*]$ with adjacent secants $(H_*, -H_*, 0, \dots, 0) \in [-H_*, H_*]$ (\textup{(C2)}).

Both breakpoints create distinct structural cuts $j_1 = 2$ and $j_2 = 3$ ($r = 2 < 256$, partition depth $d = \lfloor \log_2 3 \rfloor = 1$). On left slab $v_L = [0, 255]$ ($m_L = 256, h_L = 9$), sampled update secants are $(H_*, -2 H_*, H_*, \dots, H_*)$, giving slab band $[c, u] = [-2 H_*, H_*]$. Singleton run $\{2\}$ normalizes to slope $-2 H_*$ passing through $f_2$, so cuts $2$ and $3$ each have $M_1 = M_2 = 3 H_* > 9$ and total budget $E_{v_L} = 2 \cdot 9(1 + 9) = 180 < 256$, dispatching \texttt{exactTail}. At the earliest recursive merge $[0, 3]$ of cut $j_1 = 2$, anchor $2$ has $Z^{(1)}_2 = -4 P_* + H_*$ and $x_3 - x_2 = 2 H_* - 513$, giving $y_3 = (-4 P_* + H_*) - 3 H_*(2 H_* - 513) = -10 P_* + 1540 H_*$; and when \texttt{exactTail} finishes both children of $v_L = [0, 255]$ and enters the first \texttt{joinExact} rejoin of $v_L$ on stage vector $Z^{(1)}|_{[0, 255]}$, every adjacent secant on $2 \le p < 255$ equals $-3 H_*$ and $x_{255} - x_2 = 2 H_* - 261$, yielding~\eqref{eq:a2-closed-ce}; since $3 P_* > 1540 H_* > 784 H_*$ at $H_* = 2^{56}$, both $|y_3|$ and $|y_{255}|$ strictly exceed $7 P_*$.
\end{proof}

\paragraph{Proof of the Model-B $10 H_*^2$ Vertical Bound.}
Under Model~B (\textup{(C1)--(C4)}), Lemma~\ref{lem:a2-same-stage-slope}(2) gives $|s_{ij}(Z)| \le 3 H_*$ on every complete stage vector $Z$ on $[\ell, h]$. Applying the identical stage-anchor selection of Lemma~\ref{lem:a2-stage-anchors} ($Z_i = Y^\pm_i$ directly, or $a \in \{\ell, j_k, j_k - 1\} \subseteq [\ell, i]$ with $Z_a = Y^+_a$), Model~B's closed assumptions~\eqref{eq:a2-model-b-quiescent} and $|x_i| \le H_*$ give $|Z_a| \le 4 P_*$ and $0 \le x_i - x_a \le 2 H_*$, whence
\begin{equation}\label{eq:a2-10h2}
  |Z_i| \;\le\; |Z_a| + \sum_{p=a}^{i-1} |s_p(Z)|\, g_p \;\le\; 4 P_* + 3 H_*(x_i - x_a) \;\le\; 4 P_* + 3 H_*(2 H_*) \;=\; 10 P_* \;=\; 10 H_*^2,
\end{equation}
and across any open mixed-stage seam $(i, i+1)$ at $\tau \in \mathcal{T}_{\mathrm{obs}}$, $|s_{i, i+1}| \le (|y_{i+1}| + |y_i|)/g_i \le 20 P_* / (x_{i+1} - x_i)$.

\begin{remark}[Finite-Scale Optimum Left Open in Model~B]\label{rem:a2-model-b-open}
Proposition~\ref{prop:a2-closed-counterexample} achieves $|y_{255}| = 10 P_* - 784 H_*$ at fixed $H_* = 2^{56}$ in order to refute $< 7 P_*$ on \textup{(C1)--(C4)}, while~\eqref{eq:a2-10h2} establishes the universal upper bound $|Z_i| \le 10 P_*$. Determining the exact finite-scale supremum $\max |y_i| \le 10 P_*$ attainable at fixed $H_* = 2^{56}$ remains open (and we do not transfer Model~A's variable-scale limit theorem to Model~B without an independent variable-scale specification).
\end{remark}

\subsubsection{Recursive State Transitions}\label{subsubsec:a2-transitions}

We now connect the mathematical stage vectors of Definition~\ref{def:a2-stages-states} to the recursive execution trace of \texttt{ShenBaoC}--\texttt{ShenBaoC4} at stable observation points $\mathcal{T}_{\mathrm{obs}}$ and at accounting boundaries in $\mathcal{T}_{\mathrm{trace}}$.

\begin{lemma}[Recursive State-Transition and Bridge-Reading Closure]\label{lem:a2-recursive-closure}
Under Model~A or Model~B, every decoded sample at $\tau\in\mathcal T_{\mathrm{trace}}$ equals its sample in a complete stage on the relevant defining interval. At each scheduled bridge read the two child chains describe restrictions of one common stage. For \texttt{ShenBaoC4} and standalone \texttt{ShenBaoC2::addPivot}, the induction over the call tree uses the following transitions:
\begin{enumerate}[leftmargin=1.8em]
  \item \textbf{(Public construction):} At an initialized \texttt{rebuild} entry the vector is $Y^-$. The installation commits $Y^+$ with zero tags, as at the first \texttt{init}. Internal storage writes before that commit lie outside $\mathcal T_{\mathrm{trace}}$. During \texttt{build}, each completed child represents its restriction of $Y^+$, and both children are complete before the parent bridge is read. The returned tree represents $Y^+$.
  \item \textbf{(\textup{\texttt{apply}} and \textup{\texttt{split}} Atomic Logical Tag-Ownership Transfer):} Calling \texttt{apply}$(u, t, b)$ on a closed internal node $u$ whose decoded effective ordinates represent $Z|_{I_u}$ (with zero strict-ancestor tags) shifts $u$'s decoded effective ordinates to $(Z + t x + b)|_{I_u}$, adds $+t$ uniformly to every secant inside $I_u$, and preserves \texttt{links} widths and residuals; on a leaf $lo = hi$, \texttt{apply} folds $t x_{lo} + b$ directly into \texttt{initial}$[lo]$ keeping leaf tags zero. Calling \texttt{split}$(u)$ ($lo < hi$, always invoked when all strict ancestors of $u$ hold zero lazy tags) restores both child chains via $\mathrm{undoLeft}_u, \mathrm{undoRight}_u$, transfers $(\mathrm{tilt}_u, \mathrm{shift}_u)$ to $2u$ and $2u+1$, and zeroes $u$'s tags, leaving every decoded logical ordinate $y_i$ ($i \in I_u$) and every intra-$I_u$ secant unchanged (throughout the transfer by~\eqref{eq:a2-decoded-y}, and with the plain path sum after the completed split) while opening seam $(m, m+1)$ ($m = \lfloor(lo + hi)/2\rfloor$).
  \item \textbf{(\textup{\texttt{exactTail}} Pre/Post-Stage Induction and Open-Seam Confinement):} Let $v_0 = [\ell, h]$ be an active slab (or $[0, n-1]$) and let $D = D_k = L_k - L_{k-1}$ at internal cut $\mathrm{cut} = j_k \in (\ell, h]$. Assume node $u = [lo, hi] \subseteq [\ell, h]$ enters \texttt{exactTail}$(u, lo, hi, \mathrm{cut}, D)$ with zero strict-ancestor tags, $\mathrm{cut} \le hi$, and decoded effective vector $Z^{(k-1)}|_{I_u}$. Then \texttt{exactTail} returns $u$ as a valid joined subtree with zero strict-ancestor tags and decoded effective vector $Z^{(k)}|_{I_u}$, and every internal \texttt{joinExact} call executes at a Join-Ready state \textbf{(O4)}:
  \begin{itemize}[leftmargin=1.5em]
    \item If $\mathrm{cut} \le lo$ (including every reached leaf $lo = hi$), \texttt{apply}$(u, D.a, D.b)$ converts $Z^{(k-1)}|_{I_u}$ directly to $Z^{(k)}|_{I_u}$.
    \item If $lo < \mathrm{cut} \le m$ ($lo < hi$): \texttt{split}$(u)$ opens $(m, m+1)$; the left recursive call brings $2u$ to $Z^{(k)}|_{I_{2u}}$ while $2u+1$ remains at $Z^{(k-1)}|_{I_{2u+1}}$. At this open mixed-stage observation point \textbf{(O3)}, every sample in $I_{2u}$ and $I_{2u+1}$ belongs to a complete stage vector ($|y_i| < 7P$ in Model~A; $|y_i| \le 10P_*$ in Model~B), while the open seam $(m, m+1)$ has transient mixed-stage secant
    \begin{equation}\label{eq:a2-mixed-seam-identity}
      s_{\mathrm{mix}} \;=\; \frac{Z^{(k-1)}_{m+1} - Z^{(k)}_m}{g_m}
      \;=\; s_m\bigl(Z^{(k-1)}\bigr) - \frac{D_k(x_m)}{g_m}
      \;=\; s_m\bigl(Z^{(k)}\bigr) - \frac{D_k(x_{m+1})}{g_m}
    \end{equation}
    (for instance, on \texttt{CE1} with $H = 256$, $X = (0, \dots, 127)$, $Y^- = 0$, $f_i = 128(i - 1)_+$, left slab $[0, 63]$ has $h = 7$ and $E = 7(1+7) = 56 < 64$, reaching $y_{31} = 3840, y_{32} = 0$ and $s_{\mathrm{mix}} = -3840$ with $|-3840| > 3H = 768$, while $|y_{31}|, |y_{32}| < 7P = 458{,}752$). Crucially, $u$ is open and \texttt{ShenBaoC4} does not read across $(m, m+1)$ until \emph{after} \texttt{apply}$(2u+1, D.a, D.b)$ updates $2u+1$ to $Z^{(k)}|_{I_{2u+1}}$, at which point both children represent $Z^{(k)}$ and $u$ is Join-Ready for \texttt{joinExact}$(u)$.
    \item If $\mathrm{cut} > m$ ($lo < hi$): \texttt{split}$(u)$ opens $(m, m+1)$; since $i \le m < j_k$, $2u$ already satisfies $Z^{(k-1)}|_{I_{2u}} = Y^+|_{I_{2u}} = Z^{(k)}|_{I_{2u}}$; the right recursive call brings $2u+1$ to $Z^{(k)}|_{I_{2u+1}}$; and $u$ is Join-Ready for \texttt{joinExact}$(u)$.
  \end{itemize}
  \item \textbf{(\textup{\texttt{changeUnit}} and \textup{\texttt{active}} Post-Split Pre-Round Cache and Post-Round Join):} In round $q \in \{1, \dots, M_k\}$ converting $Z^{\mathrm{old}} = Z^{(k, q-1)}$ to $Z^{\mathrm{new}} = Z^{(k, q)}$ (or $Y^- \to Y^+$ in \texttt{active}), \texttt{changeUnit}$(u, \dots)$ first executes \texttt{split}$(u)$ to restore the unspliced child chains on the single complete stage vector $Z^{\mathrm{old}}$, then reads the post-split, pre-round cursor window $[B_0 - 8, B_0 + 8]$ exclusively on those restored $Z^{\mathrm{old}}$ child chains, recurses into the single active child to reach $Z^{\mathrm{new}}$, applies the passive suffix affine shift to $2u+1$ whenever the anchor lies in $2u$ so both children represent $Z^{\mathrm{new}}$, and finally executes \texttt{join}$(u)$ at a Join-Ready state \textbf{(O4)}.
  \item \textbf{(\textup{\texttt{collectRuns}}, \textup{\texttt{collectTail}}, and Bottom-Up \textup{\texttt{build}}):} \texttt{collectRuns} enters with zero strict-ancestor tags above $v_0$, uses the split and collection ownership rules above, and writes $Y^+_i$ for each collected leaf. The standalone \texttt{collectTail} first folds the old path into the leaf base, then applies the suffix increment when the leaf lies in that suffix, yielding the completed stage $Z^{(k)}|_{I_{v_0}}$. Each leaf retires its old path at return by setting $(\nu_i,\rho_i)=(0,0)$. The outer collection returns with no live transfer state. \emph{(Inside \texttt{ShenBaoC4::slab}, passing $E_{v_0} < m_{v_0}$ forces $h_{v_0}(1 + M_k) \le E_{v_0} < m_{v_0}$ whenever $M_k \le h_{v_0}$, so \texttt{addTailInNode}'s \texttt{collectTail} branch never triggers inside a C4 slab, whereas standalone \texttt{ShenBaoC2::addPivot} can invoke \texttt{collectTail} on $[0, n-1]$ and lands on $Z^{(k)}$.)} Subsequent \texttt{build}$(u, lo, hi)$ enters with \texttt{initial}$[lo \dots hi] = Z|_{I_u}$ and zero tags, returns immediately at leaves $lo = hi$, and at internal nodes $lo < hi$ reads the bridge only after \texttt{build}$(2u)$ and \texttt{build}$(2u+1)$ both return valid chains on $Z|_{I_u}$ (Join-Ready, Theorem~\ref{thm:reversible-build}).
  \item \textbf{(\textup{\texttt{slab}}, \textup{\texttt{partition}}, Singleton/Incomplete Blocks, and History Induction):} When $n = 1$, the root is a single leaf ($r = 0, \delta = 0$) updated in place with zero internal nodes. When $1 \le r < n/2$ and $\delta \ge 1$, \texttt{partition} guards \texttt{split} by $lo < hi$ (so any leaf reached above depth~$d$ becomes a singleton slab handled by \texttt{affineSlabs} to $Y^+$), processes the exposed slabs in order, and rejoins depths $d - 1$ down to $0$ via \texttt{joinExact} only after both children of every top-tree node represent $Y^+$ (Join-Ready). Only a slab executing the normalized differences needs the sequence $Z^{(0)},\dots,Z^{(t)}$. A single-run or zero-width slab goes directly to the target by an affine application. A budget rebuild goes directly by collection and construction as above. At the root, $r=0$ or $\delta=0$ likewise uses a single affine action, and the remaining dense case $2r\ge n$ collects and rebuilds the whole tree. During collection each decoded leaf has its own old or target value. No mixed seam is used for a bridge. At successful call return, the entire tree is quiescent on $Y^+$ (\textbf{(O1)}), closing induction across arbitrary operation histories $U \ge 0$ with history-independent constants.
\end{enumerate}
\end{lemma}
\begin{proof}
The base of history induction is the first initialization commit on $Y^+$. A public rebuild takes a quiescent $Y^-$ to an independently supplied $Y^+$ by the construction argument in Section~\ref{subsubsec:a2-physical}. The other items follow by bottom-up and top-down induction on tree node $u$ from Theorem~\ref{thm:reversible-build} (Section~\ref{sec:base}), Lemma~\ref{lem:proj-boundaries} and Theorem~\ref{thm:c2-single-pivot} (Section~\ref{sec:bounded}), Theorem~\ref{thm:join-exact} (Section~\ref{sec:bridge}), and Theorem~\ref{thm:c4-main} (Section~\ref{sec:multi}), using~\eqref{eq:a2-stage-sk}--\eqref{eq:a2-decoded-y}. Note that the dependency direction is acyclic: the exact-geometry correctness of \texttt{build}, \texttt{changeUnit}, and \texttt{joinExact} holds on any synchronized child vectors in Sections~\ref{sec:base}--\ref{sec:bridge} prior to invoking any magnitude estimate, and Lemma~\ref{lem:a2-recursive-closure} then lifts complete-stage vectors through that verified schedule. Identity~\eqref{eq:a2-mixed-seam-identity} holds because $Z^{(k)}_m = Z^{(k-1)}_m + D_k(x_m)$ ($m \ge j_k$) and $Z^{(k)}_{m+1} = Z^{(k-1)}_{m+1} + D_k(x_{m+1})$.
\end{proof}

\subsubsection{Join-Ready Invariant}\label{subsubsec:a2-join-ready}

\begin{theorem}[Dual-Model Complete-Stage and Join-Ready Bounds at Logical Observation Points]\label{thm:a2-join-ready}
Consider a successful serial \texttt{ShenBaoC4} history on the fixed grid in exact integer arithmetic. The pointwise ordinate bounds below hold at all events in the trace $\mathcal T_{\mathrm{trace}}$ of Section~\ref{subsubsec:a2-physical}, decoded by~\eqref{eq:a2-decoded-y}. This includes initialized public boundaries, the pre-build installation commit of public construction, and the specified transfer and collection events. Physical configurations inside bulk installation are outside the domain. The same-stage secant bounds require a common complete stage, in particular at every Join-Ready merge in $\mathcal T_{\mathrm{obs}}$.
\begin{enumerate}[leftmargin=1.8em]
  \item \textbf{(Model~A --- General Strict Model):} Let $B_{\mathrm{state}} \ge 0$ be an integer, $H = 2^{B_{\mathrm{state}}}$, $P = H^2$, and $X = (x_0 < \dots < x_{n-1}) \subset (-H, H) \cap \mathbb{Z}$ ($n \ge 1$). Suppose every initialized, rebuilt, or completed-update quiescent array $Y$ satisfies $|Y_i| < H^2$ ($0 \le i < n$) and $|(Y_{p+1} - Y_p)/(x_{p+1} - x_p)| < H$ ($0 \le p < n - 1$). Then every ordinate in every complete stage vector satisfies $|y_i| < 7 H^2$, and every real secant between two distinct samples in that stage satisfies $|s_{ij}| < 3 H$. Both bounds hold on every closed same-stage subtree \textbf{(O2)} and at every Join-Ready merge \textbf{(O4)} (\texttt{build} post-child bridge loop, \texttt{changeUnit}'s \texttt{join}, and \texttt{exactTail}/\texttt{partition}'s \texttt{joinExact}). At any open mixed-stage split state \textbf{(O3)}, $|y_i| < 7 H^2$ still holds pointwise on all represented samples, while an adjacent secant across an open seam has magnitude strictly less than $14 H^2 / (x_{i+1} - x_i)$. The same pointwise ordinate bound holds at transfer and collection events \textbf{(O5)}. Quiescent states \textbf{(O1)} satisfy the assumed strict bounds, and the best scale-independent coefficient in the intermediate ordinate bound is~$7$.
  \item \textbf{(Model~B --- Fixed Closed Domain \textup{(C1)--(C4)}):} Fix $H_* = 2^{56}$ and $P_* = H_*^2 = 2^{112}$, and assume every operation and quiescent array $Y$ satisfies \textup{(C1)--(C4)} ($1 \le n \le 2^{31}-1$, $|x_i| \le H_*$, quiescent $|Y_i| \le 4 P_*$, and quiescent $|(Y_{p+1} - Y_p)/(x_{p+1} - x_p)| \le H_*$). Then every ordinate in every complete stage vector satisfies $|y_i| \le 10 H_*^2$, and every real secant between two distinct samples in that stage satisfies $|s_{ij}| \le 3 H_*$; both bounds hold on every closed same-stage subtree \textbf{(O2)} and at every Join-Ready merge \textbf{(O4)}, while at any open mixed-stage split state \textbf{(O3)} the pointwise bound $|y_i| \le 10 H_*^2$ holds on all represented samples and an open cross-seam adjacent secant has magnitude at most $20 H_*^2 / (x_{i+1} - x_i)$. The same pointwise ordinate bound holds at events \textbf{(O5)}. Strict bounds $< 3 H_*$ and $< 7 H_*^2$ do \emph{not} hold under \textup{(C1)--(C4)}.
\end{enumerate}
\end{theorem}
\begin{proof}
By Lemma~\ref{lem:a2-recursive-closure}, each decoded trace sample equals the ordinate at its own index in a complete stage on its defining interval. In particular, the rebuild entry uses $Y^-$ and its commit and ensuing build use $Y^+$. This membership yields the numerical bound by the stage estimates below. This holds for a pending or written collection leaf even before any child chain is reconstructed. At stable Join-Ready states all of $I_u$ agrees with one stage. A child of an open node can contain a deeper open seam while its recursive call is in progress. Apply the same-stage estimate only to pairs represented in one common stage. For a mixed-stage adjacent pair, divide the sum of the two individual ordinate bounds by the positive gap. Applying Lemma~\ref{lem:a2-same-stage-slope}(1) and Lemma~\ref{lem:a2-stage-anchors} proves all upper bounds of~(1), and Proposition~\ref{prop:a2-tightness-7} proves that $7$ is the least scale-independent coefficient. Applying Lemma~\ref{lem:a2-same-stage-slope}(2), estimate~\eqref{eq:a2-10h2}, and Proposition~\ref{prop:a2-closed-counterexample} proves~(2).

At every Join-Ready merge $u$ ($L = I_{2u}, R = I_{2u+1}, x_{\mathrm{sep}} = x_m$), both child chains are restored in $u$'s zero-strict-ancestor frame, open seams of split ancestors above $u$ lie outside $I_u$ and are never accessed, \texttt{build}$(u)$ and \texttt{changeUnit}'s \texttt{join}$(u)$ inspect only restored intra-$I_u$ chain vertices (Theorem~\ref{thm:reversible-build}, Lemma~\ref{lem:proj-boundaries}(3), Appendix~\ref{app:radius-detail}), and \texttt{joinExact}$(u)$ (Theorem~\ref{thm:join-exact}) compares $H_L(k_a)$ against $H_R(k_b)$ exclusively at feasible child thresholds inside $L$ and $R$ without mutating any ordinate.
\end{proof}

\subsubsection{Asymptotic Tightness of the Constant 7}\label{subsubsec:a2-tightness}

\begin{proposition}[Sharp Scale-Independent Coefficient~$7$ in Model~A]\label{prop:a2-tightness-7}
For every power-of-two scale $H = 2^B \ge 4096$ ($B \in \mathbb{Z}_{\ge 12}$), there exists a legal \textbf{Model~A} grid $X \subset (-H, H) \cap \mathbb{Z}$ of fixed size $n = 512$, a legal quiescent initial vector $Y^- \in \mathbb{Z}^{512}$, and a single legal \texttt{addPiecewise} update producing a legal quiescent final vector $Y^+ \in \mathbb{Z}^{512}$ such that \texttt{ShenBaoC4} enters \texttt{exactTail} on left slab $v_L = [0, 255]$ and, at the first Join-Ready \texttt{joinExact} rejoin of slab root $v_L = [0, 255]$ (upon completing cut $j_1 = 2$), produces the ordinate
\begin{equation}\label{eq:a2-tightness-poly}
  y_{255}(H) \;=\; -7 H^2 + 791 H - 784, \qquad
  \frac{|y_{255}(H)|}{H^2} \;=\; 7 - \frac{791}{H} + \frac{784}{H^2},
\end{equation}
whence
\begin{equation}\label{eq:a2-tightness-limit}
  \lim_{\substack{H \to \infty \\ H = 2^B}} \frac{|y_{255}(H)|}{H^2} \;=\; 7
\end{equation}
(moreover, already at the earliest recursive \texttt{joinExact} merge $[0, 3]$ within $v_L$, index~$3$ attains $y_3(H) = -7 H^2 + 1547 H - 1540$, whose magnitude ratio $|y_3(H)|/H^2 = 7 - 1547/H + 1540/H^2$ likewise converges to~$7$). Consequently, for every real constant $C < 7$ there exists a legal Model~A instance whose Join-Ready ordinate satisfies $|y_{255}(H)| > C H^2$; no scale-independent constant smaller than~$7$ can hold in Theorem~\ref{thm:a2-join-ready}(1).
\end{proposition}
\begin{proof}
We verify all seven components of the construction and limit argument explicitly:
\begin{enumerate}[leftmargin=1.8em]
  \item \emph{Legal Scale Domain:} Let $B \ge 12$ be any integer, so $H = 2^B \ge 4096$ and $P = H^2 \ge 16{,}777{,}216$. Set $n := 512$, $a := H - 1$, and $b := -P + 4H$.
  \item \emph{Construction of $(X, Y^-, f)$:} Define the $512$-point integer grid
  \[
    x_0 := -H + 1, \quad x_1 := -H + 2, \quad x_2 := -H + 3, \qquad
    x_i := H - 513 + i \quad (3 \le i \le 511),
  \]
  initial ordinate vector
  \[
    Y^-_0 = Y^-_1 := -b = P - 4H, \qquad
    Y^-_i := -b + a - a\,(x_i - x_2) \quad (2 \le i \le 511),
  \]
  and a single \texttt{addPiecewise} call with initial line $a x + b$ and two sorted breakpoints $\xi_1 := x_2$ and $\xi_2 := x_3$ that both declare the same right-hand line $a x + b - 3a$ and specify no point overrides ($z_1 = z_2 = \bot$).
  \item \emph{Verification of Model~A Legality:}
  \begin{itemize}[leftmargin=1.5em]
    \item \emph{Grid:} $x_0 = -H + 1 > -H$, $x_1 - x_0 = x_2 - x_1 = 1$, $x_3 - x_2 = (H - 510) - (-H + 3) = 2H - 513 \ge 8192 - 513 = 7679 > 0$, $x_{i+1} - x_i = 1$ for $3 \le i \le 510$, and $x_{511} = H - 2 < H$. Hence $X \subset (-H, H) \cap \mathbb{Z}$ is strictly increasing.
    \item \emph{Initial quiescent vector $Y^-$:} On $i \in \{0, 1\}$, $Y^-_i = P - 4H$; at $i = 2$, $Y^-_2 = P - 4H + (H - 1) = P - 3H - 1$ (global maximum); for $i \ge 2$, $Y^-_i$ decreases with $x_i$ down to
    \begin{align*}
      Y^-_{511} &\;=\; (P - 3H - 1) - (H - 1)\bigl((H - 2) - (-H + 3)\bigr) \\
                &\;=\; (P - 3H - 1) - (H - 1)(2H - 5) \;=\; -P + 4H - 6
    \end{align*}
    (global minimum). Since $H \ge 4096$, $-P < -P + 4H - 6 \le Y^-_i \le P - 3H - 1 < P$, and the adjacent secants of $Y^-$ are $(0, a, -a, \dots, -a)$ with $|a| = H - 1 < H$.
    \item \emph{Input declarations and final quiescent vector $Y^+$:} Breakpoints $\xi_1 = x_2, \xi_2 = x_3$ lie in $(-H, H)$, line slopes equal $a = H - 1 < H$, and intercepts satisfy $|b| = P - 4H < P$ and $|b - 3a| = P - H - 3 < P$. Evaluating $Y^+ = Y^- + f$ gives $Y^+_0 = (P - 4H) + a(-H + 1) + (-P + 4H) = a x_0 = -(H - 1)^2 = -P + 2H - 1$, $Y^+_1 = a x_1 = -(H - 1)(H - 2) = -P + 3H - 2$, and for every $2 \le i \le 511$,
    \begin{align*}
      Y^+_i &\;=\; \bigl(-b + a - a(x_i - x_2)\bigr) + \bigl(a x_i + b - 3a\bigr) \\
            &\;=\; a(x_2 - 2) \;=\; (H - 1)(-H + 1) \;=\; -a^2 \;=\; -P + 2H - 1.
    \end{align*}
    Every $|Y^+_i| \le P - 2H + 1 < P$, and adjacent secants of $Y^+$ are $(a, -a, 0, \dots, 0)$ with $|a| = H - 1 < H$. Thus both~\eqref{eq:a2-model-a-quiescent} and all raw input bounds of Section~\ref{subsec:arith-model}, item~\ref{item:model-ii}(\ref{item:model-ii-piecewise}) hold strictly.
  \end{itemize}
  \item \emph{Exact Dispatch into Target Join-Ready State:} Because \texttt{ShenBaoC4} counts structural cuts and \texttt{put} overwrites only coinciding start indices, $\xi_1 = x_2$ and $\xi_2 = x_3$ compile to $1 + r = 3$ runs starting at $0, 2, 3$ ($r = 2$, $2r = 4 < 512$, global $\delta_X(f) = 3a \ge 1$), selecting partition depth $d = \lfloor \log_2 3 \rfloor = 1$. Left slab $v_L = [0, 255]$ has size $m_L = 256$, height $h_L = 1 + \lceil \log_2 256 \rceil = 9$, and clipped runs $[0, 1]$, $\{2\}$, $[3, 255]$ ($t = 2$ internal cuts $j_1 = 2, j_2 = 3$). On $[0, 255]$, $f_i = a x_i + b$ for $i \in \{0, 1\}$ and $f_i = a x_i + b - 3a$ for $2 \le i \le 255$, so $s_0(f) = a$, $s_1(f) = (f_2 - f_1)/1 = a - 3a = -2a$, and $s_p(f) = a$ for $2 \le p \le 254$, yielding exact slab band $[c, u] = [-2a, a]$. Normalization replaces singleton run $\{2\}$ by $L_1(x) = f_2 - 2a(x - x_2)$ (slope $a_1 = -2a$), while multi-point runs $L_0$ and $L_2$ keep slope $a_0 = a_2 = a$. At cut $j_1 = 2$ ($g_1 = 1$), $D_1 = L_1 - L_0$ has $A_1 = -3a$ and $v_1 = L_1(x_2) - L_0(x_2) = f_2 - (a x_2 + b) = -3a$, so $M_1 = 3a = 3(H - 1) \ge 12{,}285 > 9 = h_L$; at cut $j_2 = 3$ ($g_2 = 2H - 513$), $D_2 = L_2 - L_1$ has $A_2 = +3a$ and $v_2 = f_3 - L_1(x_3) = (a x_3 + b - 3a) - (a x_2 + b - 3a - 2a g_2) = 3a g_2$, so $M_2 = 3a > 9 = h_L$. Therefore the exact slab budget is
  \[
    E_{v_L} = h_L\bigl(1 + \min(h_L, M_1)\bigr) + h_L\bigl(1 + \min(h_L, M_2)\bigr) = 9(1 + 9) + 9(1 + 9) = 180 < 256 = m_L.
  \]
  Hence \texttt{slab} does \emph{not} rebuild $v_L$: it applies $L_0$ at $v_L$ and calls \texttt{exactTail} for cut $j_1 = 2$ ($M_1 > h_L$). Inside that call, the earliest recursive \texttt{joinExact} occurs at $[0, 3]$ (where $x_3 - x_2 = 2H - 513$ yields $y_3(H) = -(H-1)^2 - 3(H-1)(2H - 513) = -7H^2 + 1547H - 1540$), and once \texttt{exactTail} updates $[0, 127]$ and applies $D_1$ to $[128, 255]$, slab root $v_L = [0, 255]$ enters its first Join-Ready \texttt{joinExact} rejoin on complete stage vector $Z^{(1)}|_{[0, 255]}$ (before cut $j_2 = 3$ executes).
  \item \emph{Exact Ratio Evaluation:} On $Z^{(1)}|_{[0, 255]}$, sample $j_1 = 2$ has $Z^{(1)}_2 = Y^+_2 = -a^2$, every tail edge $2 \le p < 255$ has adjacent secant $s_p(Z^{(1)}) = s_p(Y^-) + a_1 = -a - 2a = -3a$ ($|s_p(Z^{(1)})|/H = 3 - 3/H \to 3$ from below), and $x_{255} - x_2 = (H - 258) - (-H + 3) = 2H - 261$. Integrating from $2$ to $255$ gives
  \begin{align*}
    y_{255}(H) \;=\; Z^{(1)}_{255} &\;=\; -a^2 - 3a(2H - 261) \;=\; -(H - 1)^2 - 3(H - 1)(2H - 261) \\
                                   &\;=\; -(H^2 - 2H + 1) - (6H^2 - 789H + 783) \;=\; -7 H^2 + 791 H - 784.
  \end{align*}
  Since $7 H^2 - 791 H + 784 = H(7H - 791) + 784 > 0$ for all $H \ge 4096$, dividing $|y_{255}(H)|$ by $H^2$ yields~\eqref{eq:a2-tightness-poly}. \emph{(At $H = 4096$, $y_{255}(4096) = -114{,}201{,}360$ with $|y_{255}|/H^2 \approx 6.8069$.)}
  \item \emph{Limit Derivation:} Taking $B \to \infty$ ($H = 2^B \to \infty$) in~\eqref{eq:a2-tightness-poly}, both $-791/H$ and $+784/H^2$ converge to~$0$, establishing~\eqref{eq:a2-tightness-limit}.
  \item \emph{Impossibility of Any Uniform $C < 7$:} Given any real $C < 7$, choose an integer $B \ge 12$ such that $H = 2^B > \max\bigl(4096,\ \frac{791}{7 - C}\bigr)$. Then $\frac{791}{H} - \frac{784}{H^2} < \frac{791}{H} < 7 - C$, so $\frac{|y_{255}(H)|}{H^2} > C$, i.e., $|y_{255}(H)| > C H^2$.
\end{enumerate}
\end{proof}

\begin{remark}[Asymptotic Sharpness vs.\ Fixed-$H$ Finite Maximum]\label{rem:a2-fixed-h-open}
Proposition~\ref{prop:a2-tightness-7} establishes \emph{scale-independent asymptotic tightness} as $H = 2^B \to \infty$ while keeping $n = 512$ and $U = 1$ fixed. For any individual fixed scale $H$, discrete grid spacing forces every legal Model~A ordinate strictly below $7H^2$ ($|Z_i| \le 7H^2 - 6H - 2$ when $H \ge 2$); determining the exact finite-$H$ maximum $\max |y_i|$ as a closed-form function of fixed $H$ remains open.
\end{remark}

\subsubsection{Consequences for Stored Frames, Scalar Operand Width, and Model Boundaries}\label{subsubsec:a2-consequences}

We now propagate Theorem~\ref{thm:a2-join-ready}'s dual-model bounds to all stored node fields, cursor frames, link steps, collection accumulators, separator probes, and input streams at admissible observation points $\mathcal{T}_{\mathrm{obs}}$.

\begin{corollary}[$U$-Independent Bridge, Lazy-Tag, Cursor-Frame, Separator, and Canonical Leaf Bounds]\label{cor:a2-tags-storage}
The following bounds hold across any initialized operation sequence of arbitrary length $U \ge 0$ in exact integer arithmetic at stable observation points $t \in \mathcal{T}_{\mathrm{obs}}$ as defined in Section~\ref{subsubsec:a2-physical}. The bridge and cursor bounds apply to constructed fields (with inactive bridges and junction cursors on currently open split nodes remaining bounded in the last closed frame prior to their \texttt{split} and excluded from active comparisons).
\begin{enumerate}[leftmargin=1.8em]
  \item \textbf{(Model~A Derived Bounds, $H = 2^{B_{\mathrm{state}}},\ P = H^2$):}
  \begin{itemize}[leftmargin=1.5em]
    \item \emph{Join-Ready integer bridges, probes, and edge residuals:} Since real join-ready secants satisfy $q \in (-3H, 3H)$, integer bridges $b_u = \lceil q \rceil$ satisfy $-3H < b_u \le 3H$ (quiescent $-H < b_u \le H$, attaining $+H$ on $X = (0, 2), Y = (0, 2H - 1)$ for $H \ge 4$ where $\lceil H - 1/2 \rceil = H$). Thus \texttt{joinExact} candidate thresholds $k_a = b_{u_A}$ and $k_b = b_{u_B} - 1$ satisfy $|k_a| \le 3H$ and $-3H \le k_b \le 3H - 1$ ($|k_b| \le 3H$), and every link residual $\mathrm{resid} \in (-(x_r - x_l), 0]$ satisfies $|\mathrm{resid}| < 2H$.
    \item \emph{Joined-lifetime cumulative and local internal lazy tags:} Fix $t\in\mathcal T_{\mathrm{obs}}$ and an internal node $u$ joined at $t$. Its current lifetime starts at the latest completion $\tau_u\le t$ of \texttt{build}, \texttt{join} or \texttt{joinExact} at $u$, with $T_u(\tau_u)=B_u(\tau_u)=0$. Splitting $u$, collecting a subtree containing $u$, or replacing its representation ends that lifetime. In particular, the bulk installation at public \texttt{init} or \texttt{rebuild} invalidates every previous lifetime, even at a reused array index. The first initialization has no predecessor. At each public rebuild the old representation supplies $Y^-$ at entry. The single installation commit, after both resets and before \texttt{build}, retires the old representation and supplies $Y^+$ with zero tags. No observation lies inside installation. Each replacement internal node starts its own lifetime when its child chains have been joined. For a singleton only the folded leaf base is needed. Thus induction over any finite prefix of successful calls uses the endpoint bounds afresh at each commit, with no tag sum crossing a commit. Choose adjacent $p,p+1\in I_u$. A partial change would first split or retire $u$, and a transfer from above preserves the decoded path sum. Hence within this lifetime only uniform affine changes have affected $I_u$, so $y_i(t) - y_i(\tau_u) = T_u(t)\, x_i + B_u(t)$ for all $i \in I_u$. Differencing along $(p, p+1)$ and at $p$ via Theorem~\ref{thm:a2-join-ready}(1) yields
    \begin{align}
      |T_u(t)| &\;=\; \bigl|s_p(y(t)) - s_p(y(\tau_u))\bigr| \;<\; 3H + 3H \;=\; 6H, \label{eq:a2-tag-t-a}\\
      |B_u(t)| &\;=\; \bigl|y_p(t) - y_p(\tau_u) - T_u(t)\, x_p\bigr| \;<\; 7P + 7P + 6H \cdot H \;=\; 20P \label{eq:a2-tag-b-a}
    \end{align}
    (with $\mathrm{tilt}_w(t) = \mathrm{shift}_w(t) = 0$ on every currently open split ancestor $w$, and collection stack accumulators $(t_{\mathrm{stk}}, b_{\mathrm{stk}})$ summing cleared old-path tags on an unsplit subtree obeying $|t_{\mathrm{stk}}| < 6H, |b_{\mathrm{stk}}| < 20P$). Subtracting parent path sums $T_{\mathrm{parent}(u)}(t)$ and $B_{\mathrm{parent}(u)}(t)$ bounds stored local fields on joined internal nodes by $|\mathrm{tilt}_u| < 12H$, $|\mathrm{shift}_u| < 40P$, stored relative bridge $|\mathrm{bridge}_u| = |b_u - T_{\mathrm{parent}(u)}| < 3H + 6H = 9H$, finite stored cursor endpoints $|\ell_{\mathrm{loc}}|, |h_{\mathrm{loc}}| < 9H$, stored cursor ordinates $|y_{\mathrm{loc}}| = |y_i - T_{\mathrm{parent}(u)} x_i - B_{\mathrm{parent}(u)}| < 7P + 6P + 20P = 33P$, differential-link widths $< 6H$, and radius-$\le 8$ snapshot probe slopes $< 9H + 8$.
    \item \emph{Separator support heights and canonical leaf base ordinates:} At every Join-Ready \texttt{joinExact} evaluation $y_i + k(x_{\mathrm{sep}} - x_i)$ ($|k| \le 3H$, $|x_{\mathrm{sep}} - x_i| < 2H$), $|y_i + k(x_{\mathrm{sep}} - x_i)| < 7P + 3H(2H) = 13P$. For leaf base ordinates \texttt{initial}$[i]$: if $n = 1$, $|\mathrm{initial}[0]| = |Y^\pm_0| < P$; if $n \ge 2$, inverse decoding $\mathrm{initial}[i](t) = y_i(t) - T_p(t)\, x_i - B_p(t)$ at $t \in \mathcal{T}_{\mathrm{obs}}$ ($p = \mathrm{parent}(u_{\mathrm{leaf}}(i))$; or $y_i(t)$ directly when leaf $i$ is rewritten with zero ancestor/stack tags) gives $|\mathrm{initial}[i]| < 7P + 6P + 20P = 33P$ at stable observations (and $< P + 6P + 20P = 27P$ at quiescence). A collection folds an old decoded ordinate or writes the target decoded ordinate, so it also preserves this base bound during its writes. For example, take $H=4$, $n=1$, $x_0=1$ and $Y_0=0$. Repeating the zero-cut update $f(x)=x-1$ for $U\ge 1$ steps keeps $Y_0=0$. Without folding, the accumulated leaf tags would be $(U,-U)$, each requiring $\Theta(\log_2(U+1))$ bits.
  \end{itemize}
  \item \textbf{(Model~B Derived Bounds under \textup{(C1)--(C4)}, $H_* = 2^{56},\ P_* = 2^{112}$):}
  \begin{itemize}[leftmargin=1.5em]
    \item \emph{Join-Ready integer bridges, probes, and residuals:} Real join-ready secants $q \in [-3H_*, 3H_*]$ round to $-3H_* \le b_u \le 3H_*$, so $|k_a| \le 3H_*$, $k_b = b_{u_B} - 1 \in [-3H_* - 1, 3H_* - 1]$ ($|k_b| \le 3H_* + 1$), and $|\mathrm{resid}| \le 2H_*$.
    \item \emph{Joined-lifetime cumulative tags, local cursor frames, and collection stacks:} Applying the same differencing from $\tau_u$ to $t$ within one joined lifetime, with Theorem~\ref{thm:a2-join-ready}(2) ($|s_p| \le 3H_*$, $|y_p| \le 10 P_*$, $|x_p| \le H_*$) gives
    \begin{equation}\label{eq:a2-tags-b}
    \begin{aligned}
      |T_u(t)| &\;\le\; 6 H_*, \qquad |\mathrm{tilt}_u| \;\le\; 12 H_*, \\
      |B_u(t)| &\;\le\; 10 P_* + 10 P_* + 6 P_* \;=\; 26 P_*, \qquad |\mathrm{shift}_u| \;\le\; 52 P_*,
    \end{aligned}
    \end{equation}
    stored relative bridge and finite local cursor endpoints $\le 9H_*$, differential-link widths $\le 6H_*$, stored local cursor ordinates $\le 10 P_* + 6 P_* + 26 P_* = 42 P_*$, and collection stack accumulators $|t_{\mathrm{stk}}| \le 6 H_*, |b_{\mathrm{stk}}| \le 26 P_*$.
    \item \emph{Separator support heights and canonical leaf base ordinates:} In \texttt{joinExact}, $|k| \le 3H_* + 1$ and $|x_{\mathrm{sep}} - x_i| \le 2H_*$ yield $|y_i + k(x_{\mathrm{sep}} - x_i)| \le 10 P_* + (3H_* + 1)(2H_*) = 16 P_* + 2 H_* < 17 P_*$. For leaf base ordinates ($|\mathrm{initial}[0]| \le 4 P_*$ when $n = 1$), direct stage-time inverse decoding gives $|\mathrm{initial}[i]| \le 42 P_*$ at all $t \in \mathcal{T}_{\mathrm{obs}}$; more tightly, induction over completed leaf writes shows $|\mathrm{initial}[i]| \le 36 P_*$ because quiescent inverse decoding gives $\le 4 P_* + 6 P_* + 26 P_* = 36 P_*$, untouched leaves retain their quiescent base value while their parent remains unsplit, and every completed leaf write (on completing the final parent \texttt{split} fold, leaf \texttt{apply} with zero strict-ancestor tags, the public \texttt{init}/\texttt{rebuild} installation commit, a \texttt{collectRuns} target write, or either \texttt{collectTail} write) stores a fully decoded old or target stage ordinate $|y_i| \le 10 P_* \le 36 P_*$.
  \end{itemize}
\end{enumerate}
\end{corollary}

\paragraph{Input-Stream, Normalized-Intercept, and Scalar Operand Width Bounds.}
\begin{enumerate}[label=(\alph*), leftmargin=1.8em]
  \item \emph{Explicit declarations, normalized pieces, and global \texttt{affine}:} Under Model~A raw limits $|\xi_m|, |x_i|, |a_m| < H$ and $|d_m|, |z_m| < P$ (resp.\ Model~B \textup{(C1), (C4)} with $\le H_*$ and $\le 4 P_*$), piece evaluations $a_m x_i + d_m$ satisfy $< 2P$ (resp.\ $\le 5 P_*$). At any anchor sample $x_a$, $|f_a| = |Y^+_a - Y^-_a| < 2P$ (resp.\ $\le 8 P_*$) and normalized slope $|a_r| \le 2H$ (resp.\ $\le 2H_*$) yield normalized piece intercepts $|d_r| = |f_a - a_r x_a| < 4P$ in Model~A and $\le 10 P_*$ in Model~B (and difference intercepts $|d_k - d_{k-1}| < 8P$ or $\le 20 P_*$ even when an affine extension is evaluated outside its sampled suffix). For $n \ge 2$, any quiescent-preserving global \texttt{affine}$(t, b)$ automatically satisfies $|t| < 2H, |b| < 4P$ in Model~A and $|t| \le 2H_*, |b| \le 10 P_*$ in Model~B by differencing $(x_0, x_1)$; for $n = 1$, canonical leaf storage alone cannot bound cancelling raw pairs $(t, -t x_0)$, which is why direct \texttt{affine} limits are stated explicitly in Definition~\ref{def:a2-dual-models}.
  \item \emph{Slope-target continuous spline streams (\texttt{ShenBaoC4::addSpline}):} Given initial $(a_0, d_0)$ and sorted knots $\xi_1 < \dots < \xi_k$ specifying target slopes $a_m$, the online recurrence $d_r = d_{r-1} + (a_{r-1} - a_r)\xi_r$ telescopes via summation by parts to
  \[
    d_r \;=\; d_0 + a_0 \xi_1 + \sum_{j=1}^{r-1} a_j(\xi_{j+1} - \xi_j) - a_r \xi_r.
  \]
  Because $\xi_1 < \dots < \xi_r$ is strictly increasing, $\sum_{j=1}^{r-1}(\xi_{j+1} - \xi_j) = \xi_r - \xi_1$, yielding $|d_r| < |d_0| + 4P < 5P$ ($2 B_{\mathrm{state}} + O(1)$ bits) in Model~A and $|d_r| \le |d_0| + 4 P_* \le 8 P_* = 2^{115}$ in Model~B, \emph{strictly independent of $k$}.
\end{enumerate}
Because $\log_2(C H^2) = 2 B_{\mathrm{state}} + \log_2 C$ for every constant $C \in \{7, 13, 20, 33, 40\}$, the displayed bounds give the $B_{\mathrm{int}} = 2 B_{\mathrm{state}} + O(1)$ scalar numerical operand bit-length bound for Model~II (Section~\ref{subsec:arith-model}, item~\ref{item:model-ii}) along the logical schedule above, separately from the $O(\log(2n) + \log(k + 2))$ index/counter bits and the unit-cost exact-operation premise (without certifying unguarded physical micro-steps).

\paragraph{Explicit Closed Mathematical Domain \textup{(C1)--(C4)} (Model~B) vs.\ Concrete C++17 Implementation Contracts (Model~III).}
\begin{itemize}[leftmargin=1.8em]
  \item \textup{(C1)} Grid size $1 \le n \le 2^{31}-1$ and coordinates $|x_i| \le 2^{56}$ ($\implies 1 \le x_j - x_i \le 2^{57}$);
  \item \textup{(C2)} Initial, rebuilt, and post-update quiescent ordinates $|Y_i| \le 2^{114}$, and adjacent quiescent secants $|(Y_{i+1}-Y_i)/(x_{i+1}-x_i)| \le 2^{56}$ ($n \ge 2$);
  \item \textup{(C3)} Query slopes $|s_{\mathrm{query}}| \le 2^{57}$;
  \item \textup{(C4)} In \texttt{addPiecewise} (and wrappers \texttt{addPivot}, \texttt{step}, \texttt{pulse}, \texttt{intervalAffine}): strictly increasing breakpoints $|\xi_m| \le 2^{56}$, piece slopes $|a_m| \le 2^{56}$, and intercepts/overrides $|d_m|, |z_m| \le 2^{114}$; in \texttt{addSpline}: strictly increasing knots $|\xi_m| \le 2^{56}$, target slopes $|a_m| \le 2^{56}$, and $|d_0| \le 2^{114}$ ($\implies |d_r| \le 2^{115}$); in \texttt{active}: $|a| \le 2^{56}$ and $\mathrm{sign} \in \{-1, +1\}$; in direct \texttt{affine}$(t, b)$: $|t| \le 2^{57}$ and $|b| \le 10 \cdot 2^{112}$.
\end{itemize}
\emph{Representation and model-separation note:} At coordinate $x_\ell$ define $\pi_\ell(b,t,s)=b+t x_\ell+s$. In Model~I, folding replaces $(b,t,s)$ by $(\pi_\ell(b,t,s),0,0)$. For any affine increment $ax+d$,
$\pi_\ell(b,t+a,s+d)=\pi_\ell(b,t,s)+ax_\ell+d$.
Thus folding preserves the decoded ordinate through every subsequent affine update. It need not preserve the original tags. In Model~II this avoids worst-case $\Theta(\log_2(U+1))$ bit growth from single-point cancellation. Clauses \textup{(C1)--(C4)} define the mathematical Model~B domain over exact integers. Concrete C++17 execution (Model~III, Section~\ref{subsec:arith-model}, item~\ref{item:model-iii}) constitutes a separate machine-level contract: for example, our checked C++17 reference header guards initialized grid sizes at $n \le 2^{31} - 2$ (avoiding 32-bit \texttt{int} overflow on $n + 1$), allows half-open breakpoint/anchor coordinates up to $2 H_* = 2^{57}$ (so $[\ell, r)$ can cover $+2^{56}$ via $r = 2^{56} + 1$) with corresponding affine/spline shift guard $12 P_*$, and checks intermediate 128-bit operations explicitly because per-call parameter guards alone do not certify that all quiescent states of a multi-step history satisfy \textup{(C2)}, nor do exact-arithmetic stage bounds automatically justify unchecked C++ evaluation order.

\paragraph{Preservation of Time and Space Bounds.}
All stage vectors $Z$, anchor indices $a \in \{\ell, j_k, j_k - 1\}$, and transfer and collection indicators $(\chi_c,\rho_i,\nu_i)$ in Sections~\ref{subsubsec:a2-model}--\ref{subsubsec:a2-consequences} are proof-level constructs requiring zero additional runtime operations and zero extra stored words. The time and space bounds of Theorems~\ref{thm:reversible-build}, \ref{thm:c2-single-pivot}, \ref{thm:join-exact}, \ref{thm:c4-main} and~\ref{thm:candy-apps} remain unchanged under the exact constant-word premise of Model~II. In particular, Theorem~\ref{thm:candy-apps}(2) uses $O(n+q)$ peak live words and part~(3) uses $O(n+D)$ words.

\subsection{Implementation-Level Boundary Witnesses for \texorpdfstring{\texttt{ShenBaoC4}}{ShenBaoC4}}\label{app:witnesses}

\begin{enumerate}[leftmargin=1.8em]
  \item \textbf{Exact $(m + 1)^2 = \Theta(\log^2 n)$ Single-Step Witness ($n = 2^m,\ m \ge 7$):} Let $X = (0, 1, \dots, n-1)$ with $n = 2^m$ on a freshly initialized zero-tag balanced tree (immediately after \texttt{init}$(X, Y^{(0)})$ with arbitrary baseline such as $Y_i^{(0)} = 0$ or $Y_i^{(0)} = i^2$, so all stored lazy tags are initially zero), and invoke \texttt{ShenBaoC4::step}$(1, 4^m)$ ($r = 1$ cut at index $1$, partitioning at depth $d = \lfloor \log_2 2 \rfloor = 1$ into left slab $v_L = [0, 2^{m-1}-1]$ of size $m_L = 2^{m-1}$ and height $h_L = m$, and right slab $v_R = [2^{m-1}, 2^m - 1]$). Note the exact small-$m$ boundary behavior of frozen \texttt{ShenBaoC4}: for $m = 2$ ($n = 4$), $v_L = [0, 1]$ has $\delta_{v_L} = 0$ (\texttt{affineSlabs} $= 2$, $6$ visits); for $m \in \{3, 4, 5, 6\}$ ($n \in \{8, 16, 32, 64\}$), $m_L = 2^{m-1} \le m(m+1) = h_L(1 + h_L)$ triggers a local slab rebuild (\texttt{rebuiltSlabs} $= 1$). For \textbf{every $m \ge 7$ ($n \ge 128$)}, $2^{m-1}>m(m+1)$ by induction from $64>56$, since $2m>m+2$, so $m_L > h_L(1 + h_L)$ holds strictly; \texttt{ShenBaoC4} dispatches \texttt{exactTail} on $v_L$ (\texttt{directSlabs} $= 1$, \texttt{rebuiltSlabs} $= 0$), descending leaf-to-leaf via \texttt{joinExact} at every ancestor along the cut spine and executing \textbf{exact $(m + 1)^2 = \Theta(\log^2 n)$ \texttt{SHENBAO\_VISIT} operations} (verified computationally for all $m \in [2, 14]$ in \texttt{verify\_c4\_standalone\_audit.cpp}).
  To count the visits, the cut spine has one node at each height $j=1,\ldots,m$ measured in edges. Rejoining at height $j$ takes $2(j-1)$ search descents, giving $m(m-1)$ in total. Each spine node contributes one split and one splice. The two initial slab applications and $m-1$ suffix applications (one per level inside the left slab) give $m+1$ more. The first normalized line is zero, so no split propagates a pending tag. Thus the count is $m(m-1)+2m+(m+1)=(m+1)^2$. These unbounded families count the control flow with exact arithmetic. Fixed-width executions require representable inputs and intermediates.
  \item \textbf{Multi-Slab $\Theta\bigl(r \log^2(2n/r)\bigr)$ Staircase Witness ($n = 2^m,\ r = 2^d,\ m - d \ge 6$):} For $d \ge 1$ and $m - d \ge 6$, partition $X = (0, 1, \dots, 2^m - 1)$ into $r = 2^d$ blocks of length $m_w = 2^{m-d} \ge 64$ (slab height $h_w = m - d + 1$) and apply the $r$-cut staircase placing one jump $+4^m$ at offset $+1$ inside each block ($\xi_s = s \cdot m_w + 1$ for $0 \le s < 2^d$, so \texttt{runs.size()} $= 2^d + 1$ selects partition depth $\lfloor \log_2(2^d + 1) \rfloor = d$). Every depth-$d$ slab $w$ receives exactly $1$ internal cut at $\mathrm{lo}_w + 1$ and satisfies \texttt{ShenBaoC4}'s budget inequality $m_w = 2^{m-d} > (m - d + 1)(m - d + 2) = h_w(1 + h_w)$ because $m - d \ge 6$ ($64 > 56$). Consequently, all $2^d = r$ slabs execute \texttt{exactTail} (\texttt{directSlabs} $= r$, \texttt{rebuiltSlabs} $= 0$), incurring $\Theta((m - d)^2)$ visits per slab and $\Theta\bigl(r \log^2(2n/r)\bigr)$ visits total.
  \item \textbf{Off-Grid Cancellation Witness for \texttt{ShenBaoC4::locate} ($r > 0,\ r_{\mathrm{eff}} = 0,\ \delta = 0$):} Let $n = m^2 + 1$ with grid $x_i = 4i$ ($0 \le i < n$), and place $m$ off-grid triangular pulses at gaps $4(t m) + \{1, 2, 3\}$ ($0 \le t < m$) with slopes $0 \to +1 \to -1 \to 0$. Then $f(x_i) = 0$ for all $i$ ($r_{\mathrm{eff}} = 0, \delta = 0$), yet $k = 3m$ compiles to $r = g = m$ structural cuts, and \texttt{ShenBaoC4::locate} provably executes $\Theta(m \log m) = \Theta(r \log(2n/r))$ coordinate comparisons before the $\delta = 0$ root exit. Indeed the first cursor advance has length one, and each of the remaining $m-1$ positive advances has length $m$, requiring $\Theta(\log m)$ probes by doubling. The other two declarations in each gap do not advance the cursor. We state this strictly as an \textbf{implementation-level comparison witness} for galloping localization rather than an unconditional decision-tree lower bound when $r_{\mathrm{eff}} = 0$.
\end{enumerate}

\subsection{Complete Proofs for Word-RAM Separations}\label{app:sublog}

\paragraph{1. Complete State, Lazy-Recovery, and Non-Overflow Proof for \texttt{Packed\-Excess\-Bary\-Tree} (Theorem~\ref{thm:separations}(1)).}
Let $K \ge 1$ bound $|\delta|$. If $N = 1$, or if $b_{\mathrm{upper}}(N, K) := \lceil \log_2(10 \lceil \log_2 \max(2, N) \rceil K + 3) \rceil + 1$ yields $B_{\mathrm{cand}}(N, K) := \lfloor \frac{\log_2 N}{2 b_{\mathrm{upper}}(N, K)} \rfloor < 2$ (occurring only for $N = O(1)$ when $K = (\log \max(2, N))^{O(1)}$), use a standard unpacked binary segment tree ($O(N)$ space/init, $O(\log(2N)) = O(1)$ update/argmin). When $B=B_{\mathrm{cand}}\ge2$, number levels upward from the leaves at level zero. Group consecutive children in batches of $B$, keeping a final short batch. At level $j$, the occupied blocks are the nonempty intersections of $[0,N)$ with $[qB^j,(q+1)B^j)$ for integers $q\ge0$. This follows by grouping $B$ successive spans of length $B^{j-1}$ and clipping only at $N$. The first single block occurs at $H=\min\{j:B^j\ge N\}=\lceil\log_B N\rceil$. The root ends construction. Thus the number of internal nodes satisfies
\[
  \sum_{j=1}^{H}\left\lceil N/B^j\right\rceil
  \le \frac{N}{B-1}+H \le 1+3N/B .
\]
Indeed $N/(B-1)\le2N/B$. For $H\ge2$, minimality gives $N/B>B^{H-2}\ge2^{H-2}\ge H-1$, and $H=1$ is immediate. Even $O(B)$ words and work per occupied node cost $O(N+B)=O(N)$ since $B\le N$. Leaves cost $O(N)$ and the shared masks take $O(B^2)=O(N)$ space and construction time since $B=O(\log N)$.

Set $DZ := B K$, $Z := 2 B K$, $\mathrm{CLAMP} := 6 B K + 1$, $\mathrm{ACTIVE\_MAX} := 10 B K + 1$, $\mathrm{PAD\_VAL} := 10 B K + 2$, and uniform lane width $b := \lceil \log_2(10 B K + 3) \rceil + 1 \le b_{\mathrm{upper}}$. Then $B \cdot b \le \frac{1}{2}\log_2 N \le w/2$, and lookup table \texttt{lut} of size $2^{B b} \le \sqrt{N}$ (storing for each word its minimum lane value and \emph{largest} minimizing lane index \texttt{rightmostIdx}) builds in $O(\sqrt{N}\cdot B) = o(N)$ time and $O(\sqrt{N}) = o(N)$ space, with $B = \Theta(\frac{\log N}{\log\log N})$ and height $H = \lceil \log_B N \rceil = \Theta(\frac{\log N}{\log\log N})$. Use child spans to locate boundary children by integer division. Range masks are differences of prefix masks, with an unsigned product by the magnitude and a separate add or subtract. No lane crosses its range. Initially take the minimum of the actual children as baseline, store biased clipped excesses and padding, and start all correction words at biased zero. Here and below child minima exclude the common tag of their parent and its ancestors.
\begin{enumerate}[leftmargin=1.8em]
  \item \emph{Two-Tier Lazy Tag Representation:} Every leaf $i \in [0, N-1]$ stores full-word \texttt{leafY}$[i]$, and every internal node $u$ ($\deg_u \in [1, B]$) stores: (a) a full-word subtree additive tag \texttt{nodeLazy}$[u]$; (b) full-word baseline scalars \texttt{curMu}$[u]$ and \texttt{runningMu}$[u]$; and (c) five $B$-lane packed words \texttt{curWord}$[u]$, \texttt{nextBaseWord}$[u]$, \texttt{prevDeltaWord}$[u]$, \texttt{curDeltaWord}$[u]$, and \texttt{sinceZeroWord}$[u]$, where signed deltas $d_j^{\mathrm{prev}}(u), d_j^{\mathrm{cur}}(u), d_j^{\mathrm{sinceZero}}(u) \in [-BK, +BK]$ are stored with bias $DZ = BK$ in $[0, 2BK]$ ($0$, i.e., raw $DZ$, on unused lanes $j \ge \deg_u$).
  \item \emph{Location of Pending Whole-Segment Updates:} When $[l, r] \mathrel{+}= \delta$ completely covers $u$ ($l \le \mathrm{lo}_u \le \mathrm{hi}_u \le r$), it increments \texttt{nodeLazy}$[u] \mathrel{+}= \delta$ in $O(1)$ time without touching $u$'s epoch or children (\texttt{nodeLazy}$[u]$ is never broadcast to all $B$ children, since all quantities inside $u$ are relative to $u$'s subtree!). When $u$ is partially covered and child $c_j$ is completely covered ($j \in [\mathrm{fullA}, \mathrm{fullB}]$), $\delta$ is added via $3$ SWAR masked operations to lanes $[\mathrm{fullA}, \mathrm{fullB}]$ of \texttt{curWord}$[u]$, \texttt{curDeltaWord}$[u]$, and \texttt{sinceZeroWord}$[u]$; thus unpushed whole-child offsets on $c_j$ reside solely in $d_j^{\mathrm{prev}}(u) + d_j^{\mathrm{cur}}(u)$, while older flushed offsets reside in \texttt{nodeLazy}$[c_j]$ (\texttt{leafY} if $u$ is a height-$1$ leaf block).
  \item \emph{Exact Child-Minimum Recovery on Partial Cover (Resolving $A = (0, 2)$ Histories):} At internal $u$, at most $2$ boundary children $j \in \{j_L, j_R\}$ are strictly partially covered. Before recursing into $c_j$, \texttt{flushChild}$(u, j)$ extracts $p = d_j^{\mathrm{prev}}(u)$ and $c = d_j^{\mathrm{cur}}(u)$ in $O(1)$ bit operations, resets both lanes to $0$ (raw $DZ$), and adds $p + c$ to \texttt{nodeLazy}$[c_j]$, after which \texttt{readChildNow}$(u, j)$ reads $M_j^{\mathrm{old}} = \mathrm{nodeLazy}[c_j] + \mathrm{curMu}[c_j] + (\mathrm{lut}[\mathrm{curWord}[c_j]].\mathrm{minVal} - Z)$ in $O(1)$ time. Recursion updates $c_j$, \texttt{readChildNow}$(u, j)$ reads exact $M_j^{\mathrm{new}}$, adds $\Delta M_j = M_j^{\mathrm{new}} - M_j^{\mathrm{old}} \in [-K, +K]$ to lane $j$ of \texttt{sinceZeroWord}$[u]$, and sets $\mathrm{curWord}[u][j] = Z + \min(M_j^{\mathrm{new}} - \mathrm{curMu}[u], \mathrm{CLAMP})$. For example, take a fresh parent whose first child $c_0$ has two leaves with $A=(0,2)$ and $K\ge2$. Adding $1$ to both leaves gives $A_1=(1,3)$. Initially both pending lanes are zero after decoding. The parent records $+1$ in its current lane (raw $DZ+1$), with previous lane zero and child lazy tag zero. The first Pass~1 scan visits child zero in the same call, moves that unit to $\mathrm{nodeLazy}[c_0]$ and resets the current lane to raw $DZ$. Both pending lanes now decode to zero. The increment is owned by the child tag, while the parent's comparison and since-zero lanes still reflect the unit rise in the minimum. Adding $1$ only to leaf zero instead gives $A_2=(1,2)$ with no common increment. Before a later partial descent, \texttt{flushChild} transfers only pending increments, so each unit is counted once even if the scan has already moved it. Adding $2$ to leaf zero now gives minima $3$ and $2$, respectively.
  \item \emph{Lossless Multi-Epoch Whole-Segment Accumulation Before First Descent:} Each partial visit to $u$ advances a $B$-step epoch: Pass~1 ($P_1 = \lceil B/2 \rceil$ steps, $\le 2$ children/step, $2\lceil B/2 \rceil \ge B$) calls \texttt{readChildNow}$(u, r)$---which executes \texttt{flushChild}$(u, r)$---on \emph{every} child $0 \le r < \deg_u$ in order. For each such child let $m_r=M_r^{\mathrm{now}}-d_r^{\mathrm{sinceZero}}=M_r^{(t_0)}$. Set $\mathrm{runningMu}\gets m_0$ on the first child and $\mathrm{runningMu}\gets\min(\mathrm{runningMu},m_r)$ on each subsequent child. Pass~1 thus leaves $\mathrm{runningMu}=\mu^{\mathrm{old}}=\min_r m_r$ fixed for Pass~2. Pass~2 ($P_2 = \lfloor B/2 \rfloor$ steps, $\le 3$ children/step, $3\lfloor B/2 \rfloor \ge B$ for all $B \ge 2$) writes $\mathrm{nextBaseWord}[r] = Z + \min(M_r^{(t_0)} - \mu^{\mathrm{old}}, \mathrm{CLAMP}) \in [2BK, 8BK+1]$ ($0$ on $r \ge \deg_u$). Because Pass~1 flushed every lane of \texttt{prevDeltaWord}$[u]$ to $0$, at step $B$ we have $\mathrm{prevDeltaWord}[u] \equiv \mathrm{zeroDeltaWord}$ before setting $\mathrm{prevDeltaWord}[u] \leftarrow \mathrm{curDeltaWord}[u]$! Thus across \emph{arbitrarily many} whole-child epochs before the first partial descent into $c_j$, older deltas accumulate losslessly in full-word \texttt{nodeLazy}$[c_j]$, and one $O(1)$ \texttt{flushChild}$(u, j)$ call on first descent recovers the exact cumulative sum.
  \item \emph{Loop-Free SWAR Rollover, Clamping Soundness, and Rightmost Argmin:} Define the all-lane bias word $\mathrm{dzBroadcast}[\deg_u] := \sum_{j=0}^{B-1} DZ \cdot 2^{j b}$ (broadcasting $DZ = B K$ across \emph{all $B$ lanes}, both active and unused) and the unused-lane pad word $\mathrm{padWord}[\deg_u] := \sum_{j=\deg_u}^{B-1} \mathrm{PAD\_VAL} \cdot 2^{j b}$. At step $B$, rollover computes in $O(1)$ word operations
  \[
    \mathrm{rolled} \;=\; \bigl((\mathrm{nextBaseWord} + \mathrm{sinceZeroWord}) - \mathrm{dzBroadcast}[\deg_u]\bigr) \,\big|\, \mathrm{padWord}[\deg_u],
  \]
  whose intermediate lane sums $\mathrm{nextBaseWord} + \mathrm{sinceZeroWord}$ lie in $[2BK, 10BK+1]$ on active lanes $j < \deg_u$ and equal $0 + DZ = DZ$ on unused lanes $j \ge \deg_u$ (zero carry/borrow across the $0$ guard MSB of every lane); subtracting $DZ$ on all $B$ lanes places active lanes in $[BK, 9BK+1]$ and zeroes unused lanes $(DZ - DZ = 0)$ before bitwise OR with $\mathrm{padWord}[\deg_u]$ sets unused lanes cleanly to $\mathrm{PAD\_VAL} = 10BK+2$. Across the next $B$ visits ($\le 2B$ visits since $t_0$), active lanes stay in $[0, 10BK+1]$. Since $\min_r M_r^{\mathrm{now}} \le \mu^{\mathrm{old}} + 2BK$, every true minimizer $j^* \in \arg\min_{r < \deg_u} M_r^{\mathrm{now}}$ had excess $\le 4BK < 6BK+1$ at $t_0$ for the current comparison and is represented exactly at $\mathrm{curWord}_u[j^*] = Z + (M_{j^*}^{\mathrm{now}} - \mu^{\mathrm{old}}) \le 4BK$, whereas every clamped or padded lane is $\ge 4BK + 1$. Hence $\arg\min_{0 \le j < B} \mathrm{curWord}_u[j] = \arg\min_{0 \le j < \deg_u} M_j^{\mathrm{now}}$ holds identically! Picking $j^* = \mathrm{lut}[\mathrm{curWord}_u].\mathrm{rightmostIdx}$ at each of the $H$ levels while summing $\mathrm{nodeLazy} + d_{j^*}^{\mathrm{prev}} + d_{j^*}^{\mathrm{cur}}$ along the chosen path, then adding the stored leaf ordinate, returns the exact global minimum and rightmost argmin in read-only worst-case $O(H) = O(\frac{\log N}{\log\log N})$ time.
  At rollover install the rolled word and $\mathrm{curMu}\gets\mathrm{runningMu}$ together with the delta handoff above. Reset both current and since-zero corrections to biased zero, restart the cursor at zero, clear the scratch word before reuse and seed the next minimum from the first real child. Initially, or after a boundary rewrite, a clipped lane represents a lower estimate of the true biased excess. If clipping occurred, even $2B$ subsequent changes leave it at least $Z+\mathrm{CLAMP}-2BK=6BK+1$. An unclipped lane is exact until rewritten. In particular the minimum at the root is its common tag plus its baseline plus the minimum active raw lane minus $Z$, obtained by one lookup. A one-leaf tree returns the leaf directly. Thus a true minimizer cannot be lost.
  \item \emph{Word-Width and Cumulative Scalar Bounds:} After $U$ updates of $|\delta| \le K$ on $Y^{(0)} \in (-2^{B_0}, 2^{B_0})^N$, every root-to-leaf lazy sum has magnitude $\le U K$, $|\mathrm{nodeLazy}[v]| \le U K$, $|\mathrm{leafY}[i]| < 2^{B_0} + U K$, and $|\mathrm{curMu}[u]|, |\mathrm{runningMu}[u]| < 2^{B_0} + 2 U K$, fitting without overflow in $w \ge \max\{\lceil \log_2 N \rceil,\ B_0 + \lceil \log_2(U K + 1) \rceil + 3\}$ bits.
  Indeed each update on a fixed path is either pending at one level, incorporated below, or absent. Flushing transfers its contribution once. In local coordinates each leaf differs from its initial value by at most $UK$, also at an epoch snapshot, so taking minima preserves this bound on magnitude relative to the initial absolute bound. A difference of two such values is bounded by $2(2^{B_0}+UK)$. For temporary expressions, the packed constants fit by $Bb\le w/2$ and partial sums of a constant number of these signed quantities use $O(1)$ words. When $U=0$ no update operand is needed. The binary fallback stores exact minima and lazy tags without clipping.
  \item \emph{Worst-Case Work per Visited Node and Sub-Interval Exclusion:} Each visited node executes $\le 2$ boundary flushes, $O(1)$ masked word operations, $\le 3$ epoch-scan child reads, and (on step $B$) $1$ SWAR rollover---strictly $O(1)$ worst-case word operations across $\le 2 H + 1$ partially covered nodes. Finally, on $B = 3, K = 1$ ($Z = 6, \mathrm{CLAMP} = 19$) with $(M_0, M_1, M_2) = (0, 50, 100)$, lanes $1$ and $2$ both clamp to $25$, showing why sub-interval \texttt{RangeMin}$(L, R)$ is excluded.
\end{enumerate}

\paragraph{2. Self-Contained Loop-Free Two-Buffer SWAR $B$-ary Prefix-Sum Tree (Theorem~\ref{thm:separations}(2)).}
Let $M \ge 0$ denote the logical length of the maintained difference array ($M = \max(0,N-2)$ second differences $c_j = \Delta^2 Y_{j+1} \ge 0$ for $0 \le j < M$ for convex hinges, or $M = N - 1$ first differences $D_i = Y_i - Y_{i-1}$ for convex steps), and let $|\delta| \le K = (\log\max(2,N))^{O(1)}$. We first handle small-size boundary cases explicitly: if $M = 0$ ($N = 1$, or $N = 2$ for second differences), the prefix tree is empty (returning prefix sum $0$ and \texttt{maxPrefixLeq} $= -1$ in $O(1)$ time, so $N=1$ returns index $0$ and, for full step queries, ordinate and minimum $Y_0$ with cell $(-\infty,+\infty)$, while $N = 2$ for hinges returns $\mathbf{1}[D_1 \le s]$ directly). For $M \ge 1$, define $b_{\mathrm{upper}}(M, K) := \lceil \log_2(2 \lceil \log_2 \max(2, M) \rceil K + 1) \rceil + 1 = \Theta(\log\log N)$ and $B_{\mathrm{cand}}(M, K) := \lfloor \frac{\log_2 \max(2, M)}{2 b_{\mathrm{upper}}(M, K)} \rfloor$. If $B_{\mathrm{cand}} < 2$ (occurring only for $M = O(1)$ when $K = (\log\max(2,N))^{O(1)}$), fall back to an unpacked binary prefix tree ($B = 2$ without packed-word lane overflow, $O(1)$ update/query time). When $B = B_{\mathrm{cand}} \ge 2$, set lane bias $DZ := B K$ and lane width $b := \lceil \log_2(2 B K + 1) \rceil + 1 \le b_{\mathrm{upper}}$ (with $+1$ zero MSB guard bit), guaranteeing $B \cdot b \le \frac{1}{2}\log_2 M \le w/2$. Crucial for the $M = 1$ boundary (e.g., the two-point tie $X = (0, 1), Y = (0, 1)$ at $s = 1$, where $M = N - 1 = 1$), choose padded leaf capacity $N_{\mathrm{cap}} = B^{H - 1} \ge \max(B, M)$ with \textbf{at least one internal node level ($H \ge 2$, $H - 1 = \max(1, \lceil \log_B M \rceil) = \Theta(\frac{\log N}{\log\log N})$)}, using implicit zeros for missing slots and clamping searches to $[0,M-1]$. Here $H$ includes the leaf level. For $M\ge2$ the preceding block count applies with $M$ in place of $N$ and $H-1$ internal levels. For $M=1$ there is just one internal node. The chosen $B=O(1+M)$ also covers the binary fallback.

Allocate only the $\sum_{j=1}^{H-1}\lceil M/B^j\rceil=O(1+M/B)$ active internal nodes, indexed at level $\ell$ by $\mathrm{levelOffset}[\ell]+\lfloor i/B^{\ell+1}\rfloor$. Each node $u$ stores arrays \texttt{childSum} and \texttt{basePref} indexed from $0$ to $B-1$. Each entry is an unpacked signed scalar occupying $\lceil b_{\mathrm{scalar}}/w\rceil=O(1)$ words with the width proved below. Thus the arrays use $O(B)$ words per node. Build them bottom-up, setting $\mathrm{basePref}_u[j]=\sum_{t<j}\mathrm{childSum}_u[t]$ in the initial state. This takes deterministic $O(B+M)=O(N)$ time in total. In binary fallback the base alone gives the exclusive prefix. Add $\delta$ to the chosen child sum at each visited node and to $\mathrm{basePref}_u[1]$ exactly when child zero is chosen.

In the packed branch the node also holds two delta vectors $W_u^{\mathrm{prev}}=\mathrm{prevDeltaWord}_u$ and $W_u^{\mathrm{cur}}=\mathrm{curDeltaWord}_u$, each in one unsigned word, and a cursor $c_u\in\{0,\dots,B-1\}$. Initialize both words to $\mathrm{zeroDeltaWord}$ (bias $DZ$ in every lane, zero in the unused high bits) and $c_u$ to zero. At initialization and after each completed local visit, every lane $0\le j<B$ satisfies
\[
  \sum_{t=0}^{j-1} \mathrm{childSum}_u[t] \;=\; \mathrm{basePref}_u[j] + \bigl(\mathrm{lane}(W_u^{\mathrm{prev}}, j) - DZ\bigr) + \bigl(\mathrm{lane}(W_u^{\mathrm{cur}}, j) - DZ\bigr).
\]
In the packed case, on a nonzero point update $A[i] \mathrel{+}= \delta$ ($0 \le i < M, |\delta| \le K$), at each of the $H - 1 \ge 1$ internal levels along $i$'s root-to-leaf path (entering child $d \in \{0, \dots, B-1\}$):
(i)~increment $\mathrm{childSum}_u[d] \mathrel{+}= \delta$ and add $\delta \cdot \mathrm{suffixUnitMask}[d + 1]$ (which has $1$ in lanes $d + 1 \dots B - 1$ and $0$ in lanes $0 \dots d$) to $\mathrm{curDeltaWord}_u$ in \textbf{one SWAR word addition/subtraction};
(ii)~at cursor $c = c_u$, extract $p = \mathrm{lane}(\mathrm{prevDeltaWord}_u, c) - DZ$, add $\mathrm{basePref}_u[c] \mathrel{+}= p$, and reset lane $c$ of $\mathrm{prevDeltaWord}_u$ to $DZ$ (preserving $\mathrm{basePref}_u[c] + (\mathrm{lane}(\mathrm{prevDeltaWord}_u, c) - DZ)$ identically); and
(iii)~if $++c_u = B$, all $B$ lanes of $\mathrm{prevDeltaWord}_u$ have been flushed to $DZ$, so setting $\mathrm{prevDeltaWord}_u \leftarrow \mathrm{curDeltaWord}_u$, $\mathrm{curDeltaWord}_u \leftarrow \mathrm{zeroDeltaWord}$, and $c_u \leftarrow 0$ in $O(1)$ word operations preserves the sum of delta lanes while capping every lane within $[-BK, +BK]$!
\emph{Two periods at one node.}
Number its local visits in periods of $B$, beginning with period $0$. Let $P_j(t,c)$ be the true exclusive prefix after $c$ visits of period $t$, and let $E_j(t,c)$ sum those visits' contributions $\delta\,\mathbf{1}[d<j]$. Set the preceding fictitious period's contributions to zero. At cursor $0\le c<B$, the decoded previous and current lanes and the base are exactly
\[
 V_j=\mathbf{1}[j\ge c]E_j(t-1,B),\qquad C_j=E_j(t,c),\qquad
 F_j=P_j(t,0)-V_j .
\]
Initially this is the bottom-up representation. Each visit contributes once or zero to each lane, including padded positions. After the child write and suffix operation, but before flushing, $C_j=E_j(t,c+1)$, so the two buffers account for at most $B+(c+1)\le2B$ terms of magnitude at most $K$, with at most $B$ per buffer. Moving $V_c$ into $F_c$ and zeroing $V_c$ gives exactly the formula at $c+1$. At $B$, all previous lanes vanish. Renaming the current buffer as previous and clearing current gives the formula at $(t+1,0)$ since $P_j(t+1,0)=P_j(t,0)+E_j(t,B)$. This proves induction over all visits without storing $t$. Calls are serial. Between the child write and suffix operation one contribution is still owed. After the base write the old lane is spent, even while its bits are being cleared and rebased. A copied word at rollover counts only once. These intermediate states are never queried.

\emph{Unsigned packing.}
Since $B\le\lceil\log_2\max(2,M)\rceil$ in the packed branch, $b\le b_{\mathrm{upper}}$ and the displayed half-word bound follows. In radix $2^b$ each biased digit is in $[0,2BK]\subset[0,2^{b-1}-1]$. Multiplying the suffix mask by $|\delta|$ gives disjoint digits $0$ or $|\delta|$. The new digits stay in the same interval by the visit count, so neither carries nor borrows propagate. Extraction shifts by $jb<Bb$ and masks $b<w$ bits before signed decoding. Clearing just this field and inserting $DZ$ leaves all other fields intact. Rollover compares to the all-bias word for equality. Search compares reconstructed scalars, never packed signed digits. Even direct construction of all suffix masks costs $O(B^2)=O(1+M)$ time.

\emph{History and scalar ranges.}
If initial magnitudes are at most $A$, breakpoints at most $P$ in magnitude and slopes at most $S$ in magnitude, one sufficient finite choice is
\[
 L=\max\{2,N,K,P,S,2A+UK\}.
\]
A step changes each ordinate by at most $K$, and a hinge changes each first difference by at most $K$ since successive positive parts differ by zero or one. Hinge index queries need no later absolute ordinates. The budget and its product are proof parameters. For histories of arbitrary length the theorem requires the same bounds at every prefix with no resizing.

Every contiguous step-difference sum or hinge second-difference sum telescopes to a difference of bounded values, hence has magnitude at most $2L$. This covers initialization, partial child aggregation and true prefixes. Raw initial second differences cost at most $4L$ in magnitude. A point increment gives at most $3L$ before using the promise. The prefix identity gives $|F_j|\le2L+2BK$, hence at most $2L+4BK$ through flushing and decoding in either addition order. Search adds disjoint consecutive blocks to zero or $D_1$, with magnitude at most $3L$ after reconstruction. Finite endpoints have magnitude at most $2L$, and infinities are tags. The recovered ordinate costs at most $3L$ before simplification, the product $|si|\le L^2$, and the final subtraction at most $3L+L^2$.

For $M>0$, both $B$ and $H-1$ are at most $L$, so $N_{\mathrm{cap}}\le BM\le L^2$. There are at most $M$ blocks per level and at most $L^2$ in total. Block-by-arity products, offsets plus valid ranks, span products and midpoint numerators are bounded by $2L^2+2L$. The logarithm arguments for lane setup are at most $2L^2+1$. Doubling to the next power of two costs at most $4L^2+2$, and the extra guard gives $2^b\le8L^2+4$. Thus
$b_{\mathrm{scalar}}=1+\lceil\log_2(1+64L^2)\rceil$ signed bits suffice for scalar intermediates. Whole masks and vectors use the separate unsigned word bound. These are RAM conditions, with no guarantee for arbitrary fixed-width implementations.

For a step at $p\le0$, only $Y_0$ changes in the representation. For $1\le p<N$, only $D_p$ changes, with the same update in its prefix tree. A step at $p\ge N$ changes nothing. Convexity makes $D_i-s$ nondecreasing, so the last nonpositive difference gives the rightmost winner (index zero if none). The two neighboring thresholds below depend only on differences. The other two numerical fields are the recovered ordinate and $M_Y(s)=Y_{i^*}-s i^*$. Indeed, starting from zero, $U$ unit steps at $p=0$ leave all differences zero but make both numerical fields equal to $U$ at $s=0$. A difference bound alone cannot ensure representability.

For $M>0$, \texttt{PointAdd} and read-only \texttt{PrefixSum} each use $O(1)$ word operations per level, hence $O(H)$ in the worst case. A prefix query adds the exclusive prefix of the chosen child at each level and includes the final leaf for an inclusive query.

\emph{Rightmost hinge winner.}
For $N\ge3$, return $0$ if $D_1>s$. Otherwise find the first $k$ with
\[
 D_{k+2}=D_1+\sum_{v=0}^{k}c_v>s .
\]
If such a $k$ exists, return $k+1$. Otherwise return $N-1$. Indeed the successive objective differences are $D_i-s$, so equality must be accepted to reach the rightmost minimizer.

At a node starting at $a$, maintain $T=D_1+\sum_{v<a}c_v\le s$, initially $a=0$ and $T=D_1$. For child span $r$, write $P_j$ for the reconstructed exclusive prefix at this node. Binary search the active children $0\le j\le\min\{B-1,\lfloor(M-1-a)/r\rfloor\}$ for the first one satisfying
\[
 T+P_j+\mathrm{childSum}_u[j]>s .
\]
If $e$ is the last real index of $c$ in that child, the left side equals $D_{e+2}$. It is nondecreasing in $j$ because $c_v\ge0$. Zero padding does not affect this test. If no child qualifies at the root, every difference is at most $s$. Otherwise the selected child contains the first violation. Its preceding prefix satisfies $T+P_j\le s$ by minimality. For $r>1$ descend with $T\leftarrow T+P_j$ and $a\leftarrow a+jr$. The selected child's end exceeds $s$, so every subsequent search succeeds. At $r=1$ the violating entry is $k=a+j$. Each probe costs $O(1)$, hence the descent takes $O((H-1)\log B)=O(\log N)$ worst-case time.

\emph{Full step query.}
For $N\ge2$, binary search the explicit nondecreasing $D$ for $i^*=\max(\{0\}\cup\{i:D_i\le s\})$ in $O(\log N)$ time. Recover $Y_{i^*}=Y_0+\sum_{j=1}^{i^*}D_j$ in $O(H)$ time and compute $M_Y(s)$ as above. Read $\ell_{i^*}=D_{i^*}$ and $u_{i^*}=D_{i^*+1}$ in $O(1)$ time, using $-\infty$ at $i^*=0$ for the lower endpoint and $+\infty$ at $i^*=N-1$ for the upper endpoint.
\section{Disclosure of AI-Assisted Research Tools}\label{app:disclosure}

AI tools were used at various stages of this research. Their use extended beyond language editing and included exploratory mathematical reasoning, candidate proof development and revision, counterexample construction, algorithmic and complexity analysis, code and test generation, cross-checking of mathematical arguments, and manuscript preparation.

The research involved an iterative process in which AI-generated suggestions, arguments, and computational materials were examined, evaluated, and revised before being incorporated into the work. Because these tools were used across overlapping stages of the investigation, their individual contributions are not meaningfully separable into fixed percentages.

The human author retains responsibility for the final research claims, mathematical content, and integrity of the submitted manuscript. AI systems are acknowledged as research-assistance tools and are not listed as authors.

\end{document}